\documentclass[a4paper,11pt]{article}

\usepackage{bbold}
\usepackage{jheppub}
\usepackage[dvipsnames]{xcolor}
\usepackage{multirow}
\usepackage{physics}
\usepackage{tabulary}
\usepackage{listings}
\usepackage{enumitem}
\usepackage{tikz}
\usetikzlibrary{decorations.pathmorphing,decorations.pathreplacing,decorations.markings,
  arrows.meta,positioning,calc}

\allowdisplaybreaks[4]

\graphicspath{{figures/}}

\newcommand{\bnq}{\begin{equation}}
\newcommand{\enq}{\end{equation}}
\newenvironment{eqaligned}{\equation\aligned}{\endaligned\endequation}
\newcommand{\bns}{\begin{eqaligned}}
\newcommand{\ens}{\end{eqaligned}}
\newcommand{\be}{\begin{equation}}
\newcommand{\ee}{\end{equation}}

\newcommand{\hd}{\hat{\mathrm{d}}}
\newcommand{\dhat}{\hat{\delta}}
\newcommand{\eps}{\epsilon}

\newcommand{\Lone}{\mathsf{L}_1}
\newcommand{\Ltwo}{\mathsf{L}_2}
\newcommand{\Lregge}{\mathsf{L}}

\newcommand{\HGR}{\mathcal{H}_{\mathrm{GR}}}
\newcommand{\HYM}{\mathcal{H}_{\mathrm{YM}}}
\newcommand{\Mcal}{\mathcal{M}}

\newcommand{\Rone}{\hat{\mathcal{R}}_1}
\newcommand{\Rtwo}{\hat{\mathcal{R}}_2}
\newcommand{\Vem}{\mathcal{V}}
\newcommand{\Kk}{\mathsf{K}}

\renewcommand{\arraystretch}{1.5}

\title{The classical five-point gravitational amplitude at four loops
in multi-Regge kinematics}

\preprint{\begin{minipage}[t]{8cm}\begin{flushright}
CERN-TH-2026-341
\end{flushright}\end{minipage}}

\author[a,b]{Vittorio Del Duca,}
\author[a]{Ming-Ming Long}
\emailAdd{delduca@lnf.infn.it}
\emailAdd{mlong@lnf.infn.it}
\emailAdd{vittorio.del.duca@cern.ch}

\affiliation[a]{INFN, Laboratori Nazionali di Frascati, Via E.~Fermi 54, 00044 Frascati (RM), Italy}
\affiliation[b]{CERN, Theoretical Physics Department, 1211 Geneva 23, Switzerland}

\abstract{
We compute the classical leading-logarithmic
amplitude for two massive bodies that scatter and emit one graviton in multi-Regge kinematics at four
loops, order $G^{11/2}$. 
The integrand follows from the shock-wave formulation of the high-energy limit,
including the terms that share the classical powers of $\hbar$. 
The integrals depend on two ratios of transverse invariants. 
A canonical basis is constructed from an analysis of the integrands.
The solution of the canonical differential equations is expressed in single-valued polylogarithms, with boundary data
fixed by single-valuedness and regularity in the transverse plane, up to one product of bubbles.
The amplitude, given through $\mathcal O(\eps^0)$ in the same functions, satisfies the Weinberg soft limit.
As at two loops, the classical leading logarithm is cancelled in the waveform by the cut term of the KMOC formalism, so
that the waveform in the multi-Regge regime starts one logarithm down.
}


\allowdisplaybreaks

\begin{document}
\maketitle

\section{Introduction}
\label{sec:intro}

The post-Minkowskian (PM) expansion organises the relativistic two-body problem as a series in
Newton's constant $G$ at fixed velocity, and scattering amplitudes have become an efficient route
to its conservative dynamics, to radiation reaction and to waveforms
\cite{Kosower:2018adc,Cristofoli:2021vyo,DiVecchia:2023frv}. The current frontier is the four-loop, or 5PM,
order~\cite{Driesse:2024xad,Driesse:2024feo,Dlapa:2025biy,Bern:2025zno,Bern:2025wyd,Driesse:2026qiz,Bern:2026ygf}. Its least controlled regime is the ultrarelativistic limit, $v\to c$. Refs.~\cite{Bern:2025zno,Bern:2025wyd} point out that information
on the ultrarelativistic limit could anchor resummations of the series across the whole velocity
range.

In that limit the centre-of-mass energy squared $s$ greatly exceeds the masses squared $m_1^2, m_2^2$ and the momentum transfer $|t|$,
and the amplitude organises itself into powers of $G^2 s t\log(s/|t|)$~\cite{Rothstein:2024nlq,Alessio:2025isu,Alessio:2026bdi}. The leading logarithms are
controlled by a small number of objects identified by Lipatov
\cite{Lipatov:1982vv,Lipatov:1991nf}: an impact factor at each end of the $t$-channel ladder, a
central-emission vertex (CEV) for each rung, and the gravitational BFKL kernel obtained by sewing
two vertices. Of these leading logarithms, the classical ones, which survive the limit $\hbar\to0$, constrain through crossing the eikonal phase and the
scattering angle~\cite{Amati:1990xe,Rothstein:2024nlq,Alessio:2025isu}.
They are generated by the multi-$H$ diagrams, in which $N$ soft gravitons are exchanged between
distinct pairs of $N+1$ Glauber (Reggeised) gravitons, the Reggeons below. The $H$ diagram ($N=1$) was computed by Amati,
Ciafaloni and Veneziano at two loops, together with the 3PM eikonal it implies by crossing
\cite{Amati:1990xe}, and its ultrarelativistic universality was established in
Ref.~\cite{DiVecchia:2020ymx}. The multi-$H$ generalisation appeared in the reduced effective action
of Ref.~\cite{Amati:2007ak}. The tower of classical logarithms was derived from the rapidity
renormalisation group of Glauber operators in Ref.~\cite{Rothstein:2024nlq}, and the double-$H$
diagram ($N=2$, four loops, 5PM) was computed in Ref.~\cite{Alessio:2025isu}. A Regge-theory and
shock-wave description of these contributions for massive bodies was given in
Ref.~\cite{Alessio:2026bdi}. All of these concern non-radiative, or elastic, scattering\footnote{In the quantum case, elastic would refer to a non-radiative scattering without exchange of matter; in the classical case, there is no matter exchange, therefore we will use elastic and non-radiative as synonyms.}.

Radiation at high energy has been studied along several lines. The emission amplitude in
multi-Regge kinematics (MRK) is governed by the gravitational Lipatov vertex
\cite{Lipatov:1982vv}, whose soft limit is Weinberg's factor. The tree-level $2\to3$ amplitude and
the corresponding ultrarelativistic waveform, including spin, are given in
Ref.~\cite{Alessio:2026bdi}. Resumming the leading exchanges, classically \cite{Gruzinov:2014moa} or in the
eikonal approach \cite{Ciafaloni:2015vsa,Ciafaloni:2015xsr,Addazi:2019mjh}, determines the radiated spectrum of
massless collisions. Shock-wave methods
give the double-copy structure of the radiation \cite{Raj:2024xsi,Raj:2025hse}, the radiation of a
light body off a heavy one to second order in the heavy source \cite{Blackstad:2026eoa}, and the
first-order self-force waveform to all orders in $G$ \cite{Bohnenblust:2026ujk,Rosi:2026zjp,Bohnenblust:2026ate}.
In the same shock-wave framework, the classical two-loop radiative amplitude at leading logarithmic
accuracy has been computed in closed form \cite{Buccioni:2026eno}. That is the radiative $H$
diagram, together with a two-particle-reducible term built from the graviton Regge trajectory. A
resummation at fixed $Gs/(mb)$, in powers of $m^2/s$, predicts the leading high-energy behaviour of
the impulse to high PM order \cite{Saavedra:2026ttk,Damgaard:2026zqj}. Apart from
Ref.~\cite{Buccioni:2026eno}, none of these computes the classical radiative amplitude beyond tree
level at leading logarithmic accuracy in $\log(s/|t|)$: the expansions of
Refs.~\cite{Blackstad:2026eoa,Rosi:2026zjp,Saavedra:2026ttk} are in the strength of the heavy source, in
the mass ratio, or in $m^2/s$, not in the high-energy logarithm. This paper computes that amplitude at the next order
at which it is non-zero, four loops.

Classical leading logarithms occur at even
loop order only, so there are none at three loops. Further, an emitted graviton costs a factor $\sqrt G$
but no loop, so the radiative amplitude at four loops is of ${\cal O}(G^{11/2})$ and, like the non-radiative
double-$H$, carries two logarithms. At five points there are two independent large logarithms, one for each rapidity gap,
and the amplitude is a homogeneous quadratic polynomial in them. The classical terms are of two kinds.
In the three-particle-reducible (3PR) multi-$H$ terms the exchanges connect all Reggeons through
distinct pairs, and the term is irreducible in impact-parameter space. The other, two-particle-reducible (2PR)
terms contain a trajectory insertion, or exchanges that close a cycle, such as a repeated exchange
next to an untouched Reggeon, and factorise in impact-parameter space into lower-order pieces. 
At two loops they are the 2PR term of Ref.~\cite{Buccioni:2026eno}. Both are part of the classical
amplitude in momentum space, and we compute both.

We construct the integrand in the shock-wave, or Reggeon-field, formulation of the high-energy
limit \cite{Balitsky:1995ub,Caron-Huot:2013fea,Alessio:2026bdi}, in which each fast body is a
Wilson line in the field of the other and the amplitude is a correlator after rapidity evolution.
The same framework has been used for $2\to3$ amplitudes in QCD at next-to-next-to-leading
logarithmic accuracy \cite{Buccioni:2024gzo,Abreu:2024xoh}. It makes the $\hbar$ counting explicit,
so classicality can be imposed before any integration, and it generates the integrand from a finite
operator algebra. 

The amplitudes depend on three
transverse invariants and hence on two dimensionless ratios. The integrals are genuine
three-point functions in two-dimensional transverse space.
Integrating a sub-loop produces non-integer powers of transverse propagators
\cite{Kotikov:2018wxe,Alessio:2025isu}. We integrate the one-loop sub-integral closed by one of the
kernels, which collapses to bubbles, and reduce the remaining three-loop integrals
with a symbolic index on the integrated line. The amplitude has $140$ masters in all. Their differential equations, in both ratios, are
brought to canonical form with a basis built from the integrand analysis. Because the integrals are
Euclidean in the transverse plane, single-valuedness and regularity at collinear kinematics fix
their boundary data up to one constant, a product of bubbles. 
The master integrals evaluate
to single-valued polylogarithms of the complexified transverse variables. Both parts of the amplitude satisfy
the Weinberg soft limit exactly.
We compute the cut term of the KMOC formalism \cite{Kosower:2018adc,Cristofoli:2021vyo} at two and four loops: it
cancels the leading logarithm in the waveform, as stated at two loops in Ref.~\cite{Buccioni:2026eno}, so that the
waveform at this order starts one logarithm down. 

This paper is organised as follows.
Section~\ref{sec:kin} fixes the kinematics.
Section~\ref{sec:integrand} derives the counting rule and constructs the transverse integrand and its symmetries.
Section~\ref{sec:integrals} defines the integral families and describes their reduction and
evaluation. Section~\ref{sec:amplitude} assembles the amplitude and reports the checks.
Section~\ref{sec:waveform} computes the cut term and shows that the leading logarithm cancels in the waveform, and
Section~\ref{sec:concl} concludes. The appendices give the gravitational kernel, the remaining
integrands, the master integrals, the single-valued polylogarithms, the two-loop radiative amplitude, the four-point two-particle-reducible
amplitude at four loops, and a description of the accompanying ancillary files.

\section{Kinematics}
\label{sec:kin}

\subsection{Conventions}
\label{sec:conventions}

We work in $D=4-2\eps$ spacetime dimensions with the mostly-minus metric. A $D$-vector is split
into light-cone and transverse components as
\begin{equation}\label{eq:lc}
p^\mu=\big(p^+,p^-,p_\perp\big),
\qquad
p^{\pm}=p^0\pm p^{D-1},
\qquad
p^2=p^+p^-+p_\perp^{2},
\end{equation}
where the transverse part $p_\perp$ lives in the
\begin{equation}\label{eq:ddef}
d= D-2=2-2\eps
\end{equation}
\emph{transverse} dimensions, with the metric inherited from the mostly-minus one, so that
$p_\perp^2\le0$ for a real momentum. Latin indices denote its components, $p^{i}$. 
An on-shell momentum of mass $m$ is parametrised by its rapidity $y$ and transverse momentum,
\begin{equation}\label{eq:rapidity}
p^\mu=\big(m_\perp e^{y},\,m_\perp e^{-y},\,p_\perp\big),
\qquad
m_\perp^2= m^2-p_\perp^{2},
\qquad
y=\frac{1}{2}\log\frac{p^+}{p^-} .
\end{equation}

The gravitational coupling is normalised as\footnote{
This is the normalisation of
Refs.~\cite{Lipatov:1982vv,Barcaro:2025ifi,Alessio:2025isu,Alessio:2026bdi}.
Refs.~\cite{SabioVera:2011wy,Rothstein:2024nlq,Saavedra:2026ttk} use $\kappa^2=16\pi G$, and
Refs.~\cite{Caron-Huot:2020vlo,Brunello:2025eso} and much of the amplitudes literature use
$\kappa^2=32\pi G$. 
}
\begin{equation}\label{eq:kappa}
\kappa=\sqrt{8\pi G}.
\end{equation}
We write $\Mcal^{(\ell)}_{2\to2+n_h}$ for the $\ell$-loop amplitude
with $n_h$ emitted gravitons. At tree level the elastic ($n_h = 0$) amplitude is $\mathcal O(\kappa^2)$ and in
general $\Mcal^{(\ell)}_{2\to2+n_h}=\mathcal O(\kappa^{2\ell+2+n_h})$. Measures absorb factors of
$2\pi$,
\begin{equation}\label{eq:hats}
\begin{gathered}
\hd^{D}k=\frac{\mathrm d^{D}k}{(2\pi)^{D}},
\qquad
\dhat^{(D)}(p)=(2\pi)^{D}\delta^{(D)}(p),
\qquad
\dhat_{+}(k^2)=\Theta(k^0)\,\dhat(k^2),
\\
\int_{k_\perp}=\big(\mu^{2}e^{\gamma_E}\big)^{\eps}\int\hd^{d}k_\perp ,
\qquad
\dhat^{(d)}(p_\perp)=\big(\mu^{2}e^{\gamma_E}\big)^{-\eps}(2\pi)^{d}\delta^{(d)}(p_\perp),
\end{gathered}
\end{equation}
with $\gamma_E$ the Euler--Mascheroni constant. The transverse delta function, unlike
$\dhat^{(D)}$, carries the inverse factor, so that $\int_{k_\perp}\dhat^{(d)}(k_\perp-p_\perp)f(k)=f(p)$
and an $\ell$-loop amplitude carries exactly $(\mu^{2}e^{\gamma_E})^{\ell\eps}$. All external
momenta are taken outgoing, and the symbol $\simeq$ denotes equality at leading power in the small
ratios $|t|/s$ and $m_i^2/s$.

\subsection{The five-point process and the multi-Regge limit}
\label{sec:5ptkin}

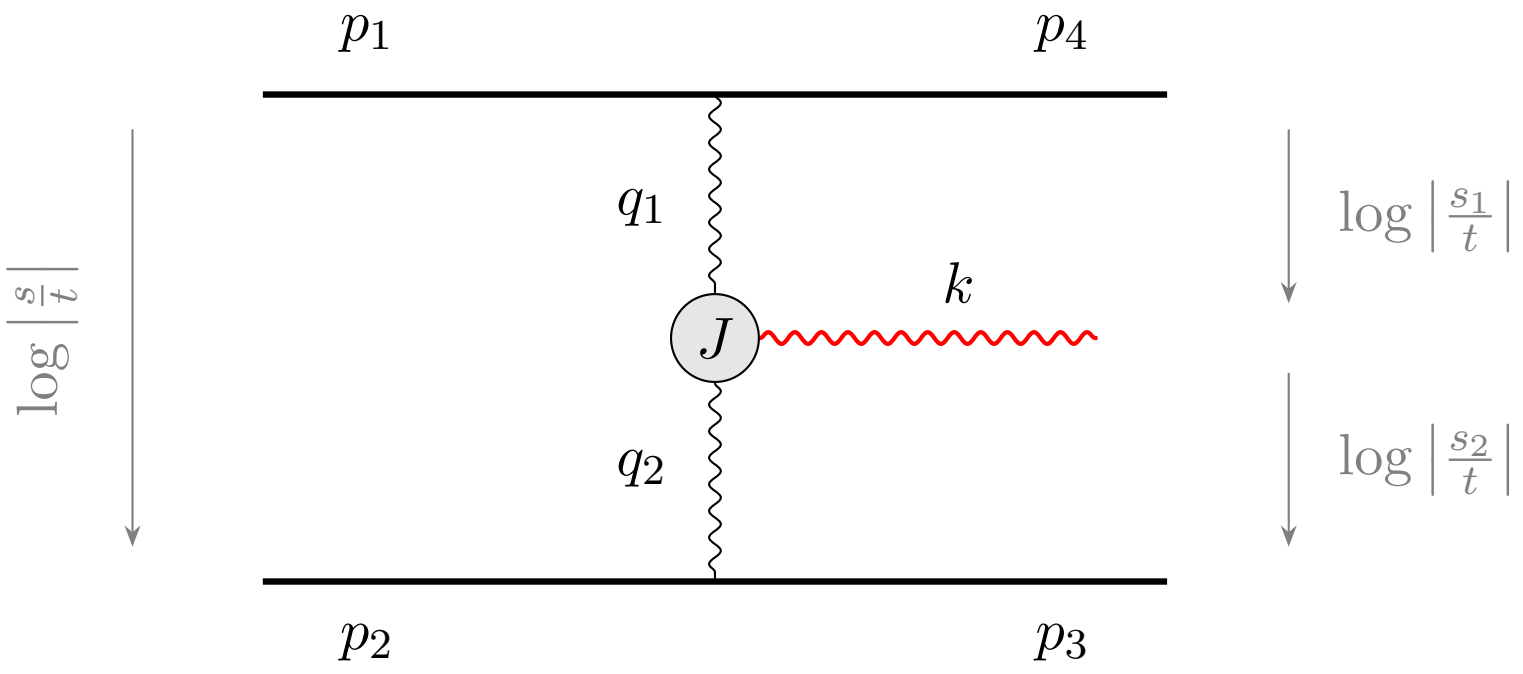
\begin{figure}
\centering
\begin{tikzpicture}[scale=1.15,x=1cm,y=1cm,
  matt/.style={very thick},
  wig/.style={decorate,decoration={snake,amplitude=1.1pt,segment length=5pt}},
  arr/.style={-{Stealth[length=4pt]}}]
  \coordinate (in1) at (-2.6,1.4); \coordinate (v1) at (0,1.4); \coordinate (out1) at (2.6,1.4);
  \coordinate (in2) at (-2.6,-1.4); \coordinate (w1) at (0,-1.4); \coordinate (out2) at (2.6,-1.4);
  \node[draw,circle,fill=gray!20,inner sep=2.2pt] (J) at (0,0) {$J$};
  \draw[matt] (in1)--(v1)--(out1);
  \draw[matt] (in2)--(w1)--(out2);
  \draw[wig] (v1)--(J); \draw[wig] (J)--(w1);
  \draw[wig,red,thick] (J)--(2.2,0);
  \node at (-2.0,1.75) {$p_1$}; \node at (2.0,1.75) {$p_4$};
  \node at (-2.0,-1.75) {$p_2$}; \node at (2.0,-1.75) {$p_3$};
  \node at (-0.42,0.75) {$q_1$}; \node at (-0.42,-0.75) {$q_2$};
  \node at (1.4,0.32) {$k$};
  \draw[arr,gray] (-3.35,1.2)--(-3.35,-1.2);
  \node[gray,rotate=90,anchor=south] at (-3.55,0) {$\log \left|\frac{s}{t}\right|$};
  \draw[arr,gray] (3.3,1.2)--(3.3,0.2);
  \node[gray] at (4.1,0.7) {$\log \left|\frac{s_1}{t}\right|$};
  \draw[arr,gray] (3.3,-0.2)--(3.3,-1.2);
  \node[gray] at (4.1,-0.7) {$\log \left|\frac{s_2}{t}\right|$};
\end{tikzpicture}
\caption{Tree-level five-point amplitude in MRK. Black wavy lines: Reggeised (Glauber) gravitons of
momenta $q_1,q_2$; red: the emitted on-shell graviton $k=q_1-q_2$; $J$: the emission vertex. Both rapidity gaps are large.}
\label{fig:5pt}
\end{figure}

We consider the following scattering process in Einstein's gravity (Fig.~\ref{fig:5pt}),
\begin{equation}
\label{eq:process}
    \phi_1(-p_1) + \phi_2(-p_2) \rightarrow \phi_2(p_3) + \phi_1(p_4) + h(k, \lambda),
\end{equation}
where $\phi_i$ are massive scalar fields and $h$ is a graviton of helicity $\lambda$, with polarisation tensor $\varepsilon^{(\lambda)}_{\mu\nu}=\varepsilon^{(\lambda)}_{\mu}\varepsilon^{(\lambda)}_{\nu}$. The on-shell conditions and momentum conservation read
\begin{equation}
    p_{1,4}^2 = m_1^2, \, \quad
    p_{2,3}^2 = m_2^2, \, \quad
    k^2 = 0, \quad
    k + \sum p_i = 0.
\end{equation}
We define the following kinematic invariants,
\begin{equation}
    s = (p_1 + p_2)^2, \quad
    s_1 = (p_4 + k)^2, \quad
    s_2 = (p_3 + k)^2.
\end{equation}
The two momentum transfers are defined as
\begin{equation}
    q_1 = -(p_1 + p_4), \quad q_2 = p_2 + p_3.
\end{equation}
It follows that $k=q_1-q_2$. The squares of the momentum transfers are
\begin{equation}
    t_1 = q_1^2, \quad t_2 = q_2^2.
\end{equation}

We are interested in the amplitude of the process \eqref{eq:process} in the multi-Regge limit at leading logarithmic accuracy. 
With the final-state momenta relabelled as $k_0 = p_4,\, k_1 = k,\, k_2 = p_3$, MRK is defined by strongly ordered rapidities at comparable transverse momenta,
\begin{equation}\label{eq:mrk}
y_0\gg y_1\gg y_2,
\qquad
k_{0\perp}^{2}\sim k_{1\perp}^{2}\sim k_{2\perp}^{2} ,
\end{equation}
or equivalently, in terms of invariants,
\begin{equation}\label{eq:MRK5}
s,\ s_1,\ s_2\ \to\ \infty,
\qquad
\frac{s_1s_2}{s}\simeq-k_\perp^{2}\ \text{fixed},
\qquad
t_1,\ t_2\ \text{fixed}.
\end{equation}
In this limit the momentum transfers lose their longitudinal components,
\begin{equation}\label{eq:trMRK}
q_i^{\mu}\simeq q_{i\perp}^{\mu},
\qquad
t_i\simeq q_{i\perp}^{2},
\end{equation}
which is what reduces the dynamics to transverse integrals.

The rapidity gaps in the final state exponentiate the sub-energies,
\begin{equation}
s_1\simeq m_{1\perp}\sqrt{-k_\perp^2}\,e^{\,y_0-y_1},
\qquad
s_2\simeq m_{2\perp}\sqrt{-k_\perp^2}\,e^{\,y_1-y_2},
\end{equation}
so each gap supplies one large logarithm. At four
points the crossing-even combination $\Lregge$ below is fixed by signature \cite{Caron-Huot:2017fxr}. At
five points there are two signatures, one for each of $\{s,s_1\}\to-\{s,s_1\}$ and
$\{s,s_2\}\to-\{s,s_2\}$, and the analogous split of the phase between the two sub-energies is a
convention. We follow Refs.~\cite{Abreu:2024xoh,Alessio:2026bdi} and use
\begin{equation}\label{eq:L12}
\Lone=\log\Big|\frac{s_1}{t}\Big|-\frac{i\pi}{4},
\qquad
\Ltwo=\log\Big|\frac{s_2}{t}\Big|-\frac{i\pi}{4},
\qquad
\Lregge=\log\Big|\frac{s}{t}\Big|-\frac{i\pi}{2},
\end{equation}
with $|t|=-k_\perp^{2}$, the scale of the emission. The three are not independent: the MRK
constraint $s_1s_2/s\simeq-k_\perp^{2}$ of eq.~\eqref{eq:MRK5} is precisely
\begin{equation}\label{eq:Lsum}
\Lone+\Ltwo\simeq \Lregge .
\end{equation}
In QCD the symmetric $-i\pi/4$ is the one selected by the infrared dipole formula, and the rest of
the phase resides in an absorptive part of the emission vertex \cite{Abreu:2024xoh}. The choice
$\log|s_i/t|-i\pi/2$ is equally common \cite{Caron-Huot:2020vlo}. It violates eq.~\eqref{eq:Lsum} by
$-i\pi/2$, which is then carried by explicit $i\pi$ terms in the coefficients. The two choices
differ only one logarithm below the leading one, so nothing at LL accuracy, including every result
of this paper, depends on it. The imaginary parts one logarithm down are \emph{not} fixed by
eq.~\eqref{eq:L12}. In gravity, with the classical logarithms coming entirely from multi-Reggeon
exchange, the five-point signature and dispersion relations that would determine them have not been
worked out.

As we will see, the classical five-point amplitudes at LL accuracy, at $\ell=2m$ loops (Sec.~\ref{sec:counting}), are homogeneous polynomials of degree $m$ in $(\Lone, \Ltwo)$ rather than monomials in $\Lregge$. The resolution of $\Lregge^m$ into $\Lone^a \, \Ltwo^{m-a}$ encodes where the emission sits in rapidity relative to the exchanged gravitons.

\subsection{Transverse kinematics}
\label{sec:transverse}

From here on all momenta are transverse and we drop the subscript, also in the measure and delta function of
eq.~\eqref{eq:hats},
\begin{equation}\label{eq:perp}
p^2= p_\perp^2,
\qquad
p\cdot q= p_\perp\!\cdot q_\perp ,
\qquad
\int_k=\int_{k_\perp},
\qquad
\dhat^{(d)}(p)=\dhat^{(d)}(p_\perp).
\end{equation}
The coefficients of the monomial $\Lone^a \, \Ltwo^{m-a}$ in the amplitudes are functions of the three invariants,
\begin{equation}\label{eq:threescales}
q_1^{2},\qquad q_2^{2},\qquad k^{2},
\end{equation}
that is of one overall scale and two dimensionless ratios, for which we take
\begin{equation}\label{eq:uv}
u=\frac{q_1^{2}}{k^{2}},
\qquad
v=\frac{q_2^{2}}{k^{2}} .
\end{equation}
Since the transverse space is two-dimensional up to $\mathcal O(\eps)$, it is often convenient to
complexify. Writing $k_{\rm T}=k^1+ik^2$ and similarly for $q_1$, the pair $(u,v)$ is traded for
$(z, \bar z)$, with $z=q_{1\rm T}/k_{\rm T}$ and $\bar z=q_{1\rm T}^{*}/k_{\rm T}^{*}$,
\begin{equation}\label{eq:zzbar}
u=z\bar z,
\qquad
v=(1-z)(1-\bar z),
\end{equation}
in which single-valuedness in the transverse plane is manifest. 
Inverting these relations,
\bnq
  z = \frac{1+u-v+\sqrt{\lambda(1,u,v)}}{2}, \quad
  \bar{z} = \frac{1+u-v-\sqrt{\lambda(1,u,v)}}{2},
\enq
where $\lambda(a,b,c)$ is the K\"allen function, $\lambda(a,b,c)=a^2+b^2+c^2-2ab-2bc-2ca$. By homogeneity and Heron's formula,
\bnq\label{eq:kallen}
  \lambda(1,u,v) = \frac{\lambda(k^2,q_1^2,q_2^2)}{(k^2)^2} = -\frac{16 A^2}{(k^2)^2},
\enq
with $A$ being the area\footnote{According to Heron's formula, the area of a triangle with side lengths $a,b,c$ is $\sqrt{-\lambda(a^2,b^2,c^2)}/4$.} of the triangle whose edges are $q_1$, $q_2$ and $k$. It follows that $\lambda(1,u,v)<0$ for any non-collinear configuration, and $z$ and $\bar{z}$ are complex conjugates of each other.
The dependence on two ratios is the first structural difference from the non-radiative case, where the transverse dynamics depends on $q^{2}$ alone.
Here the master integrals are genuine three-point functions of eq.~\eqref{eq:threescales} in $d$ dimensions, and their differential equations run in both ratios.
Our goal is to determine the non-trivial dependence on $z$ and $\bar{z}$ of the amplitudes. As we will show, that part can be expressed in terms of single-valued multiple polylogarithms.

\section{Construction of the transverse integrand}
\label{sec:integrand}

\subsection{Reggeon states and rapidity evolution}
\label{sec:sw}

We use the shock-wave formulation of the high-energy limit
\cite{Balitsky:1995ub,Caron-Huot:2013fea} in the form developed for gravity in
Ref.~\cite{Alessio:2026bdi}, and review only what the construction needs. Each fast particle is
described by a gravitational Wilson line in the other's background. With the incoming momenta parametrised as $p_1^\mu\simeq-\sqrt s\,(1,0,0_\perp)$ and
$p_2^\mu\simeq-\sqrt s\,(0,1,0_\perp)$, the Wilson line at transverse position $b$ is
\begin{equation}\label{eq:WL}
  \tilde\Phi(b)=\exp\Big[\,i\,\frac{\kappa}{\hbar}\sqrt{\frac{s}{2}}\;\tilde W(b)\Big],
\qquad
\tilde W(b)=\int_{-\infty}^{\infty}\!\mathrm dx^{+}\,h_{++}\big(x^{+},0,b\big),
\end{equation}
where $h_{\mu\nu}$ is the graviton field and $\tilde W$ is the \emph{Reggeon} field. We write
$W(q)$ for its transverse Fourier transform and abbreviate the expansion parameter of
eq.~\eqref{eq:WL} as
\begin{equation}\label{eq:gdef}
g= i\,\frac{\kappa}{\hbar}\sqrt{\frac{s}{2}}.
\end{equation}
Expanding eq.~\eqref{eq:WL} in the number of Reggeons gives the external states, one for the
projectile and one for the target, which we label $i$ and $j$ and suppress where no confusion
arises,
\begin{equation}\label{eq:reggeons}
|\Psi(q)\rangle=\sum_{n\ge0}|\psi_n(q)\rangle,
\qquad
|\psi_n(q)\rangle=\frac{g^{n}}{n!}\prod_{r=1}^{n}\int_{q_r}W(q_r)\;
\dhat^{(d)}\Big(q-\sum_rq_r\Big)|0\rangle,
\end{equation}
so $|\psi_n\rangle=\mathcal O(\kappa^{n})$. We write $|\psi_{i,n}\rangle$ for the $n$-Reggeon
component of the projectile state and $\langle\psi_{j,n}|$ for that of the target. At leading order
the Reggeons are free fields with propagator,
\begin{equation}\label{eq:Wprop}
\big\langle W(q)\big|W(q')\big\rangle=-i\hbar\,\frac{\dhat^{(d)}(q-q')}{-q^{2}}
+\mathcal O(G).
\end{equation}
Multi-Reggeon overlaps are given by Wick contractions of eq.~\eqref{eq:Wprop}.

Evolution in rapidity is generated by a Hamiltonian $\hat H$. Crossing forbids mixing between even
and odd Reggeon numbers, and at leading logarithmic accuracy only the number-conserving block
survives,
\begin{equation}\label{eq:Hkk}
\hat H\big|_{\rm LL}=\Rone+\Rtwo,
\end{equation}
with the one-body and two-body operators,
\begin{align}
\Rone &= -\int_{q}\alpha^{(1)}(q)\,W(q)\,\frac{\delta}{\delta W(q)},
\label{eq:R1}\\[2pt]
\Rtwo &= -\frac{\kappa^{2}}{8\pi\hbar}
\int_{\ell,q_1,q_2}\!\!
H_{22}(\ell;q_1,q_2)\;W(q_1{+}\ell)\,W(q_2{-}\ell)\,
\frac{\delta}{\delta W(q_1)}\frac{\delta}{\delta W(q_2)} \,,
\label{eq:R2}
\end{align}
with
\begin{equation}
H_{22}(\ell;q_1,q_2) =\frac{\HGR\big(q_1,\,q_1+\ell;\,q_1+q_2\big)}{q_1^{2}\,q_2^{2}} \,.
\label{eq:H22}
\end{equation}
Here $\delta W(q)/\delta W(q')=\dhat^{(d)}(q-q')$, $\alpha^{(1)}$ is the one-loop graviton
Regge trajectory and $\HGR$ is Lipatov's gravitational
kernel \cite{Lipatov:1982vv}, both recorded in Appendix~\ref{app:kernel}. The operator $\Rone$ dresses a single Reggeon with
its trajectory. It carries the same power of $\hbar$ as $\Rtwo$, so on a state of two or more
Reggeons it produces terms of classical scaling, which factorise in impact-parameter space into
lower-order pieces. The
operator $\Rtwo$ exchanges one soft graviton, of transverse momentum $\ell$, between two Reggeons,
and is the only source of classical logarithms that do not factorise in this way.

Amplitudes are equal-rapidity correlators of the evolved states. For the elastic and the
single-emission cases,
\begin{align}
\frac{i}{2s}\,\Mcal_{2\to2}(s,q^{2})
&=\big\langle\Psi_j(q)\big|\,e^{-\hat H\Lregge}\,\big|\Psi_i(q)\big\rangle,
\label{eq:4ptSW}\\[3pt]
\frac{i}{2s}\,\Mcal^{(\lambda)}_{2\to3}(q_1,k,q_2)\;\dhat^{(d)}\big(k-q_1+q_2\big)
&=\big\langle\Psi_j(q_2)\big|\,e^{-\hat H\Ltwo}\;\hat a^{(\lambda)}(k)\;e^{-\hat H\Lone}\,
\big|\Psi_i(q_1)\big\rangle,
\label{eq:5ptSW}
\end{align}
where $\hat a^{(\lambda)}(k)$ annihilates the observed graviton. Equation~\eqref{eq:5ptSW} is the master
formula of this paper. The emission occurs at its own rapidity and splits the total evolution span
$\Lregge$ into $\Lone$ above and $\Ltwo$ below. Expanding the two
exponentials and retaining the classical terms produces the
decomposition of the amplitude into monomials $\Lone^{a}\Ltwo^{b}$ with $a+b=m$.

\subsection{The emission vertex}
\label{sec:emission}

\begin{figure}[t]
\centering
\begin{tikzpicture}[x=1cm,y=1cm,
  matt/.style={very thick},
  rung/.style={decorate,decoration={snake,amplitude=0.7pt,segment length=3.2pt}},
  emit/.style={decorate,decoration={snake,amplitude=0.9pt,segment length=4pt},red,thick}]
 \begin{scope}
   \draw[matt] (-1.0,1.1)--(1.0,1.1);
   \draw[matt] (-1.0,-1.1)--(1.0,-1.1);
   \draw[rung] (0,1.1)--(0,-1.1);
   \draw[emit] (0,0)--(0.8,0); \fill (0,0) circle (1.6pt);
   \node[red] at (0.72,0.22) {\scriptsize $k$};
   \node[left] at (-0.05,0.55) {\scriptsize $q$};
   \node[left] at (-0.05,-0.55) {\scriptsize $q-k$};
   \node at (0,-1.5) {\scriptsize (a) $\mathcal O(\kappa)$};
 \end{scope}
 \begin{scope}[shift={(3.6,0)}]
   \draw[matt] (-1.1,1.1)--(1.1,1.1);
   \draw[matt] (-1.1,-1.1)--(1.1,-1.1);
   \draw[rung] (0,1.1)--(0,0.22);
   \draw[rung] (-0.16,-0.16)--(-0.5,-1.1);
   \draw[rung] (0.16,-0.16)--(0.5,-1.1);
   \draw[emit] (0.22,0)--(0.95,0);
   \draw[fill=gray!20] (0,0) circle (0.22);
   \node[red] at (0.85,0.22) {\scriptsize $k$};
   \node[left] at (-0.05,0.65) {\scriptsize $q$};
   \node[left] at (-0.45,-0.7) {\scriptsize $q_1'$};
   \node[right] at (0.45,-0.7) {\scriptsize $q_2'$};
   \node at (0,-1.5) {\scriptsize (b) $\mathcal O(\kappa^{2})$};
 \end{scope}
\end{tikzpicture}
\caption{The emission of the observed graviton $k$ (red) from the Reggeons (vertical) between the two fast bodies.
(a) The leading term, eq.~\eqref{eq:OPEGR}: $\hat a^{(\lambda)}(k)$ acts on one Reggeon, $W(q)\to W(q-k)$, with the vertex
$\Vem^{ij}(q,k)$ of eq.~\eqref{eq:VemitTensor}. (b) The next term, $\mathcal O(\kappa^{2})$ in the vertex: the graviton is emitted from a vertex
joining three Reggeons, one on one side of the emission and two on the other, $q=q_1'+q_2'+k$.}
\label{fig:OPE}
\end{figure}
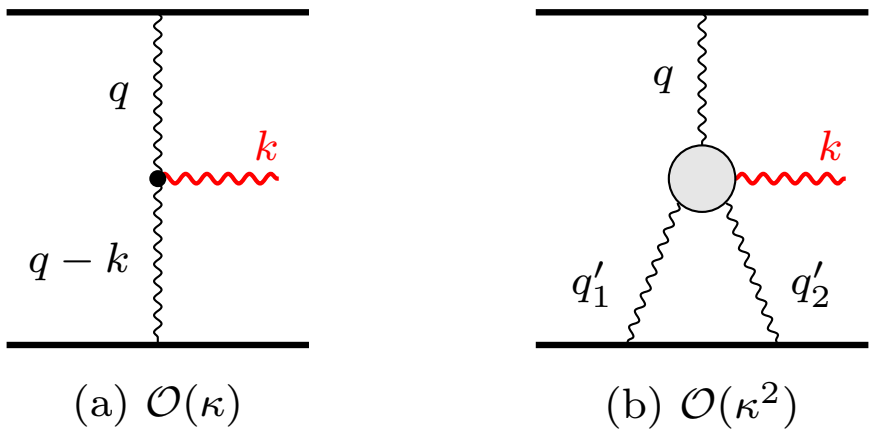

The new ingredient relative to the non-radiative case is the action of $\hat a^{(\lambda)}$ on a Wilson line.
In gravity it reads \cite{Alessio:2026bdi}
\begin{equation}\label{eq:OPEGR}
\hat a^{(\lambda)}(k)\,W(q)\;\sim\;\frac{2\kappa}{\sqrt\hbar}\;W(q-k)\;
\varepsilon^{(\lambda)}_{\mu\nu}(k)
\left[q^{2}\,V^{\mu}(q,k)V^{\nu}(q,k)-\frac{(q-k)^2}{k^{4}}\,k^{\mu}k^{\nu}
\right]+\mathcal O(\kappa^{2}),
\end{equation}
with the eikonal current,
\begin{equation}\label{eq:Vmu}
V^{\mu}(q,k)=\frac{q^{\mu}}{q^{2}}-\frac{k^{\mu}}{k^{2}} .
\end{equation}
Two
properties of eq.~\eqref{eq:OPEGR} are used repeatedly below. It holds at leading order in $\kappa$. The higher orders describe a graviton emitted from a vertex
joining three or more Reggeons (Fig.~\ref{fig:OPE}), a term of the type found in the shock-wave computation of
Ref.~\cite{Blackstad:2026eoa} at second order in the heavy source, and do not contribute at leading
logarithmic accuracy. It also holds only in light-cone gauge, $n_{+}\!\cdot\!\varepsilon=0$
\cite{Alessio:2026bdi}.

Writing $P$ for the transverse momentum of the Reggeon before the emission, the bracket in
eq.~\eqref{eq:OPEGR} defines the emission vertex with its transverse indices left open,
\begin{equation}\label{eq:VemitTensor}
\Vem^{ij}(P,k)=\frac{P^{i}P^{j}}{P^{2}}
-\frac{P^{i}k^{j}+P^{j}k^{i}}{k^{2}}
+\frac{\big(2P\!\cdot\!k-k^{2}\big)k^{i}k^{j}}{k^{4}} .
\end{equation}
Polarisation has components only in the two physical transverse directions, while loop
momenta live in $d$ dimensions. The positive-helicity polarisation is $\varepsilon^{(+)}_{ij}=\varepsilon^{(+)}_i\varepsilon^{(+)}_j$ with $\varepsilon^{(+)i}=(1,i)/\sqrt2$, so that, with $x_{\rm T}=x^1+ix^2$ as in Sec.~\ref{sec:transverse},
$\varepsilon^{(+)}_{ij}x^{i}y^{j}=\frac{1}{2}\,x_{\rm T}\,y_{\rm T}$, and contracting
eq.~\eqref{eq:VemitTensor} gives the scalar form,
\begin{equation}\label{eq:VemitExp}
\Vem^{(+)}(P,k)=
\varepsilon^{(+)}_{ij} \Vem^{ij}(P,k) =
\frac{P_{\rm T}^{2}}{2P^{2}}
-\frac{P_{\rm T}k_{\rm T}}{k^{2}}
+\frac{\big(2P\!\cdot\!k-k^{2}\big)k_{\rm T}^{2}}{2k^{4}} .
\end{equation}
For $\lambda=-$ every polarisation factor $x_{\rm T}$ is replaced by $x_{\rm T}^{*}$; we give
helicity-dependent expressions for $\lambda=+$ only. The polarisation vector is null,
$\varepsilon^{(+)}\!\cdot\varepsilon^{(+)}=0$, so $\varepsilon^{(+)}_{ij}$ is automatically traceless. Note that $\Vem$ carries exactly one Reggeon propagator,
$1/P^{2}$, in its first term. This is accounted for when the propagators are counted in
Sec.~\ref{sec:families}. It is the tensor form \eqref{eq:VemitTensor} that enters the construction
below, for the reason given in Sec.~\ref{sec:tensor}.

The normalisation is fixed at lowest order. Evaluating eq.~\eqref{eq:5ptSW} there, with $g^2$ from
eq.~\eqref{eq:gdef}, the vertex \eqref{eq:OPEGR} and one contraction \eqref{eq:Wprop}, gives the
tree-level five-point amplitude, for $\lambda=+$,
\begin{equation}\label{eq:treeanchor}
\Mcal^{(0)\,(+)}_{2\to3}=-\,\frac{2\kappa^{3}s^{2}}{\hbar^{3/2}}\;
\frac{\Vem^{(+)}(q_1,k)}{q_2^{2}}
=\frac{\kappa^{3}s^{2}}{\hbar^{3/2}}\;\frac{1}{(k_{\rm T}^{*})^{2}}\;
\frac{z-\bar z}{\bar z(z-1)},
\end{equation}
which is the MRK five-point amplitude of Refs.~\cite{Lipatov:1982vv,Alessio:2026bdi} in
the four-dimensional helicity basis. The
last form uses $z=q_{1\rm T}/k_{\rm T}$, $\bar z=q_{1\rm T}^{*}/k_{\rm T}^{*}$ of eq.~\eqref{eq:zzbar}. Since the tree amplitude is real apart from its polarisation factors, the
amplitude for $\lambda=-$ is its complex conjugate. Every
normalisation quoted below is fixed by eq.~\eqref{eq:treeanchor}. 

\subsection{Classical power counting and the selection rule}
\label{sec:counting}

The couplings above carry $\hbar$ explicitly. To count its powers we trade momentum transfers for
wavenumbers, $q\to\hbar\bar q$, following Ref.~\cite{Kosower:2018adc}. A contribution to the momentum-space amplitude is called \emph{classical} if it
then scales as the tree with the same number $n_h$ of emitted gravitons, $\hbar^{-3-n_h/2}$, \emph{superclassical} if it is more singular, and \emph{quantum} if it
is suppressed relative to it. Every classical elastic term scales as $\hbar^{-3}$ and the five-point amplitudes of this paper as $\hbar^{-7/2}$. Superclassical terms are iterations of the eikonal phase
and exponentiate; quantum terms do not contribute to classical observables.
A product of lower-order phases in which one factor is a quantum correction can nevertheless scale classically; these are the
two-particle-reducible terms below.

For non-radiative scattering the classical leading logarithms were identified in
Ref.~\cite{Rothstein:2024nlq}, from the rapidity renormalisation group of Glauber operators, and
in Refs.~\cite{Alessio:2025isu,Alessio:2026bdi}, from iterated three-particle cuts in MRK; the
multi-$H$ structure itself goes back to Refs.~\cite{Amati:1990xe,Amati:2007ak}. We restate the
counting in the operator language just reviewed, because the point of interest here
is that it does not depend on the number of emitted gravitons. A term of the expansion has $n$
Reggeons and $m$ steps of rapidity evolution, each either the exchange of a soft graviton between two
Reggeons or the insertion of the Regge trajectory on one. Together with the classical scaling $n=m+1$
derived below, three conditions characterise the terms that do not factorise,
\begin{enumerate}[label=(C\arabic*),leftmargin=2.9em,itemsep=2pt]
\item\label{it:C1} no Regge-trajectory insertion. On a single Reggeon it is $\mathcal O(\hbar)$;
\item\label{it:C2} no two soft gravitons exchanged between the same pair of Reggeons, which would
close a loop that is absent classically;
\item\label{it:C3} all Reggeons connected to each other through soft gravitons, since a Reggeon or
a group of Reggeons not connected to the rest renders the term superclassical or factorised.
\end{enumerate}
Counting powers of $\hbar$ fixes $n$. The bra and the ket of eq.~\eqref{eq:reggeons} carry
$\hbar^{-n}$ each by eq.~\eqref{eq:gdef}, the contractions of the Reggeons $\hbar^{n}$ by
eq.~\eqref{eq:Wprop}, each step of evolution $\hbar^{-1}$ by eq.~\eqref{eq:R2}, and each emission
$\hbar^{-1/2}$ by eq.~\eqref{eq:OPEGR}. The remaining momentum dependence has dimension $2m-2$ and
becomes $\hbar^{2m-2}$ under $q\to\hbar\bar q$. A term therefore scales as
$\hbar^{\,m-n-2-n_h/2}$: it is classical for $n=m+1$, superclassical for more Reggeons and quantum
for fewer. A trajectory insertion costs the same power of $\hbar$ as an exchange, so $m$ counts both
kinds of step. The classical terms fall into two classes. In the first all three conditions hold:
the $m$ exchanges connect the $n=m+1$ Reggeons through distinct pairs, i.e.\ they form a tree, and
the term is irreducible in impact-parameter space. In the second the term contains a trajectory
insertion, or its exchanges close a cycle, so that the Reggeons fall into groups not connected to
each other. The shortest cycle is a repeated exchange, which violates \ref{it:C2} and at
four loops leaves the third Reggeon untouched. Cycles through three or more Reggeons satisfy
\ref{it:C2} and first occur at $m=3$. The term is then a product of lower-order connected pieces,
the emitting piece evolving over $\Lone$ and $\Ltwo$ separately, each spectator over $\Lregge$. Such terms
factorise in impact-parameter space and are reproduced there by products of lower-order classical and quantum phases
\cite{DiVecchia:2023frv,Buccioni:2026eno}, but in momentum space they have classical scaling and
are part of the classical leading-logarithmic amplitude. The two classes are the 3PR and 2PR parts, named after the two-loop terms of Ref.~\cite{Buccioni:2026eno}, where the 2PR
one is a trajectory on one of the two Reggeons,
\begin{equation}\label{eq:3PR2PR}
\Mcal\big|_{\rm CL,LL}=\Mcal\big|_{\rm 3PR}+\Mcal\big|_{\rm 2PR} \,,
\end{equation}
although we will drop the classical (CL), leading-logarithmic (LL) index, except in Sec.~\ref{sec:waveform}, where the
leading-logarithmic part of the waveform kernel is set apart by a superscript LL.
From four loops on the 2PR part contains both trajectory insertions and repeated exchanges, which
have the same status; at four points Ref.~\cite{Alessio:2026bdi} keeps the 3PR part only. We compute
both parts.

The loop order now follows from counting powers of $\kappa$. A classical term carries $\kappa^{n}$
from each of the bra and the ket of eq.~\eqref{eq:reggeons}, $\kappa^{2}$ per step of evolution, a soft-graviton exchange or a
trajectory insertion alike, and $\kappa$ per emission, so
\begin{equation}\label{eq:kappacount}
\kappa^{\,2n+2m+n_h}\Big|_{n=m+1}=\kappa^{\,4m+2+n_h}
\qquad\text{against}\qquad
\Mcal^{(\ell)}_{2\to2+n_h}=\mathcal O\big(\kappa^{\,2\ell+2+n_h}\big),
\end{equation}
whence $\ell=2m$. Each of the $m$ steps is accompanied by one ordered rapidity integration and
hence by one logarithm. The emitted gravitons sit at fixed rapidities and bring none; they split
the rapidity range into $n_h+1$ intervals, over whose logarithms $\Lone,\dots,\mathsf{L}_{n_h+1}$ the $m$
logarithms are distributed. 
\begin{table}[t]
\centering
\begin{tabular}{llll}
\hline
$m$ & elastic ($n_h=0$) & radiative ($n_h=1$) & logarithms\\
\hline
$1$ & $\ell=2$, $H$, $3$PM, $\mathcal O(G^{3})$
    & $\ell=2$, radiative $H$, $\mathcal O(G^{7/2})$ & degree $1$\\
$2$ & $\ell=4$, $H^{2}$, $5$PM, $\mathcal O(G^{5})$
    & $\ell=4$, radiative $H^{2}$, $\mathcal O(G^{11/2})$ & degree $2$\\
$3$ & $\ell=6$, $H^{3}$, $7$PM, $\mathcal O(G^{7})$
    & $\ell=6$, radiative $H^{3}$, $\mathcal O(G^{15/2})$ & degree $3$\\
\hline
\end{tabular}
\caption{The classical leading-logarithmic tower. Odd loop
orders are empty. ``Degree'' is the degree of the homogeneous polynomial in $\Lregge$ for the elastic
case and in $(\Lone,\Ltwo)$ for the radiative one; each entry has its 3PR and 2PR parts. The entry computed in
this paper is the radiative $H^{2}$.}
\label{tab:tower}
\end{table}
Table~\ref{tab:tower} displays the resulting tower. Since $\ell$ is even, the next
radiative amplitude after the two-loop one \cite{Buccioni:2026eno} is the four-loop amplitude
computed below.

\subsection{Expansion at four loops}
\label{sec:expansion}

Expanding eq.~\eqref{eq:5ptSW} to $\mathcal O(\kappa^{11})$ with two insertions of $\hat H$ and one of
$\hat a^{(\lambda)}$ on three-Reggeon states gives, with the helicity label and the momentum-conserving $\dhat$ suppressed, three terms, according to whether the emission lies
below both insertions in rapidity, between them, or above both,
\begin{equation}\label{eq:4loopsectors}
\frac{i}{2s}\Mcal^{(4)}_{2\to3}
= \frac{\Lone^{2}}{2}\big\langle\psi_{j,3}\big|\hat a\,\hat H^{2}\big|\psi_{i,3}\big\rangle
+\Lone \Ltwo\big\langle\psi_{j,3}\big|\hat H\,\hat a\,\hat H\big|\psi_{i,3}\big\rangle
+\frac{\Ltwo^{2}}{2}\big\langle\psi_{j,3}\big|\hat H^{2}\,\hat a\big|\psi_{i,3}\big\rangle \,.
\end{equation}
Two insertions of $\Rtwo$ on distinct pairs give the 3PR part; every other term,
with $\Rone$ once or twice or with both exchanges on one pair, belongs to the 2PR part. In the 3PR part conditions \ref{it:C1}--\ref{it:C3} are imposed as follows. Three Reggeons
admit three pairs; two ordered exchanges on distinct pairs give, in the notation of Ref.~\cite{Alessio:2025isu},
\begin{equation}\label{eq:counting}
C(3,2)=\frac{3!}{(3-2)!}=6
\end{equation}
topologies, as in the elastic case, and any two distinct pairs out of three automatically connect all three lines, so
\ref{it:C3} is satisfied without further restriction. The emission may attach to any of the three
Reggeon lines.

The prefactor collects the couplings. Each of the bra and the ket
contributes $g^{3}/3!$ from eq.~\eqref{eq:reggeons}, and the Wick contraction of three Reggeons against
three gives $3!$ equal pairings and a factor $(-i\hbar)^{3}=i\hbar^{3}$ from eq.~\eqref{eq:Wprop}. Each
insertion of $\Rtwo$ contributes $-\kappa^{2}/(8\pi\hbar)$ times a factor $2$ from its two
functional derivatives, and the emission contributes $2\kappa/\sqrt\hbar$ from eq.~\eqref{eq:OPEGR}.
Hence
\begin{equation}\label{eq:N4}
\mathcal N_4=
\underbrace{\frac{g^{3}}{3!}\cdot3!\cdot i\hbar^{3}}_{\text{bra}\,\times\,\text{Wick}}
\cdot\underbrace{\frac{g^{3}}{3!}}_{\text{ket}}
\cdot\underbrace{\Big(\!-\frac{\kappa^{2}}{4\pi\hbar}\Big)^{\!2}}_{\Rtwo^{2}}
\cdot\underbrace{\frac{2\kappa}{\sqrt\hbar}}_{\text{emission}}
=\frac{i\,g^{6}\kappa^{5}\hbar^{1/2}}{48\pi^{2}}
=-\frac{i\,\kappa^{11}s^{3}}{384\,\pi^{2}\,\hbar^{11/2}},
\end{equation}
using eq.~\eqref{eq:gdef} in the last step, and
\begin{equation}\label{eq:radH2sum}
\Mcal^{(4)}_{2\to3}\Big|_{\rm 3PR}
\simeq-2is\,\mathcal N_4\sum_{T\in\mathcal T}\ \sum_{\sigma=1}^{3}
\Big[\frac{\Lone^{2}}{2}\,I^{\uparrow\uparrow}_{T,\sigma}
+\Lone \Ltwo\,I^{\uparrow\downarrow}_{T,\sigma}
+\frac{\Ltwo^{2}}{2}\,I^{\downarrow\downarrow}_{T,\sigma}\Big],
\end{equation}
where $\mathcal T$ is the set of the six topologies of eq.~\eqref{eq:counting}, $\sigma$ labels the
Reggeon line carrying the emission, and the arrows record whether each exchange lies above or below
the emission.

\begin{figure}[t]
\centering
\begin{tikzpicture}[scale=1.06,x=1cm,y=1cm,
  matt/.style={very thick},
  wig/.style={decorate,decoration={snake,amplitude=1.0pt,segment length=4.5pt}}]
  \draw[matt] (-3.3,2.15)--(5.3,2.15);
  \draw[matt] (-3.3,-2.15)--(5.3,-2.15);
  \node[draw,circle,fill=gray!20,inner sep=1.4pt] (A) at (-2.0, 1.05) {\small$J$};
  \node[draw,circle,fill=gray!20,inner sep=1.4pt] (B) at ( 0.0, 1.05) {\small$J$};
  \node[draw,circle,fill=gray!20,inner sep=1.4pt] (C) at ( 0.0,-1.05) {\small$J$};
  \node[draw,circle,fill=gray!20,inner sep=1.4pt] (D) at ( 3.0,-1.05) {\small$J$};
  \coordinate (E) at (0,0);
  \draw[wig] (-2.0,2.15)--(A);   \draw[wig] (A)--(-2.0,-2.15);
  \draw[wig] (0,2.15)--(B);  \draw[wig] (B)--(E);  \draw[wig] (E)--(C);  \draw[wig] (C)--(0,-2.15);
  \draw[wig] (3.0,2.15)--(D);    \draw[wig] (D)--(3.0,-2.15);
  \draw[wig,blue,thick] (A)--(B);   \draw[wig,blue,thick] (C)--(D);
  \draw[wig,red,thick] (E)--(1.45,0);
  \fill (E) circle (1.6pt);
  \node at (-2.95,2.47) {$p_1$}; \node at (4.95,2.47) {$p_4$};
  \node at (-2.95,-2.47) {$p_2$}; \node at (4.95,-2.47) {$p_3$};
  \node[blue,above] at (-1.0,1.12) {$\ell_1$};
  \node[blue,above] at ( 2.15,-0.98) {$\ell_2$};
  \node[red,above] at (1.05,0.02) {$k$};
  \node[left] at (-2.08,1.7) {\small$a_1$};
  \node[left] at (-2.08,-0.6) {\small$a_1+\ell_1$};
  \node[left] at (-0.08,1.7) {\small$a_2$};
  \node[left] at (-0.08,0.55) {\small$a_2-\ell_1$};
  \node[left] at (-0.08,-0.55) {\small$a_2-\ell_1-k$};
  \node[right] at (0.04,-1.72) {\small$a_2-\ell_1-k+\ell_2$};
  \node[right] at (3.08,1.7) {\small$q_1-a_1-a_2$};
  \node[right] at (3.08,-1.7) {\small$q_1-a_1-a_2-\ell_2$};
  \node at (-2.0,-2.5) {\scriptsize rung 1}; \node at (0,-2.5) {\scriptsize rung 2};
  \node at (3.0,-2.5) {\scriptsize rung 3};
  \foreach \x in {-1.0,1.5} {\draw[purple,line width=1.1pt] (\x,1.97)--(\x,2.33);
                             \draw[purple,line width=1.1pt] (\x,-2.33)--(\x,-1.97);}
  \draw[purple,line width=1.1pt] (-1.0,0.86)--(-1.0,1.24);
  \draw[purple,line width=1.1pt] (1.5,-1.24)--(1.5,-0.86);
\end{tikzpicture}
\caption{The radiative $H^{2}$ topology, shown for the canonical kernel assignment $T_0$ ($\ell_1$
on the Reggeon pair $(1,2)$, $\ell_2$ on $(2,3)$) with the graviton radiated from the middle
segment of rung~2. The three vertical wavy lines are the Reggeons of eq.~\eqref{eq:slots}, the blobs marked $J$ are the
Lipatov currents \eqref{eq:gravcurr} from which the kernel is built, the two blue lines are the
soft gravitons exchanged by $\Rtwo$, and the red line is the observed graviton. Short
bars mark the two three-particle cuts, one through each soft graviton. The ten family propagators are the eight Reggeon segments drawn together with $\ell_1^{2}$ and $\ell_2^{2}$.
Transverse momentum conservation makes the three upper segments sum to $q_1$ and the three lower
ones to $q_2$.}
\label{fig:radH2}
\end{figure}
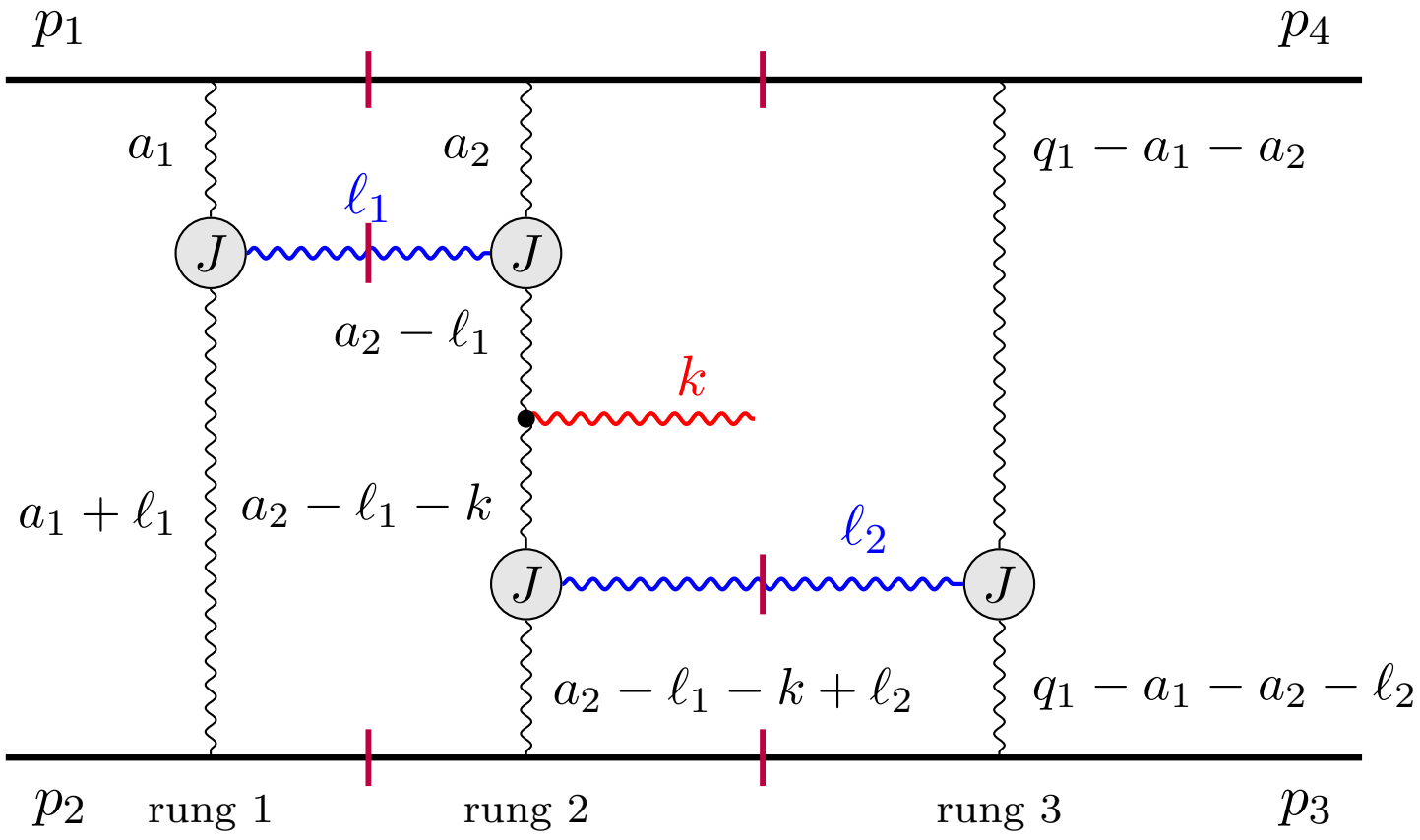

The integrands of $I_{T,\sigma}$ are produced algorithmically in the following way. We first abbreviate the kernel of eq.~\eqref{eq:H22} as
\begin{equation}\label{eq:Kshort}
\Kk\big(p;\ell;q\big)=\HGR\big(p,\;p+\ell;\;q\big)
\;=\;
\vcenter{\hbox{\begin{tikzpicture}[x=1cm,y=1cm,
  wig/.style={decorate,decoration={snake,amplitude=0.8pt,segment length=3.6pt}}]
  \node[draw,circle,fill=gray!20,inner sep=1.2pt] (A) at (0,0) {\scriptsize$J$};
  \node[draw,circle,fill=gray!20,inner sep=1.2pt] (B) at (1.6,0) {\scriptsize$J$};
  \draw[wig] (0,0.9)--(A); \draw[wig] (A)--(0,-0.9);
  \draw[wig] (1.6,0.9)--(B); \draw[wig] (B)--(1.6,-0.9);
  \draw[wig,blue,thick] (A)--(B);
  \node[blue,above] at (0.8,0.05) {\scriptsize$\ell$};
  \node[left] at (-0.05,0.6) {\scriptsize$p$};
  \node[left] at (-0.05,-0.6) {\scriptsize$p+\ell$};
  \node[right] at (1.65,0.6) {\scriptsize$q-p$};
  \node[right] at (1.65,-0.6) {\scriptsize$q-p-\ell$};
\end{tikzpicture}}},
\end{equation}
the three arguments being the Reggeon momentum before the exchange, the soft momentum, and the
total momentum of the Reggeon pair. Represent the three-Reggeon state by the ordered list of
transverse momenta,
\begin{equation}\label{eq:slots}
(\chi_1,\chi_2,\chi_3)=(a_1,\ a_2,\ q_1-a_1-a_2),
\end{equation}
with $a_1,a_2$ two of the four loop momenta. The operators act from the ket, $|\psi_{i,3}\rangle$, towards the bra
(top to bottom in Fig.~\ref{fig:radH2}). Each multiplies the integrand by a factor evaluated on the current slots and
then updates the slots; the update concerns only the operators that follow, not the factors already collected.
\begin{itemize}[leftmargin=1.5em,itemsep=2pt,topsep=3pt]
\item $\Rtwo(\ell)$ on the pair $(i,j)$: factor
$\Kk\big(\chi_i;\ell;\chi_i{+}\chi_j\big)\big/\big(\chi_i^{2}\,\chi_j^{2}\big)$, with the propagators of the two Reggeons
before the exchange; update $\chi_i\to \chi_i+\ell$, $\chi_j\to \chi_j-\ell$;
\item $\hat a(k)$ on slot $\sigma$: factor $\Vem^{ij}(\chi_\sigma,k)$ of eq.~\eqref{eq:VemitTensor}; update
$\chi_\sigma\to \chi_\sigma-k$;
\item after the last operator: factor $\prod_{r=1}^{3}1/(-\chi_r^{2})$, the three contractions \eqref{eq:Wprop}.
\end{itemize}
The
result has ten propagators and four transverse loop integrations,
$\int_{a_1,a_2,\ell_1,\ell_2}$, and is the object drawn in
Fig.~\ref{fig:radH2}.

\subsection{Symmetries: from fifty-four terms to seven integrands}
\label{sec:sym}

The double sum in eq.~\eqref{eq:radH2sum}, the 3PR part, has $6\times9=54$ terms. It collapses in three steps: a
symmetry of the integrand, the coincidence of placements on segments, and a symmetry that holds only
after integration. The status of the two symmetries is summarised in Table~\ref{tab:symhier}.

\subsubsection*{Step 1: $54\to9$, an identity of the integrand}

The symmetric group $S_3$ permuting the three
Reggeon integration variables acts on the six topologies of eq.~\eqref{eq:counting}, and the action is
simply transitive: every topology is the image of the canonical one $T_0$ --- defined in
Fig.~\ref{fig:radH2} as $\ell_1$ on the Reggeon pair $(1,2)$ and $\ell_2$ on $(2,3)$ --- under
exactly one permutation, which also moves the emitting line $\sigma$. Since a permutation of
integration variables leaves the integral invariant,
\begin{equation}\label{eq:Tsum}
\sum_{T\in\mathcal T}\ \sum_{\sigma=1}^{3}I^{s}_{T,\sigma}=6\sum_{\sigma=1}^{3}I^{s}_{T_0,\sigma},
\qquad s\in\{\uparrow\uparrow,\uparrow\downarrow,\downarrow\downarrow\},
\end{equation}
which leaves the nine placements of the emission on $T_0$.
Because eq.~\eqref{eq:R2} assigns $+\ell$ to the first slot and $-\ell$ to the second by index
order, a permutation that reverses a pair is accompanied by $\ell_i\to-\ell_i$.

\subsubsection*{Step 2: nine placements on seven segments}

The topology of Fig.~\ref{fig:radH2} has
seven Reggeon \emph{segments}: rung~1 is split once by $\ell_1$, rung~2 twice by $\ell_1$ and
$\ell_2$, rung~3 once by $\ell_2$. The sum over $\sigma$ in eq.~\eqref{eq:radH2sum} runs over three
rungs in each of three rapidity sectors, i.e.\ nine terms, and these land on the seven segments as
\begin{equation}\label{eq:sectortable}
\begin{array}{lccc}
\hline
\text{sector} & \sigma=1 & \sigma=2 & \sigma=3\\
\hline
\frac{\Lone^{2}}{2}\quad(\uparrow\uparrow,\ \text{emission below both})
  & \text{r1-low} & \text{r2-low} & \text{r3-low}\\
\Lone \Ltwo\quad(\uparrow\downarrow,\ \text{emission between})
  & \text{r1-low} & \text{r2-mid} & \text{r3-up}\\
\frac{\Ltwo^{2}}{2}\quad(\downarrow\downarrow,\ \text{emission above both})
  & \text{r1-up} & \text{r2-up} & \text{r3-up}\\
\hline
\end{array}
\end{equation}
The count drops from nine to seven because a segment spanning two rapidity gaps hosts the emission
in two different sectors with the same transverse integrand: r1-low and r3-up each appear
twice.

\subsubsection*{Step 3: $7\to4$, after integration}

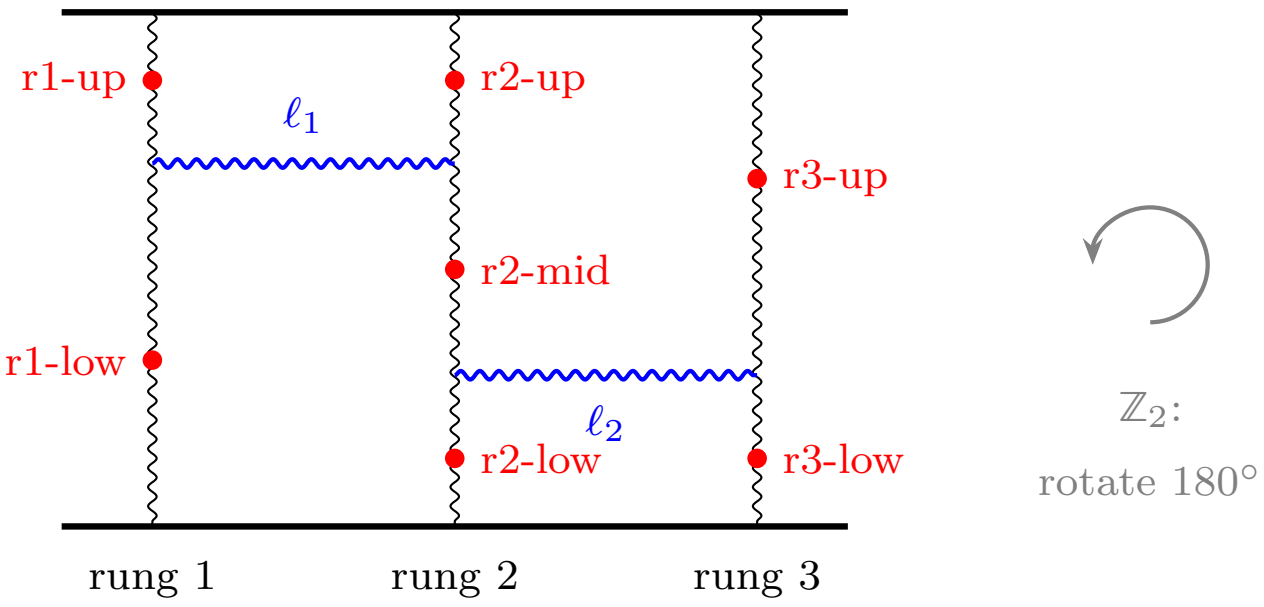
\begin{figure}[t]
\centering
\begin{tikzpicture}[x=1cm,y=1cm,
  matt/.style={very thick},
  rung/.style={decorate,decoration={snake,amplitude=0.8pt,segment length=3.6pt}},
  soft/.style={decorate,decoration={snake,amplitude=0.8pt,segment length=3.6pt},blue,thick},
  dot/.style={circle,fill,inner sep=1.3pt},
  arr/.style={-{Stealth[length=5pt]},thick}]
 \draw[matt] (-0.6,1.7)--(4.6,1.7);
 \draw[matt] (-0.6,-1.7)--(4.6,-1.7);
 \foreach \x in {0,2,4} {\draw[rung] (\x,1.7)--(\x,-1.7);}
 \draw[soft] (0,0.7)--(2,0.7);   \node[blue] at (1,1.02) {\scriptsize $\ell_1$};
 \draw[soft] (2,-0.7)--(4,-0.7); \node[blue] at (3,-1.02) {\scriptsize $\ell_2$};
 \node at (0,-2.05) {\scriptsize rung 1}; \node at (2,-2.05) {\scriptsize rung 2};
 \node at (4,-2.05) {\scriptsize rung 3};
 \node[dot,red] at (0,1.25) {};  \node[red,left=1pt] at (0,1.25) {\scriptsize r1-up};
 \node[dot,red] at (0,-0.6) {};  \node[red,left=1pt] at (0,-0.6) {\scriptsize r1-low};
 \node[dot,red] at (2,1.25) {};  \node[red,right=1pt] at (2,1.25) {\scriptsize r2-up};
 \node[dot,red] at (2,0) {};     \node[red,right=1pt] at (2,0) {\scriptsize r2-mid};
 \node[dot,red] at (2,-1.25) {}; \node[red,right=1pt] at (2,-1.25) {\scriptsize r2-low};
 \node[dot,red] at (4,0.6) {};   \node[red,right=1pt] at (4,0.6) {\scriptsize r3-up};
 \node[dot,red] at (4,-1.25) {}; \node[red,right=1pt] at (4,-1.25) {\scriptsize r3-low};
 \draw[arr,gray] (6.6,-0.35) arc (-90:180:0.38);
 \node[gray,align=center] at (6.6,-1.15)
   {\scriptsize $\mathbb{Z}_2$:\\[-1pt]\scriptsize rotate $180^\circ$};
\end{tikzpicture}

\vspace{4pt}
\begin{tabular}{lc}
\hline
orbit & members\\
\hline
$\mathcal O_1$ & r1-up $\leftrightarrow$ r3-low\\
$\mathcal O_2$ & r1-low $\leftrightarrow$ r3-up\\
$\mathcal O_3$ & r2-up $\leftrightarrow$ r2-low\\
$\mathcal O_4$ & r2-mid (fixed point)\\
\hline
\end{tabular}
\caption{The seven Reggeon segments on which the graviton can be radiated, and the $\mathbb Z_2$ of
eq.~\eqref{eq:Z2} that organises them into four orbits. The rotation is an exact symmetry of the
non-radiative $H^{2}$ integrand; in the radiative case it relates integrated coefficient functions only
(Sec.~\ref{sec:sym}).}
\label{fig:sym4loop}
\end{figure}

The $180^{\circ}$ rotation exchanging
rung~1 with rung~3, up with down, and $\ell_1$ with $\ell_2$ is realised on the loop momenta of the
elastic $T_0$ integrand, with $a_3=q-a_1-a_2$, as
\begin{equation}\label{eq:Z2}
a_1\to a_1{+}a_2{+}\ell_2{-}q,
\quad
a_2\to-a_2{+}\ell_1{-}\ell_2,
\quad
\ell_1\to-\ell_2,
\quad
\ell_2\to-\ell_1,
\quad
q\to-q ,
\end{equation}
an exact symmetry of it. On the radiative graph it permutes the seven segments, with three
two-element orbits and one fixed point (Fig.~\ref{fig:sym4loop}), and on the external momenta it acts
as $q_1\to-q_2$, $q_2\to-q_1$ at fixed $k$. It generates a $\mathbb Z_2$, which is not a symmetry of the
radiative integrand, because it contains the projectile--target reflection, which exchanges $n_{+}$ and
$n_{-}$ and with them the light-cone gauge and the helicity \cite{Abreu:2024xoh}, while the emission
vertex \eqref{eq:OPEGR} is defined in the $n_{+}$ gauge only. It holds as a relation between integrated coefficient functions, under which
$\Lone\leftrightarrow \Ltwo$ and $q_1^{2}\leftrightarrow q_2^{2}$, with the tensor basis of
Sec.~\ref{sec:tensor} remixed (Sec.~\ref{sec:assembly}).

\begin{table}[t]
\centering
\small
\begin{tabular}{clcl}
\hline
step & map & reduction & valid\\
\hline
1 & $S_3$ on the Reggeon variables & $54\to9$ & on the integrand, term by term\\
3 & the $\mathbb Z_2$ of eq.~\eqref{eq:Z2} & $7\to4$ & for integrated coefficient functions\\
\hline
\end{tabular}
\caption{Status of the two symmetries. Only the first holds on the integrand, so all seven
integrands are constructed explicitly; the second relates their integrated form factors, and
supplies three of them from the four orbit representatives.}
\label{tab:symhier}
\end{table}

\subsection{The seven integrands}
\label{sec:sevenintegrands}

Fix the canonical topology $T_0$ of Fig.~\ref{fig:radH2} and abbreviate
\begin{equation}\label{eq:K1def}
a_3= q_1-a_1-a_2,
\qquad
\int=\int_{a_1,a_2,\ell_1,\ell_2} .
\end{equation}
Running the algorithm of Sec.~\ref{sec:expansion} on the four orbit representatives of
Fig.~\ref{fig:sym4loop} gives
\begin{align}
I_{\mathcal O_1}&=-\int
\frac{\Vem^{ij}(a_1,k)\;
\Kk\big(a_1{-}k;\ell_1;a_1{-}k{+}a_2\big)\;
\Kk\big(a_2{-}\ell_1;\ell_2;a_2{-}\ell_1{+}a_3\big)}
{(a_1{-}k)^2\,a_2^{2}\,(a_2{-}\ell_1)^2\,a_3^{2}\;
(a_1{-}k{+}\ell_1)^2(a_2{-}\ell_1{+}\ell_2)^2(a_3{-}\ell_2)^2},
\label{eq:r1-up}\\[4pt]
I_{\mathcal O_2}&=-\int
\frac{\Kk\big(a_1;\ell_1;a_1{+}a_2\big)\;\Vem^{ij}(a_1{+}\ell_1,k)\;
\Kk\big(a_2{-}\ell_1;\ell_2;a_2{-}\ell_1{+}a_3\big)}
{a_1^{2}\,a_2^{2}\,(a_2{-}\ell_1)^2\,a_3^{2}\;
(a_1{+}\ell_1{-}k)^2(a_2{-}\ell_1{+}\ell_2)^2(a_3{-}\ell_2)^2},
\label{eq:r1-low}\\[4pt]
I_{\mathcal O_3}&=-\int
\frac{\Vem^{ij}(a_2,k)\;
\Kk\big(a_1;\ell_1;a_1{+}a_2{-}k\big)\;
\Kk\big(a_2{-}k{-}\ell_1;\ell_2;a_2{-}k{-}\ell_1{+}a_3\big)}
{a_1^{2}(a_2{-}k)^2(a_2{-}k{-}\ell_1)^2a_3^{2}\;
(a_1{+}\ell_1)^2(a_2{-}k{-}\ell_1{+}\ell_2)^2(a_3{-}\ell_2)^2},
\label{eq:r2-up}\\[4pt]
I_{\mathcal O_4}&=-\int
\frac{\Kk\big(a_1;\ell_1;a_1{+}a_2\big)\;\Vem^{ij}(a_2{-}\ell_1,k)\;
\Kk\big(a_2{-}\ell_1{-}k;\ell_2;a_2{-}\ell_1{-}k{+}a_3\big)}
{a_1^{2}\,a_2^{2}\,(a_2{-}\ell_1{-}k)^2\,a_3^{2}\;
(a_1{+}\ell_1)^2(a_2{-}\ell_1{-}k{+}\ell_2)^2(a_3{-}\ell_2)^2} .
\label{eq:r2-mid}
\end{align}
The remaining three segments --- the $\mathbb Z_2$ images of $\mathcal O_1,\mathcal O_2,
\mathcal O_3$, which by Table~\ref{tab:symhier} cannot be obtained from them by a change of
variables --- are generated by the same algorithm and collected in
Appendix~\ref{app:integrands}. Each of the seven has ten propagators: the eight displayed, counting
the one carried inside $\Vem^{ij}$, together with $\ell_1^{2}$ and $\ell_2^{2}$.

\subsection{The two-particle-reducible terms}
\label{sec:2prterms}

\begin{figure}[t]
\centering
\begin{tikzpicture}[scale=0.84,x=1cm,y=1cm,
  matt/.style={very thick},
  rung/.style={decorate,decoration={snake,amplitude=0.8pt,segment length=3.6pt}},
  soft/.style={decorate,decoration={snake,amplitude=0.8pt,segment length=3.6pt},blue,thick},
  emit/.style={decorate,decoration={snake,amplitude=0.8pt,segment length=3.6pt},red,thick}]
 \newcommand{\Traj}[2]{\node[fill=white,circle,inner sep=0pt] at (#1,#2) {$\otimes$};}
 \newcommand{\TPR}[4]{%
   \begin{scope}[shift={(#1,#2)}]
     \draw[matt] (-0.75,0.95)--(1.75,0.95);
     \draw[matt] (-0.75,-0.95)--(1.75,-0.95);
     \foreach \x in {0,0.8,1.6} {\draw[rung] (\x,0.95)--(\x,-0.95);}
     \draw[emit] (0,0)--(-0.72,0);
     \fill (0,0) circle (1.6pt);
     \node[red] at (-0.6,0.2) {\scriptsize $k$};
     #3
     \node at (0.5,-1.42) {\scriptsize #4};
   \end{scope}}
 \TPR{0}{0}{\Traj{1.6}{0.38}\Traj{1.6}{-0.38}}{$E_1^{(0,0)}S_1^{(0,0)}S_1^{(2,0)}$}
 \TPR{3.3}{0}{\Traj{0.8}{0.38}\Traj{1.6}{-0.38}}{$E_1^{(0,0)}S_1^{(1,0)}S_1^{(1,0)}$}
 \TPR{6.6}{0}{\Traj{0}{0.5}\Traj{1.6}{-0.38}}{$E_1^{(1,0)}S_1^{(0,0)}S_1^{(1,0)}$}
 \TPR{9.9}{0}{\Traj{0}{0.5}\Traj{0}{-0.5}}{$E_1^{(2,0)}S_1^{(0,0)}S_1^{(0,0)}$}
 \TPR{13.2}{0}{\draw[soft] (0.8,0.36)--(1.6,0.36); \Traj{1.6}{-0.38}}{$E_1^{(0,0)}S_2^{(1,1)}$}
 \TPR{0}{-3.05}{\draw[soft] (0.8,0.36)--(1.6,0.36); \Traj{0}{0.5}}{$E_1^{(1,0)}S_2^{(0,1)}$}
 \TPR{3.3}{-3.05}{\draw[soft] (0,0.5)--(0.8,0.5); \Traj{1.6}{-0.38}}{$E_2^{(0,1)}S_1^{(1,0)}$}
 \TPR{6.6}{-3.05}{\draw[soft] (0,0.5)--(0.8,0.5); \Traj{0.8}{-0.45}}{$E_2^{(1,1)}S_1^{(0,0)}$}
 \TPR{9.9}{-3.05}{\draw[soft] (0.8,0.36)--(1.6,0.36); \draw[soft] (0.8,-0.36)--(1.6,-0.36);}{$E_1^{(0,0)}S_2^{(0,2)}$}
 \TPR{13.2}{-3.05}{\draw[soft] (0,0.5)--(0.8,0.5); \draw[soft] (0,-0.5)--(0.8,-0.5);}{$E_2^{(0,2)}S_1^{(0,0)}$}
\end{tikzpicture}
\caption{The ten 2PR terms of the four-loop amplitude (Table~\ref{tab:2PR}), one placement each, in
the notation of Figs.~\ref{fig:radH2} and~\ref{fig:sym4loop}: three Reggeons between the two fast
bodies, soft-graviton exchanges $\Rtwo$ (blue), trajectory insertions $\Rone$ ($\otimes$), and the
graviton $k$ (red) emitted from Reggeon~1 at the dot. Rapidity grows upwards: insertions above the
emission come with $\Lone$, those below with $\Ltwo$, those in a spectator with $\Lone+\Ltwo$. The other
placements move the insertions across the emission, onto the other Reggeon of a pair, or the
emission onto another Reggeon of its block.}
\label{fig:2PR}
\end{figure}
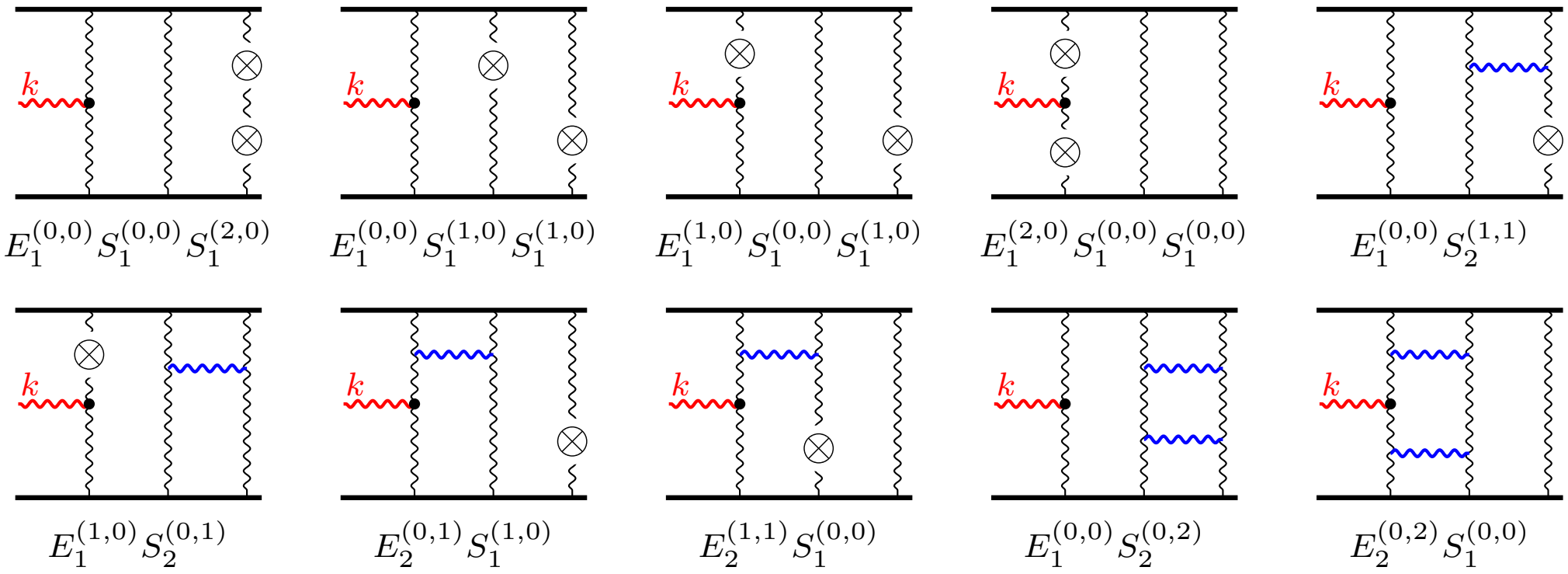

The remaining terms of eq.~\eqref{eq:4loopsectors} contain $\Rone$, or both exchanges on one pair. By
Sec.~\ref{sec:counting} each is a product of connected blocks on disjoint sets of Reggeons: the
\emph{emission block} $E_s^{(i,j)}$, the connected piece on the $s$ Reggeons that include the emitting
one, summed over which of them emits, with $i$ insertions of $\Rone$ and $j$ of $\Rtwo$, and \emph{spectator blocks} $S_s^{(i,j)}$ on the
others. A block on one Reggeon carries trajectory insertions only; a block on $s\ge2$ Reggeons is
connected by its exchanges. With $i+j=2$ in total on three Reggeons this leaves the ten terms of
Table~\ref{tab:2PR}, drawn in Fig.~\ref{fig:2PR}, besides the connected $E_3^{(0,2)}$, which is the
3PR part. The blocks are
\begin{itemize}[leftmargin=1.5em,itemsep=2pt,topsep=3pt]
\item on one Reggeon, known: $E_1^{(0,0)}$, the tree-level emission \eqref{eq:treeanchor}, and
$E_1^{(i,0)}$, the same dressed by the trajectory of the emitting Reggeon; $S_1^{(0,0)}$, an
untouched Reggeon, and $S_1^{(i,0)}$, a Reggeon with $i$ trajectory insertions;
\item with one exchange, known: $E_2^{(0,1)}$, the two-loop radiative $H$, and $S_2^{(0,1)}$, the
non-radiative $H$ diagram;
\item with two steps on a pair: $E_2^{(1,1)}$, $E_2^{(0,2)}$ and $S_2^{(1,1)}$, $S_2^{(0,2)}$, the
radiative and the non-radiative $H$ with a trajectory or a second exchange on their pair. They have as
many steps as Reggeons, are quantum, and are computed here.
\end{itemize}
Insertions in the emission block lie above or below the emission and
come with $\Lone$ or $\Ltwo$ accordingly; those in a spectator come with $\Lregge\simeq\Lone+\Ltwo$, eq.~\eqref{eq:Lsum}.

\begin{table}[t]
\centering
\begin{tabular}{lll}
\hline
$(i,j)$ & five points & four points\\
\hline
$(2,0)$ & $6\,E_1^{(0,0)}S_1^{(0,0)}S_1^{(2,0)}$,\ \ $3\,E_1^{(0,0)}S_1^{(1,0)}S_1^{(1,0)}$, & $3\,S_1^{(0,0)}S_1^{(0,0)}S_1^{(2,0)}$,\\
        & $6\,E_1^{(1,0)}S_1^{(0,0)}S_1^{(1,0)}$,\ \ $3\,E_1^{(2,0)}S_1^{(0,0)}S_1^{(0,0)}$ & $3\,S_1^{(0,0)}S_1^{(1,0)}S_1^{(1,0)}$\\
$(1,1)$ & $3\,E_1^{(0,0)}S_2^{(1,1)}$,\ \ $3\,E_1^{(1,0)}S_2^{(0,1)}$, & $3\,S_1^{(1,0)}S_2^{(0,1)}$,\\
        & $3\,E_2^{(0,1)}S_1^{(1,0)}$,\ \ $3\,E_2^{(1,1)}S_1^{(0,0)}$ & $3\,S_1^{(0,0)}S_2^{(1,1)}$\\
$(0,2)$ & $3\,E_1^{(0,0)}S_2^{(0,2)}$,\ \ $3\,E_2^{(0,2)}S_1^{(0,0)}$ & $3\,S_1^{(0,0)}S_2^{(0,2)}$\\
\hline
\end{tabular}
\caption{The 2PR terms at four loops, with $i$ trajectory insertions and $j$ exchanges, as products of
connected blocks; the integer is the number of assignments of the three Reggeons to the blocks, and
each term enters with that number over $3!$. The four-point terms follow by removing the emission.
The 3PR parts are the connected $E_3^{(0,2)}$ and $S_3^{(0,2)}$.}
\label{tab:2PR}
\end{table}

Every spectator block depends on a single transverse momentum and is therefore a power: the
trajectory is itself a bubble, $\alpha^{(1)}(q)\propto(-q^{2})^{d/2}$, and the elastic blocks are
fixed by their mass dimension. Powers convolve by the generalised bubble (eq.~(A.2) of
Ref.~\cite{Buccioni:2026eno}),
\begin{equation}\label{eq:bubble}
\int_{k}\frac{1}{(-k^{2})^{a_1}\,\big(-(k-\ell)^{2}\big)^{a_2}}
=\big(\mu^{2}e^{\gamma_E}\big)^{\eps}\frac{B_{a_1,a_2}}{(4\pi)^{d/2}}\,\big(-\ell^{2}\big)^{d/2-a_1-a_2},
\end{equation}
with
\begin{equation}
B_{a_1,a_2}=\frac{F(a_1)\,F(a_2)}{F\big(a_1+a_2-\frac{d}{2}\big)},
\qquad
F(a)=\frac{\Gamma\big(\frac{d}{2}-a\big)}{\Gamma(a)},
\end{equation}
valid for any, also non-integer, $a_1,a_2$. The spectators of a term therefore convolve into a
single power of their total momentum $l$, and each term takes the form
\begin{equation}\label{eq:2prterm}
\Mcal^{(4)}_{2\to3}\Big|_{\rm 2PR}\ \ni\ \frac{c_t}{3!}\int_{l}P_t(l)\,
E_t\big(q_1-l,\,k\big),
\qquad
P_t(l)=C_t\,\big(-l^{2}\big)^{\nu_t},
\end{equation}
with $c_t$ the multiplicity of Table~\ref{tab:2PR}, $C_t$ a constant, the product of the spectators'
coefficients and of the factors $B_{a_1,a_2}$ from their convolution, $\nu_t$ an integer plus a multiple of $d/2$, and
$E_t$ the emission block, with momentum $q_1-l$ in and $q_2-l$ out, the spectators carrying $l$ on both sides of the
emission. The spectators' loops are integrated in $P_t$, so $E_t$ keeps only its own: none for $E_1$, whose trajectories
are powers of $q_1-l$ and $q_2-l$, and two or three for $E_2$; each term has one loop more than its emission block.
Removing the emission gives the corresponding four-point terms, which are products of powers and
are known in closed form (Appendix~\ref{app:4pt2pr}). The five-point terms are integrated together with
the 3PR part (Sec.~\ref{sec:classification}), and the tensor decomposition below applies to both parts unchanged.

\subsection{Tensor decomposition}
\label{sec:tensor}

The polarisation is removed by a tensor decomposition. The transverse indices are kept open, using
$\Vem^{ij}$ of eq.~\eqref{eq:VemitTensor}, the only object in the construction that carries them, as the
kernels and the propagators are scalars. After integration $\Mcal^{ij}$ is a symmetric rank-two
tensor built from the two external transverse vectors $q_1,k$ and from the metric $g^{ij}$, hence a
combination of
\begin{equation}\label{eq:tensorbasis}
T_1^{ij}=q_1^{i}k^{j}+q_1^{j}k^{i},
\qquad
T_2^{ij}=q_1^{i}q_1^{j},
\qquad
T_3^{ij}=k^{i}k^{j},
\qquad
T_4^{ij}=g^{ij} .
\end{equation}
This basis is fixed by the external kinematics alone and therefore does not grow with the loop
order: it is the same at two and at four loops. Contracted with the positive-helicity
polarisation of eq.~\eqref{eq:VemitExp}, and with $q_{1\rm T}=z\,k_{\rm T}$, its elements give
\begin{equation}\label{eq:Tcontract}
\varepsilon^{(+)}_{ij}T_1^{ij}=z\,k_{\rm T}^{2},
\qquad
\varepsilon^{(+)}_{ij}T_2^{ij}=\frac{1}{2}\,z^{2}k_{\rm T}^{2},
\qquad
\varepsilon^{(+)}_{ij}T_3^{ij}=\frac{1}{2}\,k_{\rm T}^{2},
\qquad
\varepsilon^{(+)}_{ij}T_4^{ij}=0 .
\end{equation}
The metric splits into its part in the plane of $q_1,k$, which lies in
$\mathrm{span}\{T_1,T_2,T_3\}$, and its part in the remaining $d-2$ directions, which is orthogonal
to $T_1,T_2,T_3$ and to the polarisation. Only the projection of $\Mcal^{ij}$ onto
$\mathrm{span}\{T_1,T_2,T_3\}$ is therefore required. The relevant Gram matrix is
\begin{equation}\label{eq:gram}
G_{ab}=T_a\!\cdot\!T_b=
\begin{pmatrix}
2\big[q_1^{2}k^{2}+(q_1\!\cdot\!k)^{2}\big] &
2q_1^{2}(q_1\!\cdot\!k) &
2k^{2}(q_1\!\cdot\!k)\\[2pt]
\cdot & q_1^{4} & (q_1\!\cdot\!k)^{2}\\[2pt]
\cdot & \cdot & k^{4}
\end{pmatrix},
\qquad
a,b\in\{1,2,3\}.
\end{equation}
Its determinant is
\begin{equation}\label{eq:detG}
\det G=-\frac{1}{32}\,\lambda\big(q_1^{2},k^{2},q_2^{2}\big)^{3}.
\end{equation}
Two features of eq.~\eqref{eq:detG} matter.
It is independent of $d$, so the projectors
\begin{equation}\label{eq:projectors}
P_a^{ij}=(G^{-1})_{ab}\,T_b^{ij},
\qquad
P_a\!\cdot\!T_b=\delta_{ab},
\end{equation}
exist for all $d$; and it vanishes only on the collinear configuration $q_1\parallel k$, which
is the boundary of the physical region. Had the trace
structure $T_4$ been retained, the corresponding $4\times4$ determinant, $(d-2)\det G$, would vanish at $d=2$, the statement that in strictly two dimensions
$g^{ij}$ is not independent of the other three structures. Discarding $T_4$ therefore also
removes a spurious degeneration at $\eps\to0$.

The form factors are obtained by applying the projectors, which act under the loop integrals, and by
eq.~\eqref{eq:Tcontract} they are the coefficients of the contracted amplitude,
\begin{equation}\label{eq:formfactors}
F_a=P_a^{ij}\,\Mcal_{ij},
\qquad
\varepsilon^{(+)}_{ij}\Mcal^{ij}=\frac{1}{2}\,k_{\rm T}^{2}\,\big(2z\,F_1+z^{2}F_2+F_3\big) .
\end{equation}
Contracting $P_a^{ij}$ with the three structures of eq.~\eqref{eq:VemitTensor} converts every free
index into scalar products containing the loop momenta, all of which are linear in the inverse
propagators of the family. Each $F_a$ is
therefore a scalar integral over physical propagators only, and is, up to a power of $-k^{2}$, a function of $d$ and of the two
ratios \eqref{eq:uv}; it does not depend on the helicity. For $\lambda=-$ the prefactor and $z$ in
eq.~\eqref{eq:formfactors} become $k_{\rm T}^{*2}$ and $\bar z$.

\section{Calculation of the integrals}
\label{sec:integrals}

\subsection{The integrals of the amplitude}
\label{sec:classification}

After the projection~\eqref{eq:formfactors}, every form factor is a sum of scalar transverse integrals. They come from two sources: the four orbit representatives
eqs.~\eqref{eq:r1-up}--\eqref{eq:r2-mid} of the 3PR part in Sec.~\ref{sec:sevenintegrands} (the other three segments follow from the
$\mathbb Z_2$ of Sec.~\ref{sec:sym} after integration, Sec.~\ref{sec:amplitude}), and the ten 2PR terms in 
eq.~\eqref{eq:2prterm}. Before the reduction, the sub-loops that can be done in closed form are integrated, as in
the non-radiative case \cite{Alessio:2025isu}. All of them are massless one-loop bubbles, or collapse to bubbles,
and are integrated by the generalised bubble \eqref{eq:bubble}. The trajectory is itself a bubble and the spectators of a 2PR term are powers
(Sec.~\ref{sec:2prterms}). A soft-graviton exchange of the $H^{2}$ topology and the two Reggeon segments adjacent to it close a
one-loop triangle, which the kernel numerator collapses to bubbles. Integrating the sub-loop attached to
one exchange gives
\begin{equation}\label{eq:Iint}
\int_{k_1}
\frac{\HGR(k_1,k_2;\ell)}{k_1^{2}\,k_2^{2}\,(k_1-\ell)^{2}\,(k_2-\ell)^{2}}
=C\,\Big[\,r_{\ell}\,\big(-\ell^{2}\big)^{d/2}+r_{k_2}\big(-k_2^{2}\big)^{d/2}
+r_{k_2-\ell}\,\big(-(k_2-\ell)^{2}\big)^{d/2}\Big],
\end{equation}
with
\begin{equation}
C=\big(\mu^{2}e^{\gamma_E}\big)^{\eps}\frac{B_{1,1}}{(4\pi)^{d/2}},
\end{equation}
where $\ell$ is the total momentum of the pair the kernel acts on, $k_1$, $k_1-\ell$ the two segments before
the exchange and $k_2$, $k_2-\ell$ those after it, and the coefficients $r_p$ are rational in $d$ and in $\ell^{2}$,
$k_2^{2}$ and $(k_2-\ell)^{2}$. The three terms are the three bubbles of the triangle, each leaving the non-integer
power on one of the lines $\ell$, $k_2$, $k_2-\ell$.
For all seven segments we have checked that no genuine triangle survives. Each integration leaves a line whose
index is shifted by a multiple of $d/2$.

We integrate one such sub-loop in every 3PR integral of the four orbit representatives, the one of the second soft graviton $\ell_2$. The kernel numerator reduces it at symbolic $d$ onto
its three bubbles.
Each leaves a single line with index $n-d/2$, with $n$ integer. In the 2PR terms the trajectories and the spectators are integrated, and in
$E_2^{(0,2)}$ the triangle closed by the second kernel is reduced to its bubbles in the same way. After these
integrations every integral of the amplitude has one of two forms,
\begin{itemize}
\item[(a)] a three-loop integral with one line of non-integer index and integer indices elsewhere: the four
3PR representatives and the three terms with an $E_2$ block, whose non-integer line carries the spectator's
or the emitting pair's trajectory, or the bubbles of the second kernel;
\item[(b)] a one-loop triangle on $l$, $q_1-l$ and $q_2-l$ whose lines carry indices $n_r+s_r\eps$ with
$s_1+s_2+s_3=3$, each $\eps$ being a loop already integrated onto that line: the seven terms with an $E_1$
block.
\end{itemize}
A triangle of type (b) is what remains of a sector of type (a) once its two bubbles are integrated, so the
whole amplitude needs only the families of type (a), defined next.

\subsection{Integral families}
\label{sec:families}

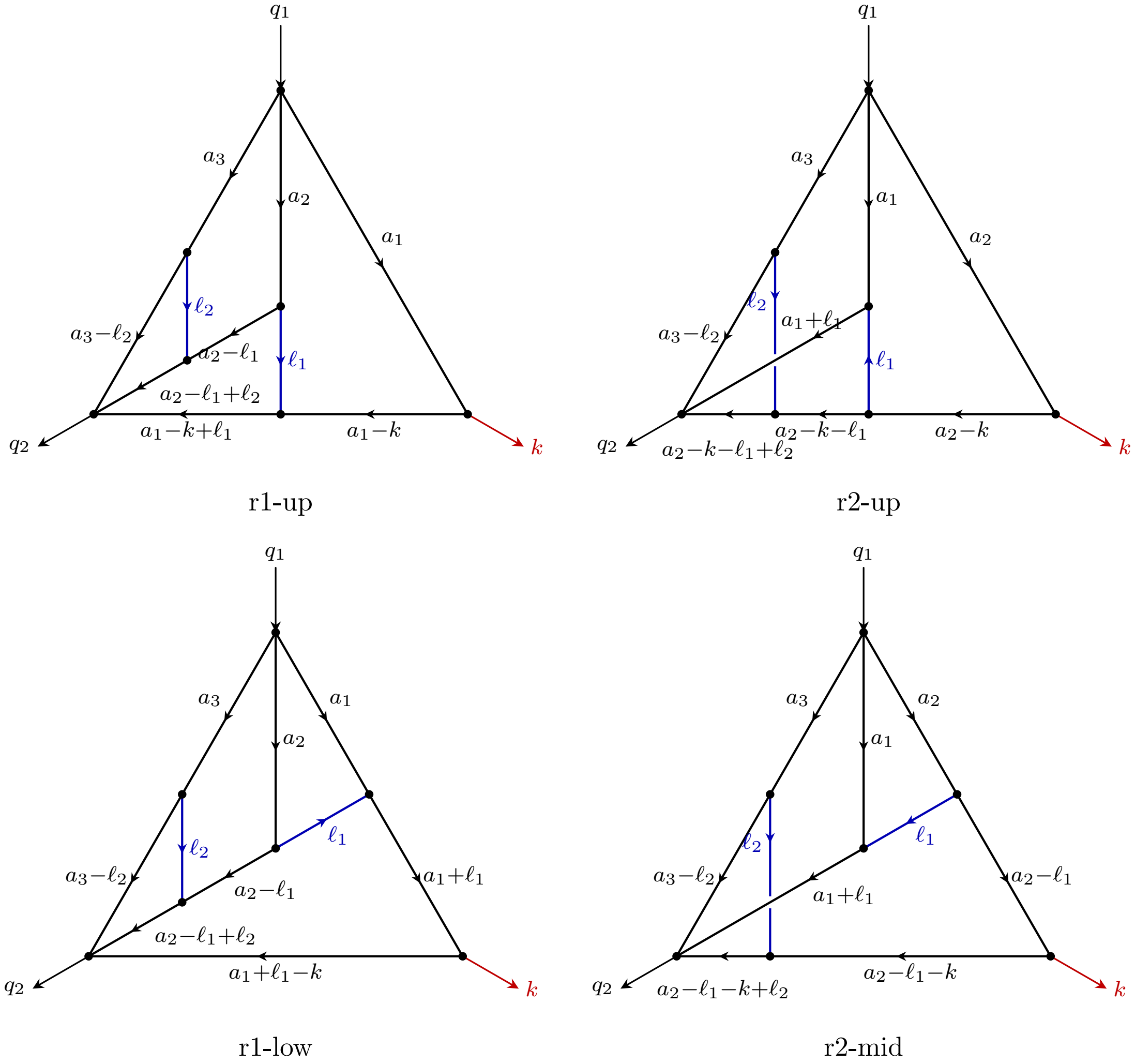
\begin{figure}[t]
\centering
\usetikzlibrary{intersections}
\tikzset{
  ts/.style={x=0.92cm,y=0.92cm,line join=round,line cap=round,
    every node/.style={font=\scriptsize,inner sep=2.2pt}},
  ts prop/.style={thick,postaction={decorate,decoration={markings,
      mark=at position #1 with {\arrow{Stealth[length=3.6pt,width=3.4pt]}}}}},
  ts prop/.default=0.55,
  ts soft/.style={ts prop=#1,blue!70!black},
  ts soft/.default=0.55,
  ts ext/.style={semithick,-{Stealth[length=4pt,width=3.8pt]}},
  ts v/.style={circle,fill,inner sep=1.1pt},
  ts sl/.style={blue!70!black},
}
\newcommand{\tslegs}[1]{%
  \coordinate (T) at (0,3); \coordinate (B) at (-2.6,-1.5); \coordinate (E) at (2.6,-1.5);
  \coordinate (C) at (0,0); \coordinate (Y3) at (-1.3,0.75);
  \draw[ts ext] (0,3.9)--(T) node[pos=0,above] {$q_1$};
  \draw[ts ext] (B)--++(-0.78,-0.45) node[left] {$q_2$};
  \draw[ts ext,red!75!black] (E)--++(0.78,-0.45) node[right] {$k$};
  \draw[ts prop] (T)--(Y3) node[midway,above left] {$a_3$};
  \draw[ts prop] (Y3)--(B) node[midway,left] {$a_3{-}\ell_2$};
  \node at (0,-2.75) {\small #1};
}

\begin{tikzpicture}[ts]
  \tslegs{r1-up}
  \coordinate (X2) at (C); \coordinate (X1) at (0,-1.5); \coordinate (Y2) at (-1.3,-0.75);
  \draw[ts prop] (T)--(E) node[midway,above right] {$a_1$};
  \draw[ts prop] (E)--(X1) node[midway,below] {$a_1{-}k$};
  \draw[ts prop] (X1)--(B) node[midway,below] {$a_1{-}k{+}\ell_1$};
  \draw[ts prop] (T)--(X2) node[midway,right] {$a_2$};
  \draw[ts prop] (X2)--(Y2) node[pos=0.55,below] {$a_2{-}\ell_1$};
  \draw[ts prop] (Y2)--(B) node[pos=0.35,below right=-1pt] {$a_2{-}\ell_1{+}\ell_2$};
  \draw[ts soft] (X2)--(X1) node[midway,right,ts sl] {$\ell_1$};
  \draw[ts soft] (Y3)--(Y2) node[midway,right,ts sl] {$\ell_2$};
  \foreach \p in {T,B,E,X1,X2,Y2,Y3} \node[ts v] at (\p) {};
\end{tikzpicture}\hspace{4mm}
\begin{tikzpicture}[ts]
  \tslegs{r2-up}
  \coordinate (X1) at (C); \coordinate (X2) at (0,-1.5); \coordinate (Y2) at (-1.3,-1.5);
  \draw[ts prop] (T)--(E) node[midway,above right] {$a_2$};
  \draw[ts prop] (E)--(X2) node[midway,below] {$a_2{-}k$};
  \draw[ts prop] (X2)--(Y2) node[midway,below] {$a_2{-}k{-}\ell_1$};
  \draw[ts prop] (Y2)--(B) node[midway,below=7pt] {$a_2{-}k{-}\ell_1{+}\ell_2$};
  \draw[ts prop] (T)--(X1) node[midway,right] {$a_1$};
  \draw[ts soft=0.3,name path=l2] (Y3)--(Y2) node[pos=0.3,left,ts sl] {$\ell_2$};
  \draw[ts soft] (X2)--(X1) node[midway,right,ts sl] {$\ell_1$};
  \path[name path=r1] (X1)--(B);
  \fill[white,name intersections={of=l2 and r1}] (intersection-1) circle (2.2pt);
  \draw[ts prop=0.3] (X1)--(B) node[pos=0.3,above=1pt] {$a_1{+}\ell_1$};
  \foreach \p in {T,B,E,X1,X2,Y2,Y3} \node[ts v] at (\p) {};
\end{tikzpicture}

\vspace{6pt}
\begin{tikzpicture}[ts]
  \tslegs{r1-low}
  \coordinate (X1) at (1.3,0.75); \coordinate (X2) at (C); \coordinate (Y2) at (-1.3,-0.75);
  \draw[ts prop] (T)--(X1) node[midway,above right] {$a_1$};
  \draw[ts prop] (X1)--(E) node[midway,right] {$a_1{+}\ell_1$};
  \draw[ts prop] (E)--(B) node[midway,below] {$a_1{+}\ell_1{-}k$};
  \draw[ts prop] (T)--(X2) node[midway,right] {$a_2$};
  \draw[ts prop] (X2)--(Y2) node[midway,below right=-1pt] {$a_2{-}\ell_1$};
  \draw[ts prop] (Y2)--(B) node[pos=0.35,below right=-1pt] {$a_2{-}\ell_1{+}\ell_2$};
  \draw[ts soft] (X2)--(X1) node[midway,below right=-1pt,ts sl] {$\ell_1$};
  \draw[ts soft] (Y3)--(Y2) node[midway,right,ts sl] {$\ell_2$};
  \foreach \p in {T,B,E,X1,X2,Y2,Y3} \node[ts v] at (\p) {};
\end{tikzpicture}\hspace{4mm}
\begin{tikzpicture}[ts]
  \tslegs{r2-mid}
  \coordinate (X2) at (1.3,0.75); \coordinate (X1) at (C); \coordinate (Y2) at (-1.3,-1.5);
  \draw[ts prop] (T)--(X2) node[midway,above right] {$a_2$};
  \draw[ts prop] (X2)--(E) node[midway,right] {$a_2{-}\ell_1$};
  \draw[ts prop] (E)--(Y2) node[midway,below] {$a_2{-}\ell_1{-}k$};
  \draw[ts prop] (Y2)--(B) node[midway,below=6pt] {$a_2{-}\ell_1{-}k{+}\ell_2$};
  \draw[ts prop] (T)--(X1) node[midway,right] {$a_1$};
  \draw[ts soft=0.3,name path=l2] (Y3)--(Y2) node[pos=0.3,left,ts sl] {$\ell_2$};
  \draw[ts soft] (X2)--(X1) node[midway,below right=-1pt,ts sl] {$\ell_1$};
  \path[name path=r1] (X1)--(B);
  \fill[white,name intersections={of=l2 and r1}] (intersection-1) circle (2.2pt);
  \draw[ts prop=0.3] (X1)--(B) node[pos=0.3,below right=-1pt] {$a_1{+}\ell_1$};
  \foreach \p in {T,B,E,X1,X2,Y2,Y3} \node[ts v] at (\p) {};
\end{tikzpicture}
\caption{The ten-line top sectors of the four families \eqref{eq:familydef}, labelled by the
segment that carries the emission (Fig.~\ref{fig:sym4loop}). Lines are transverse propagators,
with $a_3=q_1-a_1-a_2$, and $q_1$ enters and $q_2$, $k$ leave. The blue lines $\ell_1$, $\ell_2$ are
the soft gravitons, carried at index two in the integrands. In r2-up and
r2-mid the lines $a_1+\ell_1$ and $\ell_2$ cross without a vertex.}
\label{fig:topsectors}
\end{figure}

For each of the four orbit representatives, we define the four-loop family,
\begin{equation}\label{eq:familydef}
I(n_1,\dots,n_{18})=\int_{a_1,a_2,\ell_1,\ell_2}
\ \prod_{r=1}^{18}\ \mathsf D_r^{-n_r},
\end{equation}
where the $\mathsf D_r=-p_r^2$ are eighteen inverse propagators of transverse momenta $p_r$. The first ten are the propagators of
the representative: the eight in its integrand of Sec.~\ref{sec:sevenintegrands}, counting the one inside
$\Vem^{ij}$, together with $\ell_1^{2}$ and $\ell_2^{2}$. They are linearly independent and form the top
sector drawn in Fig.~\ref{fig:topsectors}. Eight auxiliary propagators complete the family. Every
integral of the twelve three-loop families defined below is then, with its non-integer line written back as the bubble \eqref{eq:bubble} it
came from, a four-loop integral with integer indices in the family of its representative. The ten-line top sector itself never occurs, since the kernel numerators
always remove a line.
The reduction in these four-loop families turns out to be too heavy. They serve as the
formal definition of the integrals and are used again for their numerical evaluation in
Sec.~\ref{sec:numeval}.

For a given representative and each of the three bubbles of its $\ell_2$
kernel, all the remaining three-loop integrals lie in one family defined like
eq.~\eqref{eq:familydef}, with twelve inverse propagators, the non-integer line first. Of the other eleven, six or
seven occur as denominators and the rest are irreducible scalar products. These twelve families, three per
representative, hold every integral of the amplitude. The 3PR integrals lie in them by construction. Of the
2PR terms, those with an $E_2$ block give integrals of type (a), each written in one of the twelve families with
its non-integer line as the first line. A sector that does not lie under a top sector of its family is moved by a
unimodular change of loop momenta into one that does, mostly a sector already reached by the 3PR integrals. The one
exception, the seven-line sector~$56$ of Fig.~\ref{fig:masterclasses}, is reduced in a family with it on top (Sec.~\ref{sec:de}). A few sectors reach a family only after a bubble of their
own is integrated and the bubble of the family is written back as a loop, at the cost of a ratio of
$\Gamma$-functions. Each move is checked by the Symanzik
polynomials. Those with an $E_1$ block give the triangles of type (b), which reduce onto the masters of the sector they come from, with factors of
$\Gamma$-functions. We confirmed the identification by direct parametric integration \cite{Giroux:2026tgd}.

The legs $q_1$, $q_2$, $k$ are fixed in the definition of the families and of their masters, and the integrals of
the four representatives are reduced with the legs fixed. Only for some placements of the $E_2$ terms does a change
of loop momenta alone not reach a family. It is then combined with a permutation of the three legs. The masters then
appear at permuted kinematics, $z\mapsto z/(z-1)$, $1-z$, $1/z$, $1/(1-z)$ or $(z-1)/z$, and are rewritten at $z$ by
the functional equations of Appendix~\ref{app:svmpl}. The three segments that are $\mathbb Z_2$ images of the
representatives are not reduced. Their form factors are obtained from those of the representatives.

Scaleless integrals vanish in dimensional regularisation and are dropped, by the full criterion on the
Symanzik polynomials. The amplitude then needs about $7800$ integrals in $130$ sectors of the twelve families,
about $2300$ of them, in $123$ sectors, from the 3PR part.

\subsection{Reduction}
\label{sec:ibp}

The form factors are reduced to master integrals by integration by parts
\cite{Chetyrkin:1981qh,Laporta:2000dsw}, using \texttt{Kira} \cite{Klappert:2020nbg} with the
finite-field reconstruction of \texttt{FireFly} \cite{Klappert:2019emp,Klappert:2020aqs}, family by family and
with a symbolic index on the first line \cite{Lange:2025fba}. The form factors are assembled from the integrals
with \texttt{FiniteFlow} \cite{Peraro:2019svx}. 

Two sectors define the same masters when a change of loop momenta that keeps the integrated line maps one onto
the other with the legs fixed, or does so after the bubbles of both are integrated, up to a ratio of
$\Gamma$-functions. Up to these identifications the masters of the amplitude fall into $56$ sectors with
$N_{\rm MI}=140$ independent masters, at most seven in one sector (Fig.~\ref{fig:masterclasses}). 
Fifty-three sectors, with $130$ masters, are reached by the 3PR integrals,
whose twelve families have $302$ masters in all. The other three, with ten masters, are reached only by
integrals of $E_2^{(0,2)}$. 
We fix one set of masters per sector, integrals without numerators,
and use them, index by index, in every family in which the sector occurs. Kira takes them as its preferred masters, and the set is
stable when the seeds are enlarged. Their sectors are drawn in Fig.~\ref{fig:masterclasses}. 

\subsection{Differential equations}
\label{sec:de}

The derivatives of the fixed masters of Sec.~\ref{sec:ibp} with respect to $u,v$ are reduced back onto them in the same three-loop
families, where Kira raises and lowers the symbolic index. Those of the three sectors reached only by
$E_2^{(0,2)}$ are reduced in a family with their seven-line sector on top. This gives the differential equation of the fixed basis, block lower triangular in the sectors. We bring it to canonical,
$\eps$-factorised form \cite{Henn:2013pwa},
\begin{equation}\label{eq:canonical}
\mathrm d\,\vec J(u,v;\eps)=\eps\,\Big(\sum_{\alpha}A_{\alpha}\,
\mathrm d\log W_{\alpha}(u,v)\Big)\,\vec J(u,v;\eps),
\end{equation}
where $\vec J$ is the canonical basis, the $A_\alpha$ are constant rational matrices, and
$\{W_\alpha\}$ is the alphabet. With the complex $z,\bar z$ of eq.~\eqref{eq:zzbar}, the
alphabet of all $140$ masters is composed of the following letters,
\begin{equation}\label{eq:alphabet}
\{\,z,\ \bar z,\ 1-z,\ 1-\bar z,\ z-\bar z\,\}.
\end{equation}
We write $A_z,\dots,A_{z-\bar z}$ for the matrices of these letters.

The canonical basis is built sector by sector from the integrands. Every massless one-loop bubble is
integrated by eq.~\eqref{eq:bubble}, and the line it leaves keeps its exponent, whose $\eps$ part acts
as a twist. The remaining loops are analysed one at a time for logarithmic forms: in
two-dimensional holomorphic variables where no Gram determinant of a loop vanishes in two
dimensions, and in the loop-by-loop Baikov representation in $d=2-2\eps$
\cite{Frellesvig:2017aai,Chen:2022lzr} where one does. In the latter case the numerators must leave
simple poles only, including at infinity, as well as constant leading singularities. The
candidates are reduced onto the fixed masters by the same tables, and the differential equation of the fixed basis,
transformed, tests their $\eps$-factorisation. It also fixes what the integrands leave open: the rational
normalisations and the strictly triangular $\eps^0$ admixtures inside a sector. The admixtures of lower sectors follow row by row, bottom up
\cite{Lee:2014ioa}, as rational functions of $z,\bar z$ with coefficients rational in $\eps$, solved
as linear algebra, up to sector factors $\nu_S(\eps)$ that are products of $\eps$ and $1+k\eps$.
The transformation between the fixed masters, chosen before the canonical basis was known, and $\vec J$ has
poles in $\eps$. In a refining step we remove them by replacing a few masters by integrals chosen for this purpose\footnote{The canonical basis, and with it the amplitude, does not depend on which fixed
masters are used. The step only means that the $\eps$-expansions of the fixed masters, such as the numerical values of
Sec.~\ref{sec:numeval}, are not needed to the higher orders that poles in the transformation would require.}. After it the
transformation has no pole in $\eps$ in either direction, and only the letters \eqref{eq:alphabet} as kinematic
denominators. A whole-system check against the original differential equation is exact in $\eps$, $z$ and $\bar z$.
The canonical masters are given in the ancillary files.

\subsection{Boundary values and solution}
\label{sec:boundary}

The integrals are Euclidean in the transverse plane. Like Euclidean three-point functions in position space,
which are single-valued and real-analytic on $\mathbb C\setminus\{0,1\}$ \cite{Schnetz:2013hqa}, and the
three-mass triangle \cite{Chavez:2012kn}, they are, on the slice $\bar z=z^*$,
single-valued functions of $z$, singular only at $z=0$ ($q_1\to0$), $z=1$ ($q_2\to0$) and infinity ($k\to0$),
and regular on the collinear line $z=\bar z$. Both properties are conditions on the monodromies of
eq.~\eqref{eq:canonical}. Continuing $\vec J$ along a closed loop $\gamma$ multiplies it by a constant matrix $U_\gamma$,
and for the five loops around $z=0$ and $z=1$, and around $z=\bar z$ at a real point of
each of $(-\infty,0)$, $(0,1)$ and $(1,\infty)$, we need $(U_\gamma-\mathbf 1)\vec J=0$. To first order in $\eps$,
$U_\gamma=\mathbf 1+\eps\,U_{\gamma,1}$, where $U_{\gamma,1}$ is $2\pi i$ times the sum of the residues $A_\alpha$
that $\gamma$ encircles. On the slice $\bar z$ runs around $0$ in the sense opposite to $z$, so the loop around $z=0$
gives $A_z-A_{\bar z}$ and that around $z=1$ gives $A_{1-z}-A_{1-\bar z}$, up to a multiple of $A_{z-\bar z}$ that depends
on how the loop avoids the line $z=\bar z$. Each of the three loops around $z=\bar z$ gives $A_{z-\bar z}$. These three agree
at this order and differ only at higher orders. The loops around $z=0$ and $z=1$, taken off the slice so that they
also wind around $z=\bar z$, already fix all but one constant. The three loops around $z=\bar z$ add the same
first-order conditions and serve as checks. At lowest order the conditions require every $U_{\gamma,1}$ to
annihilate the weight-zero part of the boundary data, which therefore lies in the common kernel,
\begin{equation}\label{eq:freeconst}
\dim\ker\begin{pmatrix}A_{z-\bar z}\\ A_{z}-A_{\bar z}\\ A_{1-z}-A_{1-\bar z}\end{pmatrix}=1 ,
\end{equation}
and at every higher weight the same matrices fix the boundary vector up to a vector of this kernel.
At most one constant, a function of $\eps$, is therefore left free.

We record the boundary data as the regularised values $\vec c$ of $\vec J$ at the origin
$z,\bar z\to0$ ($q_1\to0$), and take the free constant to be that of the simplest sector, sector~$1$ of
Fig.~\ref{fig:masterclasses}, three nested bubbles known in closed form from eq.~\eqref{eq:bubble},
\begin{equation}\label{eq:cexample}
c_1=e^{3\gamma_E\eps}\,B_{1,1}\,B_{1,2-d/2}\,B_{2-d/2,3-d}
=-\frac{5}{2\eps^{3}}+\frac{15\zeta_2}{4\eps}+\frac{295}{2}\zeta_3+\frac{6795}{32}\,\zeta_4\,\eps+\mathcal O(\eps^{2}).
\end{equation}
All other entries of $\vec c$ follow from $c_1$, order by order in $\eps$, through the solution of
eq.~\eqref{eq:canonical}. The path-ordered solution
along $(0,0)\to(0,\bar z)\to(z,\bar z)$, with tangential base points at the origin, factorises,
\begin{equation}\label{eq:mplsolution}
\vec J=\Phi(z,\bar z)\,\vec c,\qquad \Phi=\Phi_2(z;\bar z)\,\Phi_1(\bar z),
\end{equation}
with
\begin{equation}
\Phi_2=\sum_{w\in\{0,1,\bar z\}^*}\eps^{|w|}M_w\,\mathcal G(w;z),\qquad
\Phi_1=\sum_{w\in\{0,1\}^*}\eps^{|w|}N_w\,\mathcal G(w;\bar z),
\end{equation}
where $M_{w_1\cdots w_n}=M_{w_1}\cdots M_{w_n}$ and likewise $N_w$, $M_0=A_z$, $M_1=A_{1-z}$, $M_{\bar z}=A_{z-\bar z}$,
$N_0=A_{\bar z}+A_{z-\bar z}$, $N_1=A_{1-\bar z}$, and the multiple polylogarithms $\mathcal G$
of eq.~\eqref{eq:Gdef}, evaluated numerically with GiNaC \cite{Vollinga:2004sn}.

\begin{figure}
\centering
\begin{tikzpicture}[scale=3.2,>=stealth]
  \draw[->] (0,0)--(1.18,0) node[right] {$z$};
  \draw[->] (0,0)--(0,1.18) node[above] {$\bar z$};
  \draw[densely dotted] (1,0)--(1,1) (0,1)--(1,1);
  \draw[dashed,gray] (0,0)--(1.1,1.1) node[above right,black] {\small $z=\bar z$};
  \node[below left] at (0,0) {$0$};
  \node[below] at (1,0) {$1$};
  \node[left] at (0,1) {$1$};
  \draw[very thick,->] (0,0.06)--(0,0.97) node[midway,left] {$Z_1$};
  \draw[very thick,->] (0.03,1)--(0.8,1) node[midway,above] {$Z_2$};
  \draw[very thick,->] (0.8,1) arc[start angle=180,end angle=270,radius=0.2];
  \node at (0.7,0.88) {$Z_3^{-1}$};
  \fill (0,0.06) circle (0.5pt) node[right] {\small $\vec c$};
  \fill (1,0.8) circle (0.5pt) node[right] {\small $\vec c\,'$};
  \node[right,align=left,font=\small] at (1.25,0.55) {$x=\dfrac{1-z}{1-\bar z}$:\\ $\infty$ on the upper edge,\\ $1$ on $z=\bar z$, $0$ on the right edge};
\end{tikzpicture}
\caption{The path of the connection $\mathcal Z$ of eq.~\eqref{eq:Cpath}, $z$ and $\bar z$ real and independent. $\vec c$ is taken at the
origin for $|z|\ll|\bar z|$, $\vec c\,'$ at $(1,1)$ for $|1-z|\ll|1-\bar z|$. $Z_1$ and $Z_2$ run along the edges, and $Z_3^{-1}$ turns
around the corner in the blown-up variable $x$.}
\label{fig:cpath}
\end{figure}
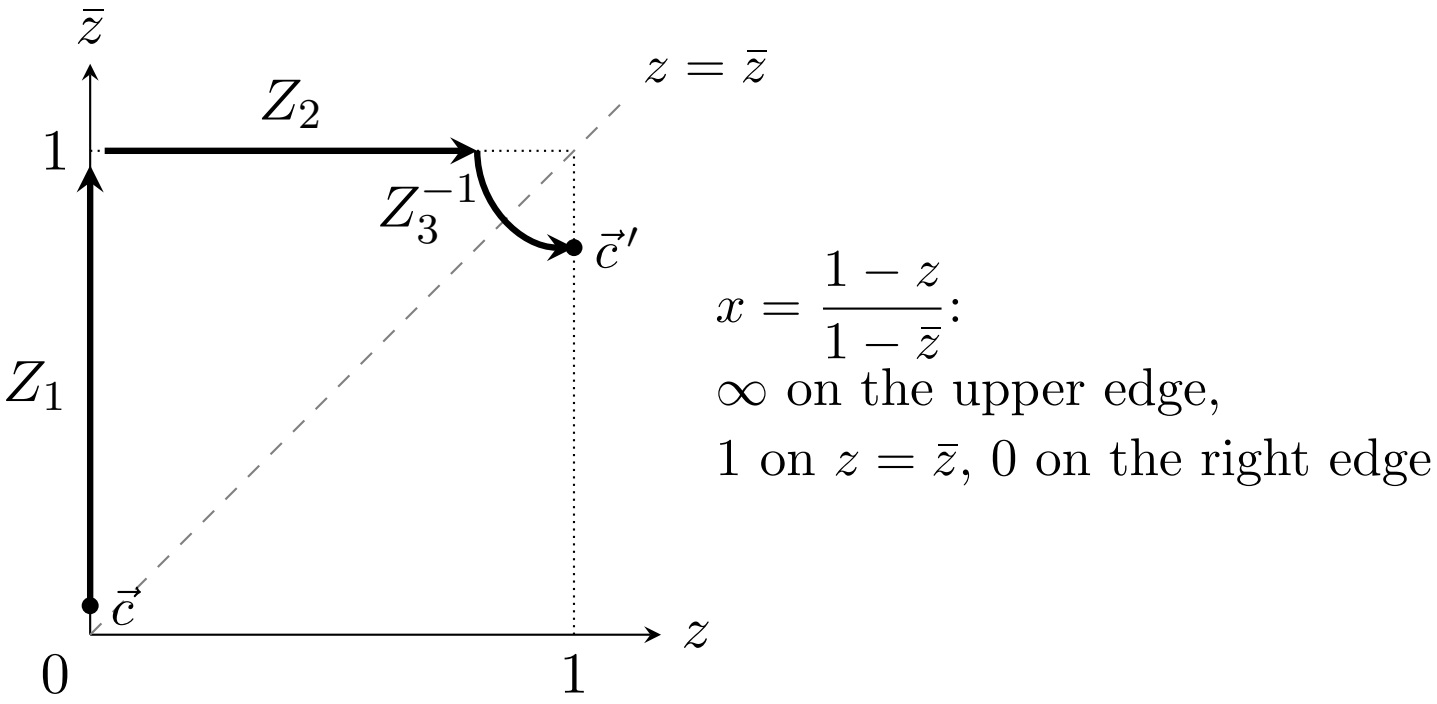

The boundary values follow exactly, up to the free constant, from the monodromies around $z=0$ and $z=1$
alone. Near the origin, for $|z|\ll|\bar z|\ll1$, the factorised solution is
\bnq
\vec J=z^{\eps A_z}\,\bar z^{\eps(A_{\bar z}+A_{z-\bar z})}\,\vec c \, ,
\enq
up to terms that vanish there, and the loop around $z=0$
can be shrunk into this region. The two exponents commute, $[A_z,A_{\bar z}+A_{z-\bar z}]=0$, so its monodromy is
\bnq\label{eq:U0}
U_0=\exp\!\big[2\pi i\eps\,(A_z-A_{\bar z}-A_{z-\bar z})\big],
\enq
exactly in $\eps$, and $U_0\,\vec c=\vec c$ gives the first condition below. The loop around $z=1$ gives the second in
the same way, near the corner $z=\bar z=1$ for $|1-z|\ll|1-\bar z|\ll1$, where its monodromy $U_1$ has the same form with
$A_{1-z}-A_{1-\bar z}-A_{z-\bar z}$ in the exponent and acts on the regularised values $\vec c\,'$ of $\vec J$ at that corner.
The two corners are related by a constant matrix, the connection $\vec c\,'=\mathcal Z\,\vec c$, so
\begin{equation}\label{eq:cexact}
\big(A_z-A_{\bar z}-A_{z-\bar z}\big)\,\vec c=0,\qquad
\big(A_{1-z}-A_{1-\bar z}-A_{z-\bar z}\big)\,\mathcal Z\,\vec c=0 .
\end{equation}
We compute $\mathcal Z$ along the path of Fig.~\ref{fig:cpath}, treating $z$ and $\bar z$ as independent real variables. Any path will do,
since the physical $\vec J$ is invariant under every monodromy. The path has three legs,
\bnq\label{eq:Cpath}
\mathcal Z=Z_3^{-1}Z_2Z_1 ,
\enq
and on each of them only two letters are singular, so the transport is the solution of
\bnq
\mathrm dZ=\eps\,[P_0\,\mathrm d\log x+P_1\,\mathrm d\log(x-1)]\,Z
\enq
in a single variable $x$, normalised at $x=0$ and evaluated at the end $x_0$ of the leg,
\bnq
Z=\sum_w\eps^{|w|}P_w\,\mathcal G_{\rm reg}(w;x_0),
\enq
with $P_{w_1\cdots w_n}=P_{w_1}\cdots P_{w_n}$ and $\mathcal G_{\rm reg}$ the multiple polylogarithms with the logarithmic
divergence at $x_0$ removed by shuffle regularisation. Table~\ref{tab:Cpath} lists the three legs. On the first two, one variable
is pinned to an edge and $z-\bar z$ reduces to $-\bar z$ or $z-1$. At the corner $(1,1)$ the three letters $1-z$, $1-\bar z$ and
$z-\bar z$ vanish together, and the blow-up $x=(1-z)/(1-\bar z)$ separates them, $1-z=x(1-\bar z)$ and $z-\bar z=(1-x)(1-\bar z)$.
The second leg arrives at $x=\infty$ ($|1-\bar z|\ll|1-z|$), and the third turns around the corner to $x=0$, crossing the line
$z=\bar z$ at $x=1$. Normalised at $x=0$, it is $Z_3$ at $x_0=\infty$ run backwards, hence $Z_3^{-1}$ in eq.~\eqref{eq:Cpath}.
The coefficients of $Z_1$ and $Z_2$ are multiple zeta values, those of $Z_3$ multiple zeta values and $i\pi$, the side on which
the leg passes $z=\bar z$ being immaterial since $\vec J$ is regular there. We obtain them with PolyLogTools \cite{Duhr:2019tlz}.
\begin{table}[t]
\centering
\small
\begin{tabular}{clccc}
\hline
leg & variable $x$ & where & $(P_0,P_1)$ & $x_0$\\
\hline
$Z_1$ & $\bar z$ & $z\to0$ & $(A_{\bar z}+A_{z-\bar z},\,A_{1-\bar z})$ & $1$\\
$Z_2$ & $z$ & $\bar z\to1$ & $(A_z,\,A_{1-z}+A_{z-\bar z})$ & $1$\\
$Z_3$ & $(1-z)/(1-\bar z)$ & $z,\bar z\to1$ & $(A_{1-z},\,A_{z-\bar z})$ & $\infty$\\
\hline
\end{tabular}
\caption{The three legs of the connection $\mathcal Z=Z_3^{-1}Z_2Z_1$ of eq.~\eqref{eq:Cpath}: each is a system with the two letters $x$ and
$x-1$, with matrices $P_0$ and $P_1$, normalised at $x=0$ and evaluated at $x_0$.}
\label{tab:Cpath}
\end{table}
For the $130$ masters of the sectors reached by the 3PR integrals, which form a closed
system of their own, the two conditions have rank $129$ at every order in $\eps$, one less than the number of masters, as in eq.~\eqref{eq:freeconst}. With
$\vec c=\eps^{-3}\sum_w\eps^{w}\,\vec c^{\,(w)}$ they fix $\vec c^{\,(w)}$ weight by weight by rational linear algebra, the
$\zeta$ values entering only through $\mathcal Z$, and the one direction left is given by eq.~\eqref{eq:cexample}. Through weight four
every entry is a rational combination of $\zeta$ values of the weight. Weight one vanishes, and weight two is
$-\frac{3}{2}\zeta_2$ times weight zero for every master. As a check, the monodromies of all five loops, evaluated numerically at a base point off the slice,
$(z,\bar z)=(z_0,\tfrac65\bar z_0)$ with $z_0=\tfrac{7}{20}+\tfrac{i}{4}$, so that the loops avoid $z=\bar z$, leave these
values invariant.

The ten masters of the three sectors
reached only by $E_2^{(0,2)}$ close a system of 16 with six masters they share with the $130$, those of sector~$15$
and three products of bubbles, all up to ratios of $\Gamma$-functions. On these 16 alone the same conditions
leave one free direction, which ties together the three products of bubbles: fixing it by one of them predicts the
other two, and both agree with their closed forms at every weight. With the shared masters taken from the $130$,
nothing is left free, and the two systems agree on them. The whole system of $140$ masters therefore has the single free constant of
eq.~\eqref{eq:freeconst}. The full vector is given in the ancillary file.

With these boundary values each order of eq.~\eqref{eq:mplsolution} is single-valued, and the masters are written in
single-valued multiple polylogarithms, as in the analogous problems in gauge theory
\cite{DelDuca:2016lad,Abreu:2024xoh,Brunello:2025rhh}. On the alphabet \eqref{eq:alphabet} a basis up to weight four was
constructed for three-mass triangle integrals in Ref.~\cite{Chavez:2012kn}, and we list it in Appendix~\ref{app:svmpl}. We
rewrite the solution of all $140$ masters in this basis through weight four, by matching symbols \cite{Goncharov:2010jf} and fitting the
$\zeta$-valued remainders. The result agrees with eq.~\eqref{eq:mplsolution} numerically across the transverse plane and is given
in the ancillary file. Each canonical master is $\eps^{-3}\sum_{w}\eps^{w}$ times a combination, with rational-number
coefficients, of products of the basis functions and $\zeta$ values of total weight $w$. The canonical masters are pure,
so no rational function of $u,v$ appears. Through weight four, $21$ of the $130$ masters of the 3PR sectors are
polynomials in $\log u$ and $\log v$ with $\zeta$-valued coefficients, and all but one of them depend on at most one
of the two. Sector~$1$, for instance, depends on $L=\log|1-z|^{2}=\log v$ alone,
\begin{equation}\label{eq:mastersol}
\begin{split}
J_{1}={}&-\frac{5}{2\eps^{3}}+\frac{10L}{\eps^{2}}+\frac{1}{\eps}\Big(-20L^{2}+\frac{15}{4}\zeta_2\Big)
+\frac{80}{3}L^{3}-15\zeta_2L+\frac{295}{2}\zeta_3\\
&+\eps\Big(-\frac{80}{3}L^{4}+30\zeta_2L^{2}-590\zeta_3L+\frac{6795}{32}\zeta_4\Big)+\mathcal O(\eps^{2}).
\end{split}
\end{equation}
The others involve the full basis. $\mathcal P_2$ enters from weight two. Weight three brings $\mathcal P_3(z)$,
$\mathcal P_3(1-z)$, $\zeta_3$ and, through the letter $z-\bar z$, $\mathcal Q_3$ of eq.~\eqref{eq:Q3}, the first function
that is not a single-valued harmonic polylogarithm. Weight four adds $\mathcal P_4$, $\mathcal Q_4^{\pm}$ and $\zeta_4$.

Weight four is all the amplitude needs. The overall factor $B_{1,1}=-2/\eps+\mathcal O(1)$ of the integrated sub-loop \eqref{eq:Iint} multiplies the form factors, so the amplitude at $\eps^0$
needs them at $\eps^1$. The coefficients of the form
factors on $\vec J$ have poles up to $\eps^{-1}$. Since the canonical masters start at $\eps^{-3}$, the form factors at
$\eps^1$ would then need weight five. The $1/\eps$ part of the coefficients, however, annihilates the masters through
weight four, so the form factors at $\eps^0$ have weight three, and at $\eps^1$ the weight-five parts of the masters,
whose boundary values follow from eq.~\eqref{eq:cexact} as well, contribute to the individual form factors but drop out
of the helicity combinations identically, as discussed in Sec.~\ref{sec:assembly}.

\subsection{Numerical evaluation}
\label{sec:numeval}

Independently of the differential equations, the $130$ masters of the 3PR sectors are evaluated at three Euclidean
points, $z=\frac{12}{13}+\frac{18i}{13}$, $\frac{175}{148}+\frac{245i}{148}$ and $\frac{10}{17}+\frac{6i}{17}$, by auxiliary-mass flow
\cite{Liu:2022chg}. This needs integer indices, so each master is written back as a four-loop integral, its
non-integer line replaced by an explicit one-loop bubble,
\begin{equation}\label{eq:lift}
\big(-p^{2}\big)^{d/2-n}
=\big(\mu^{2}e^{\gamma_E}\big)^{-\eps}\frac{(4\pi)^{d/2}}{B_{a,1}}\int_{b}\frac{\big(-p^{2}\big)^{a+1-n}}{\big(-b^{2}\big)^{a}\,\big(-(b-p)^{2}\big)},
\end{equation}
with $a=\max(n-1,1)$, by eq.~\eqref{eq:bubble}. The lifted integral differs from the master by $B_{1,1}/B_{a,1}$, which is rational in $d$. Each sector is put in a four-loop family with
itself as the top sector, so that no higher sector enters the reduction. At every point and every order it
reaches, auxiliary-mass flow agrees with the solution \eqref{eq:mplsolution} to $36$ digits, the precision to which
we evaluate the latter. Since the evaluation does not
use the differential equation, this tests the canonical system, the boundary values of Sec.~\ref{sec:boundary} and
the solution together. 

\section{The classical amplitude at leading logarithmic accuracy}
\label{sec:amplitude}

\subsection{Rapidity integrations}
\label{sec:rapidity}

After the projections \eqref{eq:formfactors} the only rapidity dependence left in
eq.~\eqref{eq:4loopsectors} sits in the ordering constraints. The observed graviton has a fixed rapidity
$y_1$, determined by the external kinematics through eq.~\eqref{eq:MRK5}, and is not integrated.
Each step of evolution, an exchanged soft graviton or a trajectory insertion at rapidity $y'$, is
integrated over the interval permitted by its position relative to the emission, so that
\begin{equation}\label{eq:rapint}
\int_{y_1}^{y_0}\mathrm dy'=y_0-y_1=\log(s_1/|t|)+\mathcal O(1),
\qquad
\int_{y_2}^{y_1}\mathrm dy'=y_1-y_2=\log(s_2/|t|)+\mathcal O(1),
\end{equation}
the $\mathcal O(1)$ terms, $-\log(m_{i\perp}/\sqrt{|t|})$, being beyond leading-logarithmic accuracy.
With $m=2$ the two steps generate the three ordered regions of eq.~\eqref{eq:4loopsectors}, of
volumes $\frac{1}{2}\Lone^{2}$, $\Lone \Ltwo$ and $\frac{1}{2}\Ltwo^{2}$. For a step in a spectator block of the 2PR
part both intervals contribute, and the regions combine into powers of $\Lone+\Ltwo$. Promoting
$\log(s_i/|t|)\mapsto \mathsf{L}_i$ as in eq.~\eqref{eq:L12} fixes the phase convention. At LL accuracy the
result does not depend on it.
At four points the two integrals of eq.~\eqref{eq:rapint} would have merged into the single span
$\log(s/|t|)$, consistently with eq.~\eqref{eq:Lsum}.

\subsection{Assembly}
\label{sec:assembly}

For the 3PR part, insert the segment assignment \eqref{eq:sectortable} into eq.~\eqref{eq:radH2sum}, use
$\sum_{T}=6\,T_0$ from eq.~\eqref{eq:Tsum}, and collect each of the seven segments with its total
logarithmic weight. The result is
\begin{equation}\label{eq:radH2final}
\begin{aligned}
\Mcal^{(4)}_{2\to3}\Big|_{\rm 3PR}\simeq-12\,is\,\mathcal N_4\,\Big\{\;
&\frac{\Lone^{2}}{2}\Big(I_{\text{r2-low}}+I_{\text{r3-low}}\Big)
\;+\;\Lone \Ltwo\,I_{\text{r2-mid}}
\;+\;\frac{\Ltwo^{2}}{2}\Big(I_{\text{r1-up}}+I_{\text{r2-up}}\Big)\\[2pt]
+\;&\Big(\frac{\Lone^{2}}{2}+\Lone \Ltwo\Big)I_{\text{r1-low}}
\;+\;\Big(\Lone \Ltwo+\frac{\Ltwo^{2}}{2}\Big)I_{\text{r3-up}}\;\Big\} \,,
\end{aligned}
\end{equation}
with $\mathcal N_4$ given by eq.~\eqref{eq:N4}, the factor $-12is\,\mathcal N_4=6\cdot(-2is\,
\mathcal N_4)$ carrying the multiplicity of eq.~\eqref{eq:Tsum}, and all seven integrals evaluated at
the canonical topology $T_0$. The two segments appearing with a sum of weights are exactly those
that span two rapidity gaps, as identified below eq.~\eqref{eq:sectortable}. The 2PR part is the sum
of the ten terms \eqref{eq:2prterm}, each collected by its monomial in $\Lone,\Ltwo$. It receives
contributions to all three monomials, since a step in a spectator comes with $\Lone+\Ltwo$.

Expressing each integral through the form factors \eqref{eq:formfactors} and inserting the solutions of
Sec.~\ref{sec:boundary} puts the amplitude \eqref{eq:3PR2PR} in its final form,
\begin{equation}\label{eq:final}
\Mcal^{(4)\,(\lambda)}_{2\to3}
=\frac{\kappa^{11}s^{4}}{\hbar^{11/2}}
\Big[\,\Lone^{2}\,\mathcal A^{(\lambda)}(z,\bar z)+\Lone \Ltwo\,\mathcal B^{(\lambda)}(z,\bar z)
+\Ltwo^{2}\,\mathcal C^{(\lambda)}(z,\bar z)\,\Big],
\end{equation}
each coefficient carrying the three tensor structures of eq.~\eqref{eq:formfactors}. For $\lambda=+$
\begin{equation}\label{eq:Astruct}
\mathcal A^{(+)}=\frac{1}{2}\,k_{\rm T}^{2}\,\big(2z\,F_1^{\mathcal A}+z^{2}F_2^{\mathcal A}+F_3^{\mathcal A}\big),
\end{equation}
and similarly for $\mathcal B$ and $\mathcal C$. For $\lambda=-$, $k_{\rm T}\to k_{\rm T}^{*}$ and $z\to\bar z$ with
the same form factors. Only the helicity combinations
$\mathcal X_{\mathcal A}^{(+)}=2z\,F_1^{\mathcal A}+z^{2}F_2^{\mathcal A}+F_3^{\mathcal A}$, so that
$\mathcal A^{(+)}=\frac{1}{2}\,k_{\rm T}^{2}\,\mathcal X_{\mathcal A}^{(+)}$, enter the amplitude, and we give them directly.
The individual form factors carry, one order beyond the depth needed here, a weight-five piece along
$(F_1,F_2,F_3)\propto\big(-\tfrac12(z+\bar z),1,z\bar z\big)$, the components of $g^{ij}$ on $T_1,T_2,T_3$ in two
dimensions, where $T_4=g^{ij}$ of eq.~\eqref{eq:tensorbasis} is not independent. It is orthogonal to both helicities and
drops out of $\mathcal X^{(\pm)}$ identically, master by master, so that the amplitude through $\eps^{0}$ needs the
canonical masters only through weight four. Each coefficient is the sum of its two parts,
$\mathcal X=\mathcal X^{\rm 3PR}+\mathcal X^{\rm 2PR}$, and we give them separately, since each is invariant under the
$\mathbb Z_2$ below and each has its own soft limit (Sec.~\ref{sec:checks}). We normalise
\begin{equation}\label{eq:Xnorm}
\mathcal X_{\mathcal A}^{(\pm)}=-\frac{r_\Gamma(\eps)}{4096\,\pi^{6}\,\eps}\Big(\frac{4\pi\mu^{2}}{-k^{2}}\Big)^{4\eps}
\Big(\hat{\mathcal X}_{\mathcal A}^{{\rm 3PR}\,(\pm)}+\hat{\mathcal X}_{\mathcal A}^{{\rm 2PR}\,(\pm)}\Big),
\end{equation}
and likewise for $\mathcal B$ and $\mathcal C$, with
\begin{equation}
r_\Gamma(\eps)=e^{\gamma_E\eps}\,\frac{\Gamma(1+\eps)\Gamma(1-\eps)^{2}}{\Gamma(1-2\eps)}=1-\frac{\zeta_2}{2}\,\eps^{2}+\mathcal O(\eps^{3}).
\end{equation}
The $1/\eps$ is the pole of a massless bubble. The first orders
of the 3PR part are, with $L_z=\log|z|^{2}$ and $L_{1-z}=\log|1-z|^{2}$,
\begin{equation}\label{eq:XA}
\begin{split}
\hat{\mathcal X}_{\mathcal A}^{{\rm 3PR}\,(+)}={}&-\frac{\bar z}{4\,\eps^{3}}
+\frac{2+4z+\bar z-12z\bar z-4z^{2}\bar z+4z\bar z^{2}}{8\,\eps^{2}}\\
&+\frac{1}{\eps}\bigg[\bar z\big(L_zL_{1-z}+2\mathcal P_2(z)\big)+\frac{z\bar z(2z^{2}+z-2)}{z-1}\,L_z
-(\bar z-1)(1-z+2z\bar z)\,L_{1-z}\\
&\qquad-\frac{1}{16(z-1)}\big(46-18z-43\bar z-36z^{2}-13z\bar z+4\bar z^{2}\\
&\qquad\qquad+48z^{2}\bar z+12z\bar z^{2}+8z^{3}\bar z-8z^{2}\bar z^{2}\big)
+\frac{3\zeta_2\,\bar z}{8}\bigg]+\mathcal O(\eps^{0}),
\end{split}
\end{equation}
\begin{equation}\label{eq:XB}
\begin{split}
\hat{\mathcal X}_{\mathcal B}^{{\rm 3PR}\,(+)}={}&\frac{1+z-\bar z}{4\,\eps^{3}}
+\frac{7+13z+11\bar z+4z^{2}-24z\bar z-4\bar z^{2}-8z^{2}\bar z+8z\bar z^{2}}{8\,\eps^{2}}\\
&+\frac{1}{\eps}\bigg[-(z-\bar z)\big(L_zL_{1-z}+2\mathcal P_2(z)\big)+2z(\bar z-z+2z\bar z)\,L_z\\
&\qquad-2(\bar z-1)(2-3z-\bar z+2z\bar z)\,L_{1-z}\\
&\qquad+\frac{1}{16}\big(147+149z-29\bar z+4z^{2}-112z\bar z-12\bar z^{2}-16z^{2}\bar z+16z\bar z^{2}\big)\\
&\qquad-\frac{3\zeta_2\,(1+z-\bar z)}{8}\bigg]+\mathcal O(\eps^{0}),
\end{split}
\end{equation}
and those of the 2PR part, with $\mathcal P_2$ the single-valued dilogarithm of Table~\ref{tab:svbasis},
\begin{align}
\hat{\mathcal X}_{\mathcal A}^{{\rm 2PR}\,(+)}={}&\frac{1}{\eps^{3}}\Big[\frac{\bar z\,(-1+11z-5\bar z-4z^{2}-z\bar z+12z^{3}-12z^{2}\bar z)}{4(z-1)}\Big]\notag\\
&+\frac{1}{\eps^{2}}\Big[-\frac{z\bar z\,(-2+z+\bar z+12z^{2}-10z\bar z)}{z-1}\,L_z
+\frac{\bar z(\bar z-1)(5+2z+2z^{2})}{z-1}\,L_{1-z}\notag\\
&\qquad+\frac{1}{24(z-1)}\big(-120+132z+119\bar z-72z^{2}-139z\bar z-27\bar z^{2}\notag\\
&\qquad\qquad+80z^{2}\bar z+27z\bar z^{2}+84z^{3}\bar z-84z^{2}\bar z^{2}\big)\Big]\notag\\
&+\frac{1}{\eps}\Big[\frac{z\bar z\,(-2+z+\bar z+24z^{2}-21z\bar z)}{z-1}\,L_z^{2}\notag\\
&\qquad+\frac{\bar z\,(31-36z-13\bar z+24z^{2}-2z\bar z+z^{2}\bar z)}{2(z-1)}\,L_zL_{1-z}\notag\\
&\qquad-\frac{\bar z(\bar z-1)(7+4z+7z^{2})}{2(z-1)}\,L_{1-z}^{2}\notag\\
&\qquad-\frac{z\bar z\,(-78+40z+35\bar z+28z^{2}-58z\bar z)}{2(z-1)}\,L_z\notag\\
&\qquad-\frac{(\bar z-1)(30-41z-9\bar z+18z^{2}-26z\bar z+30z^{2}\bar z)}{2(z-1)}\,L_{1-z}\notag\\
&\qquad-\frac{\bar z\,\mathcal P_2(z)}{(z-1)(z-\bar z)}\big(-31z+31\bar z+32z^{2}-19z\bar z-13\bar z^{2}\notag\\
&\qquad\qquad-32z^{3}+34z^{2}\bar z-6z\bar z^{2}+7z^{3}\bar z-3z^{2}\bar z^{2}\big)\notag\\
&\qquad+\frac{1}{48(z-1)}\big(-1428+1720z+1243\bar z-1024z^{2}-1635z\bar z-351\bar z^{2}\notag\\
&\qquad\qquad+1136z^{2}\bar z+339z\bar z^{2}+1896z^{3}\bar z-1896z^{2}\bar z^{2}\big)\notag\\
&\qquad-\frac{3\bar z\,(-1+11z-5\bar z-4z^{2}-z\bar z+12z^{3}-12z^{2}\bar z)}{8(z-1)}\,\zeta_2\Big]+\mathcal O(\eps^{0}),\label{eq:XA2PR}
\end{align}
\begin{align}
\hat{\mathcal X}_{\mathcal B}^{{\rm 2PR}\,(+)}={}&\frac{1}{4\eps^{3}}\big(-3-z+13\bar z-26z^{2}+16z\bar z-2\bar z^{2}+24z^{2}\bar z-24z\bar z^{2}\big)\notag\\
&+\frac{1}{\eps^{2}}\Big[-z\,(-15z+13\bar z+13z\bar z-11\bar z^{2})\,L_z\notag\\
&\qquad-(\bar z-1)(4z-2\bar z+11z^{2}-13z\bar z)\,L_{1-z}\notag\\
&\qquad+\frac{1}{24}\big(129-111z-13\bar z-162z^{2}+280z\bar z+6\bar z^{2}\notag\\
&\qquad\qquad+168z^{2}\bar z-168z\bar z^{2}\big)\Big]\notag\\
&+\frac{1}{\eps}\Big[\frac{z}{2}\,(-45z+41\bar z+43z\bar z-37\bar z^{2})\,L_z^{2}\notag\\
&\qquad+\big(2-6z-14\bar z-11z^{2}+34z\bar z-3\bar z^{2}+8z^{2}\bar z-8z\bar z^{2}\big)\,L_zL_{1-z}\notag\\
&\qquad+\frac{\bar z-1}{2}\,(-2+10z-2\bar z+37z^{2}-43z\bar z)\,L_{1-z}^{2}\notag\\
&\qquad+z\,(4-6z-64\bar z+5z\bar z+33\bar z^{2})\,L_z\notag\\
&\qquad-(\bar z-1)(-28-7z+\bar z+33z^{2}+5z\bar z)\,L_{1-z}\notag\\
&\qquad+\frac{2\,\mathcal P_2(z)}{z-\bar z}\big(2z-2\bar z-10z^{2}-6z\bar z+14\bar z^{2}-4z^{3}+37z^{2}\bar z\notag\\
&\qquad\qquad-32z\bar z^{2}+3\bar z^{3}+z^{3}\bar z-4z^{2}\bar z^{2}+z\bar z^{3}\big)\notag\\
&\qquad+\frac{1}{48}\big(1341-1319z+43\bar z-3954z^{2}+5392z\bar z-162\bar z^{2}\notag\\
&\qquad\qquad+3792z^{2}\bar z-3792z\bar z^{2}\big)\notag\\
&\qquad-\frac{3\zeta_2}{8}\big(-3-z+13\bar z-26z^{2}+16z\bar z-2\bar z^{2}+24z^{2}\bar z-24z\bar z^{2}\big)\Big]+\mathcal O(\eps^{0}).\label{eq:XB2PR}
\end{align}
In both parts, for $\lambda=-$, $\hat{\mathcal X}^{(-)}$ follows from $\hat{\mathcal X}^{(+)}$ by $z\leftrightarrow\bar z$, under which the odd
functions of Table~\ref{tab:svbasis} change sign, and $\hat{\mathcal X}_{\mathcal C}$ follows from $\hat{\mathcal X}_{\mathcal A}$
by the $\mathbb Z_2$ map below. The orders $\eps^{0}$ and $\eps^{1}$, which
contain all functions of Table~\ref{tab:svbasis} through weight four, are given in the ancillary file. In each coefficient
of either part the $1/\eps$ term of $\hat{\mathcal X}$ has $\zeta_2$ only as $-\frac{3}{2}\zeta_2$ times its $1/\eps^{3}$ term. The
rational coefficients are singular at $z=\bar z$, where $(z-\bar z)^{2}=\lambda(1,u,v)$ of eq.~\eqref{eq:kallen} vanishes, only with a simple pole and only in
front of functions odd under $z\leftrightarrow\bar z$, which vanish there. The amplitude is regular at collinear kinematics,
as the masters are. The two parts differ in their soft behaviour: the $1/\eps^{3}$ coefficients of $\hat{\mathcal X}^{\rm 2PR}$
grow as $|z|^{3}$ for $z\to\infty$, the leading soft power, those of $\hat{\mathcal X}^{\rm 3PR}$ only as $|z|$ (Sec.~\ref{sec:checks}).

The $\mathbb Z_2$ of Sec.~\ref{sec:sym} relates answers rather than integrands. By
Table~\ref{tab:symhier} the rotation \eqref{eq:Z2} does not act on the integrands, but it does act on the integrated
coefficient functions, where it exchanges
\begin{equation}\label{eq:Z2acts}
\Lone\longleftrightarrow \Ltwo,
\qquad
q_1^{2}\longleftrightarrow q_2^{2}
\qquad\text{i.e.}\qquad
(u,v)\longmapsto(v,u),
\quad z\longmapsto1-z,
\end{equation}
together with a remixing of the basis \eqref{eq:tensorbasis}. On the momenta the rotation is $q_1\to-q_2$,
$q_2\to-q_1$ at fixed $k$, which gives $z=q_{1\rm T}/k_{\rm T}\mapsto1-z$. On the tensor structures it is composed
with the reflection across $k$. Together they give $q_1\to q_1+\beta\,k$ with $\beta=(q_2^{2}-q_1^{2})/k^{2}$, so
that $T_1\to T_1+2\beta\,T_3$, $T_2\to T_2+\beta\,T_1+\beta^{2}T_3$, $T_3\to T_3$, and the image of a set of form factors is
\begin{equation}\label{eq:Z2ff}
F^{\rm img}_a(z)=\sum_{b=1}^{3}M_{ba}(\beta)\,F_b(1-z),
\qquad
M(\beta)=\begin{pmatrix}1&0&2\beta\\ \beta&1&\beta^{2}\\ 0&0&1\end{pmatrix},
\qquad
\beta=1-z-\bar z.
\end{equation}
The swap alone reverses the orientation of the transverse plane: it acts on the tensor structures by a constant matrix,
in a basis built from $q_1$ and $q_2$ a permutation, but exchanges the two helicities. The reflection restores them and
brings in $\beta$. On the helicity components the map is therefore simply $\hat{\mathcal X}_{\mathcal C}^{(+)}(z)=\hat{\mathcal X}_{\mathcal A}^{(-)}(1-z)$, with no prefactor, since
$k_{\rm T}$ is invariant. This determines
$\mathcal C^{(\lambda)}$ from $\mathcal A^{(\lambda)}$ and requires $\mathcal B^{(\lambda)}$ to be invariant. Only the
four orbit representatives are reduced (Sec.~\ref{sec:families}), and eq.~\eqref{eq:Z2ff} supplies r3-low,
r3-up and r2-low as the images of eqs.~\eqref{eq:r1-up}, \eqref{eq:r1-low} and \eqref{eq:r2-up} (see Fig.~\ref{fig:sym4loop}). The map is tested on
eq.~\eqref{eq:r2-mid}, which is its own image: its integrated form factors must be invariant. In fact they are, exactly and analytically in $(z,\bar z)$: the three form factors at every
order through $\eps^{0}$, and $\mathcal X^{(\pm)}$ through $\eps^{1}$. In the 2PR part every term is
computed with all three monomials, except the $\Lone^{2}$ part of $E_2^{(0,2)}S_1^{(0,0)}$, with both exchanges above the
emission, which the map supplies from its $\Ltwo^{2}$ part. For every other term, and for the sum, the map is a test, and it
holds exactly, analytically in $(z,\bar z)$ at every order of $\hat{\mathcal X}^{\rm 2PR}$ and for both helicities. The map was
verified at two loops, against the closed form of Ref.~\cite{Buccioni:2026eno}. At four loops these are its tests.

\subsection{Sanity checks}
\label{sec:checks}

We list the checks in decreasing order of strength, with the ingredient each one tests.

\begin{enumerate}[label=(\roman*),leftmargin=2.2em,itemsep=4pt]
\item Numerical evaluation of the master integrals. The masters are evaluated at three points by
auxiliary-mass flow and agree with the solution to $36$ digits at every order reached (Sec.~\ref{sec:numeval}). This tests
the differential equations, the boundary data and the solution together, independently of the reduction of the form factors.

\item\label{chk:weinberg} The Weinberg soft limit. As the graviton energy $\omega_k\to0$ the amplitude factorises onto
the non-radiative one times the universal soft factor,
\begin{equation}\label{eq:softcheck}
\Mcal^{(4)}_{2\to3}\ \xrightarrow{\ \omega_k\to0\ }\
\varepsilon^{(\lambda)}_{\mu\nu}\,\mathcal S^{\mu\nu}_{1/\omega}(k)\;\Mcal^{(4)}_{2\to2},
\end{equation}
where $\mathcal S^{\mu\nu}_{1/\omega}(k)=\kappa\sum_{i}\eta_i\,p_i^{\mu}p_i^{\nu}/(p_i\!\cdot\!k)$
is Weinberg's soft factor, the sum running over the four massive legs with $\eta_i=\pm1$ for
outgoing and incoming momenta, and $\Mcal^{(4)}_{2\to2}$ is the elastic amplitude. Its 3PR part, from
Ref.~\cite{Alessio:2025isu}, is in our conventions
\begin{equation}\label{eq:H2res}
\Mcal^{(4)}_{H^{2}}(s,q^{2})\simeq
-2G^{5}s^{4}\log^{2}\!\Big(\frac{s}{|t|}\Big)\frac{-q^{2}}{\pi}
\Big(\frac{4\pi\mu^{2}}{-q^{2}}\Big)^{4\eps}
\left[-\frac{1}{\eps^{3}}-\frac{1}{\eps^{2}}-\frac{9}{\eps}
+\frac{2\zeta_2}{\eps}+\frac{2\zeta_3}{\eps}+\mathcal O(1)\right].
\end{equation}
Its 2PR part, a ratio of $\Gamma$-functions, eq.~\eqref{eq:H2res2PR} of Appendix~\ref{app:4pt2pr}, is more singular,
starting at $1/\eps^{4}$: each one-loop trajectory brings its own $1/\eps$, and these poles exponentiate in impact-parameter space.
The soft factor does not mix the two parts, so each satisfies eq.~\eqref{eq:softcheck} on its own. For the
3PR part it tests the prefactor $\mathcal N_4$, the combinatorial weights of eq.~\eqref{eq:radH2final} and the boundary data
of Sec.~\ref{sec:boundary} together, against a known function. In ratios to the trees, which remove the helicity
and sign conventions, eq.~\eqref{eq:softcheck} with $\Lone+\Ltwo\simeq\Lregge$ requires $\mathcal A:\mathcal B:\mathcal C\to1:2:1$ times the
soft factor times the coefficient of $\Lregge^{2}$ in eq.~\eqref{eq:H2res}, at leading power in $|k|/|q_1|$. In multi-Regge
kinematics the soft factor, contracted with $\varepsilon^{(+)}$, is the ratio of the tree \eqref{eq:treeanchor} to the
elastic one, 
\begin{equation}
\Mcal^{(0)}_{2\to2}=\frac{2s}{i}\,g^{2}\,\frac{-i\hbar}{-q_1^{2}}=\frac{\kappa^{2}s^{2}}{\hbar\,|q_{1\rm T}|^{2}} ,
\end{equation}
that is
\begin{equation}\label{eq:softfactor}
\begin{split}
\mathcal S^{(+)}=\frac{\Mcal^{(0)\,(+)}_{2\to3}}{\Mcal^{(0)}_{2\to2}}
&=\frac{\kappa}{\sqrt\hbar}\,\frac{k_{\rm T}}{k_{\rm T}^{*}}\,\frac{z(z-\bar z)}{z-1}\\
&=\frac{\kappa}{\sqrt\hbar}\,\frac{k_{\rm T}}{k_{\rm T}^{*}}\,(z-\bar z)\big[1+\mathcal O(1/z)\big],
\end{split}
\end{equation}
of order $1/|k|$,
with the helicity-two phase $k_{\rm T}/k_{\rm T}^{*}$, odd under $z\leftrightarrow\bar z$ and so vanishing
for collinear $q_1,k$. For $\lambda=-$, it is the complex conjugate. The limit is
$z,\bar z\to\infty$ at fixed $z/\bar z$, and it can be taken analytically: no rational coefficient of the form factors grows faster
than $|z|$, the order of the soft factor itself, so each single-valued polylogarithm enters only through its leading behaviour at
$z\to\infty$, a polynomial in $\log|z|^{2}$ with multiple zeta values as coefficients. Those odd under $z\leftrightarrow\bar z$ vanish there.
The ratio then holds exactly, for every angle of $k$, at every order through $1/\eps$, the last one eq.~\eqref{eq:H2res} gives,
including its $-9+2\zeta_2+2\zeta_3$. The $\log|z|^{2}$ drops out, and every factor of $\pi$ cancels between the two sides. A
numerical evaluation of the full functions at $|z|\to\infty$ confirms it, with corrections falling as $1/|z|$. The order
$\eps^{0}$ of the radiative amplitude then gives the next term of eq.~\eqref{eq:H2res}, i.e. the bracket continues as
\begin{equation}\label{eq:H2O1}
\ldots+\frac{2\zeta_2}{\eps}+\frac{2\zeta_3}{\eps}-45+2\zeta_2+\frac{310}{3}\,\zeta_3+3\zeta_4+\mathcal O(\eps),
\end{equation}
the same for $\mathcal A$, $\mathcal B$ and $\mathcal C$. Expanding the closed forms of the bubble and kite contributions of
Ref.~\cite{Alessio:2025isu} one order further in $\eps$ gives exactly eq.~\eqref{eq:H2O1}. This requires twice the bubble
contribution as printed there,\footnote{Evaluating the bubble contribution from its defining integral in
Ref.~\cite{Alessio:2025isu}, every term reduces to scalar and vector one-loop bubbles, one loop after the other, and the result is
exactly twice the printed closed form, for any $d$. In the normalisation of eq.~\eqref{eq:H2res} its bracket starts as
$-1/(2\eps^{4})+1/\eps^{3}+\ldots$, and the $-1/(2\eps^{4})$ cancels the $+1/(2\eps^{4})$ of the kite contribution.} which is also what makes the $1/\eps^{4}$ cancel and reproduces eq.~\eqref{eq:H2res}.
For the 2PR part it tests the weights of Table~\ref{tab:2PR}, the blocks and the new sectors, against
eq.~\eqref{eq:H2res2PR}, which is known through $\eps^{0}$. We take the ratios to trees built by the same operator rules, so that
no normalisation enters except through eq.~\eqref{eq:H2res2PR}, and the limit is again exact: $\mathcal A:\mathcal B:\mathcal C\to1:2:1$
times the soft factor times eq.~\eqref{eq:H2res2PR}, at every order from $1/\eps^{4}$ to $\eps^{0}$ of the amplitude, for both
helicities and every angle, with no $\log|z|^{2}$ left. It fixes the relative normalisation of the two parts in
eq.~\eqref{eq:Xnorm}.
The leading poles fit the same picture. The non-radiative $H^{2}$ has a $1/\eps^{4}$ that cancels between
bubble-type and kite-type contributions, leaving the $1/\eps^{3}$ of eq.~\eqref{eq:H2res}
\cite{Alessio:2025isu}. The radiative 3PR part does not cancel it: each of $\mathcal A$, $\mathcal B$, $\mathcal C$ has a
$1/\eps^{4}$, the leading terms of eqs.~\eqref{eq:XA} and \eqref{eq:XB} times the bubble's $1/\eps$, with rational coefficients. They
are suppressed by two powers of $|k|/|q_1|$ relative to the leading soft behaviour, so its soft limit starts at
$1/\eps^{3}$ as eq.~\eqref{eq:H2res} does. The 2PR part has a $1/\eps^{4}$ at leading soft power,
$\hat{\mathcal X}_{\mathcal A}^{{\rm 2PR}\,(+)}\to3z\bar z(z-\bar z)/\eps^{3}$ and $\hat{\mathcal X}_{\mathcal B}^{{\rm 2PR}\,(+)}$ twice that as
$z\to\infty$, the image of the leading $6/\eps^{4}$ of eq.~\eqref{eq:H2res2PR}.

\item Reduction to two loops. Removing one step of evolution from eq.~\eqref{eq:4loopsectors}
returns the two-loop amplitude of Appendix~\ref{app:twoloop}, known in closed form
\cite{Buccioni:2026eno}: its 2PR part, one trajectory insertion, and its 3PR part, the radiative $H$,
\begin{equation}\label{eq:radHfinal}
\Mcal^{(2)}_{2\to3}\Big|_{\rm 3PR}\simeq
\frac{i\,\kappa^{7}s^{3}}{8\pi\,\hbar^{7/2}}
\Big[\,\Lone\,\mathcal A^{(\lambda)}_{(2)}+\Ltwo\,\mathcal B^{(\lambda)}_{(2)}\,\Big],
\end{equation}
which is itself anchored on the tree amplitude \eqref{eq:treeanchor}.

\end{enumerate}

\section{Waveforms}
\label{sec:waveform}

The observable associated with eq.~\eqref{eq:final} is the gravitational waveform, i.e. the coefficient of $1/r$ in the expectation value of the metric perturbation at $x^{\mu}=(\tau+r,\,r\hat n)$, with $r\to\infty$ at fixed retarded time $\tau$ \cite{Cristofoli:2021vyo}. At positive frequency its Fourier transform in $\tau$ is fixed by the expectation value of the annihilation operator $a_\lambda(k)$ of a graviton of helicity $\lambda$ and momentum $k=\omega(1,\hat n)$ \cite{Cristofoli:2021vyo,Herderschee:2023fxh}. 
Its $S$-matrix element $\langle p_1'p_2'|a_\lambda(k)\,S|p_1p_2\rangle$
gives the five-point amplitude, which eq.~\eqref{eq:5ptSW} represents at leading logarithmic accuracy by
$\hat a^{(\lambda)}(k)$ at the rapidity of the graviton. With $S=1+iT$ and no graviton in the initial
state, $\langle S^\dagger a_\lambda S\rangle=\langle i\,a_\lambda T+T^\dagger a_\lambda T\rangle$, which is $i$ times the
impact-parameter transform of the kernel \cite{Kosower:2018adc,Cristofoli:2021vyo,Brandhuber:2023hhy},
\begin{equation}\label{eq:kmocW}
\mathcal W_{2\to3}=\Mcal_{2\to3}-i\,C_R,\qquad
C_R=\sum_X\Mcal^*(p_1'p_2'\to X)\,\Mcal(p_1p_2\to X\,k),
\end{equation}
where $p_1,p_2$ and $p_1',p_2'$ are the momenta of the two bodies in the ket and in the bra of the
initial wave packet, $\sum_X$ includes the phase-space integration, and the observed graviton sits in the
amplitude rather than in its conjugate. The cut term starts at one loop. The kernel enters through its transverse Fourier transform in the total transfer, the graviton
momentum remaining in momentum space, with $1/(2s)$ the Jacobian of the two bodies' on-shell conditions,
\begin{equation}\label{eq:btransform}
\widetilde{\mathcal W}^{(\lambda)}_{2\to3}(b;k)
=\int\hd^{d}q_1\,e^{-i\,q_1\cdot b}\;
\frac{\mathcal W^{(\lambda)}_{2\to3}(q_1,k)}{2s} .
\end{equation}

Beyond tree level the waveform is not determined by the five-point amplitude alone. At one loop the
cut term $C_R$ was computed in
Refs.~\cite{Brandhuber:2023hhy,Herderschee:2023fxh,Georgoudis:2023lgf,Elkhidir:2023dco}, and the
infrared-divergent phase is absorbed into the definition of the retarded time
\cite{Herderschee:2023fxh,Georgoudis:2023lgf}. Viewed as an in-in observable, the cut
term turns the principal-value propagators of the time-ordered amplitude into retarded ones, as shown at one loop \cite{Caron-Huot:2023vxl}\footnote{At two loops, the waveform has been computed directly as an in-in observable, with retarded propagators throughout, in the small-velocity expansion \cite{Brunello:2026gii}.}.
Besides
cancelling superclassical terms, it contributes to the classical part of the one-loop master
integrals. At leading logarithmic accuracy in MRK we compute it at two and
four loops.

Counting powers of $G$ relates loop order to waveform order, Table~\ref{tab:waveform}. By
eq.~\eqref{eq:kappacount} the classical leading logarithm at $\ell$ loops is $\log^{\ell/2}(s/|t|)$, at even
$\ell$ only. It enters the waveform kernel at NNLO and N$^{4}$LO, through the amplitude and through its cut
term, and the two cancel,
\begin{equation}\label{eq:kmocnull}
C_R^{\rm LL}=-i\,\Mcal^{\rm LL}_{2\to3},\qquad\text{hence}\qquad \mathcal W^{\rm LL}_{2\to3}=0 .
\end{equation}
At two loops this was stated in Ref.~\cite{Buccioni:2026eno}. There the leading logarithm is imaginary relative to the
tree. At four loops it is real, by eqs.~\eqref{eq:N4} and \eqref{eq:radH2final}. In the multi-Regge
regime the waveform at both orders therefore starts one logarithm down. The rest of this section computes $C_R$.

\begin{table}[h]
\centering
\begin{tabular}{llll}
\hline
amplitude & coupling & waveform order & leading logarithm\\
\hline
$\Mcal^{(0)}_{2\to3}$ & $G^{3/2}$  & LO                 & ---\\
$\Mcal^{(1)}_{2\to3}$ & $G^{5/2}$  & NLO         & ---\\
$\Mcal^{(2)}_{2\to3}$ & $G^{7/2}$  & NNLO       & degree $1$ in $(\Lone,\Ltwo)$\\
$\Mcal^{(4)}_{2\to3}$ & $G^{11/2}$ & N$^{4}$LO  & degree $2$ in $(\Lone,\Ltwo)$\\
\hline
\end{tabular}
\caption{Translation between the five-point amplitude and the waveform. The odd-loop entries carry
no classical leading logarithm, by eq.~\eqref{eq:kappacount}.}
\label{tab:waveform}
\end{table}

\subsection{The amplitudes in the cut term}
\label{sec:kmoccuts}

$C_R$ sums over the intermediate states $X$. A Reggeon carries a spacelike transverse momentum, so an
$s$-channel cut cannot pass through one, nor through a trajectory. A cut
of a leading-logarithmic diagram therefore places a non-empty set $R$ of its Reggeons in $\Mcal(p_1p_2\to Xk)$ and the
non-empty complement $L$ in $\Mcal^*(p_1'p_2'\to X)$. A kernel within $R$ or within $L$ is a loop of that amplitude, a
trajectory stays on the side of its Reggeon, and a kernel joining $R$ to $L$ is cut: its soft graviton is a real particle of $X$. So $X$ consists
of the two bodies and the gravitons of the cut kernels, and the two factors of $C_R$ are amplitudes with real soft
gravitons in MRK. At leading logarithmic accuracy they are given by the same evolution, eq.~\eqref{eq:5ptSW} with one
operator $\hat a$ at the rapidity of each emitted graviton, acting on the Reggeons of that amplitude only. The amplitude
itself rests on the same input: its 3PR integrand is that of iterated three-particle cuts (the bars of
Fig.~\ref{fig:radH2}), which divide it into tree amplitudes, one per Reggeon. At two loops the factors, like these
pieces, are tree amplitudes with up to six legs, whose multi-Regge form has been verified
\cite{Barcaro:2025ifi,Alessio:2026bdi}. At four loops both require it for seven-point trees, $2\to2+3$ in $C_R$ and
its crossing $2+\ell_1\to2+k+\ell_2$ on the Reggeon that carries both exchanges and the emission in $\Mcal$, where it is
assumed, as it is by eq.~\eqref{eq:5ptSW} beyond tree level.

Each factor is therefore computed by the algorithm of Sec.~\ref{sec:expansion} on the states of its own Reggeons. A
cut graviton of transverse momentum $\ell_c$ is emitted by the rule for $\hat a(k)$ with $\ell_c$ in place of $k$, its
tensor indices left open: factor $\Vem^{ij}(\chi_r,\ell_c)$, update $\chi_r\to\chi_r-\ell_c$. Since $\Mcal(p_1'p_2'\to X)$
carries the transfer from $p_1',p_2'$ to $X$, its Reggeons start from $-\chi_r$, $r\in L$, where the uncut diagram has
$\chi_r$.

The sum over $X$ integrates the momentum and rapidity of every cut graviton and sums its polarisations, for a graviton
with transverse polarisations in $d$ dimensions,
\begin{equation}\label{eq:polsum}
\sum_\lambda\varepsilon^{(\lambda)}_{ij}\varepsilon^{(\lambda)*}_{kl}=\Pi_{ij,kl}
=\frac12\big(\delta_{ik}\delta_{jl}+\delta_{il}\delta_{jk}\big)-\frac1d\,\delta_{ij}\delta_{kl}.
\end{equation}
A cut kernel thus becomes the product of two emission vertices sewn by $\Pi$. The vertex \eqref{eq:VemitTensor} is
traceless, so the trace term of $\Pi$ drops, and the result is the kernel itself,
\begin{equation}\label{eq:kernelfact}
\frac{\Kk\big(\chi_i;\ell;\chi_i+\chi_j\big)}{\chi_i^{2}\,\chi_j^{2}}
=4\,\Vem(\chi_i,-\ell)\cdot\Pi\cdot\Vem(\chi_j,\ell),
\end{equation}
in any $d$, as follows by expanding both sides in the scalar products of $\chi_i$, $\chi_j$ and $\ell$. The two
vertices are those of the cut: the graviton has momentum $-\ell$, and the Reggeon in $L$ emits it from $-\chi_j$, with
$\Vem(-\chi_j,-\ell)=\Vem(\chi_j,\ell)$. The normalisations agree as well. A cut graviton brings its phase-space measure,
\begin{equation}
\hd^{D}\ell\,\dhat_{+}(\ell^{2})=\frac12\,\hd y\,\hd^{d}\ell=\mathrm dy\,\hd^{d}\ell/(4\pi),
\end{equation}
with $\hd y=\mathrm dy/(2\pi)$ \cite{Alessio:2026bdi}, and the
couplings $2\kappa/\sqrt\hbar$ of eq.~\eqref{eq:OPEGR} in the two amplitudes, where the uncut diagram has, from
$e^{-\hat H\Lregge}$, $\mathrm dy$ times the coefficient $\kappa^2/(8\pi\hbar)$ of $-\Rtwo$ and a factor $2$ from its
two functional derivatives. The Jacobian $1/(2s)$ of the two bodies cancels the second factor $2s$ of
$\Mcal=(2s/i)\langle\cdots\rangle$. With the factor $4$ of eq.~\eqref{eq:kernelfact},
\begin{equation}\label{eq:cutnorm}
\frac{1}{4\pi}\Big(\frac{2\kappa}{\sqrt\hbar}\Big)^{2}\cdot\frac14=2\cdot\frac{\kappa^{2}}{8\pi\hbar},
\end{equation}
for every cut graviton. So a cut and its uncut diagram have the same transverse integrand
and the same real factors, and $C_R$ differs from $\Mcal$ only by the phases of its cuts, counted next. 

Each Reggeon carries $g^{2}(-i\hbar)$, from the couplings \eqref{eq:gdef} at its two ends and its propagator
\eqref{eq:Wprop}: a phase $i$ in an amplitude and $-i$ in a conjugate amplitude. Every other factor is real at leading
logarithmic accuracy: the kernel, the trajectory, the emission vertices up to their polarisations, the transverse
integrands, and the rapidity logarithms, whose phases first matter one logarithm down. Choosing which Reggeons go to
$L$, together with the $1/|R|!$ and $1/|L|!$ of the states \eqref{eq:reggeons} on the two sides, gives each cut the
weight $1/n!$ of the uncut diagram, since the labels of $L$ can be chosen in $\binom{n}{|L|}=n!/(|R|!\,|L|!)$ ways. The uncut diagram with $n$ Reggeons has the phase $-i\cdot i^n$, the $-i$ from
$\Mcal=(2s/i)\langle\cdots\rangle$. A cut has $i^{|R|}(-i)^{|L|}$, the $-i$ of $\Mcal$ cancelling against the $+i$ of
$\Mcal^*$. A cut and its uncut diagram therefore differ only by these phases, listed in Table~\ref{tab:kmocphase} for
the two orders computed here.

\begin{table}[t]
\centering
\begin{tabular}{cccccc}
\hline
loops & $n$ & uncut, $\Mcal$ & $-i\Mcal$ & $|L|$ & cut, relative to $-i\Mcal$\\
\hline
two  & 2 & $i$  & $1$ & 1 & $1/1=+1$\\
four & 3 & $-1$ & $i$ & 1 & $i/i=+1$\\
     &   &      &     & 2 & $-i/i=-1$\\
\hline
\end{tabular}
\caption{Phases of a diagram with $n$ Reggeons, $-i\cdot i^n$, and of its cuts with $|L|$ Reggeons in the conjugate
amplitude, $i^{n-|L|}(-i)^{|L|}$. The transverse integrands, the real factors and the weights $1/n!$ agree.}
\label{tab:kmocphase}
\end{table}

Each amplitude orders only its own operators, and a cut graviton has one rapidity in both. The product of the two
orderings is the union of the cells of their interleavings. Each cell is one total order of all operators and of $k$, an
ordered simplex of volume $\Lone^a\Ltwo^b/(a!\,b!)$ with $a$ operators above $k$ and $b$ below, as $e^{-\hat H\Lone}$ and
$e^{-\hat H\Ltwo}$ give for the uncut diagram, and corresponds to one diagram in one rapidity sector of
eq.~\eqref{eq:4loopsectors}. So $C_R$ has the sector decomposition of the amplitude,
eq.~\eqref{eq:4loopsectors}, and is compared with it cell by cell.

\subsection{Two loops}

\begin{figure}[t]
\centering
\begin{tikzpicture}[x=1cm,y=1cm,
  matt/.style={very thick},
  rung/.style={decorate,decoration={snake,amplitude=0.7pt,segment length=3.2pt}},
  soft/.style={decorate,decoration={snake,amplitude=0.7pt,segment length=3.2pt},blue,thick},
  emit/.style={decorate,decoration={snake,amplitude=0.9pt,segment length=4pt},red,thick},
  cutl/.style={dashed,thick,orange!80!black}]
 \newcommand{\KTwo}[3]{%
   \begin{scope}[shift={(#1,0)}]
     \draw[matt] (-0.6,0.95)--(2.0,0.95);
     \draw[matt] (-0.6,-0.95)--(2.0,-0.95);
     \draw[rung] (0,0.95)--(0,-0.95);
     \draw[rung] (1.4,0.95)--(1.4,-0.95);
     \draw[cutl] (0.7,1.25)--(0.7,-1.25);
     \node at (-0.25,1.2) {\scriptsize $\Mcal$};
     \node at (1.7,1.2) {\scriptsize $\Mcal^*$};
     #2
     \node at (0.7,-1.55) {\scriptsize #3};
   \end{scope}}
 \KTwo{0}{\draw[soft] (0,0.35)--(1.4,0.35); \node[blue] at (0.35,0.58) {\scriptsize $\ell'$};
   \draw[emit] (0,-0.35)--(-0.55,-0.35); \fill (0,-0.35) circle (1.4pt); \node at (-0.45,-0.15) {\scriptsize $k$};}{$C_R$, 3PR}
 \KTwo{3.2}{\node[fill=white,circle,inner sep=0pt] at (1.4,0.35) {$\otimes$};
   \draw[emit] (0,-0.35)--(-0.55,-0.35); \fill (0,-0.35) circle (1.4pt); \node at (-0.45,-0.15) {\scriptsize $k$};}{$C_R$, 2PR}
\end{tikzpicture}
\caption{The cut at two loops. The Reggeons (vertical) are spacelike, so the $s$-channel cut (dashed) runs between them.
In the 3PR term the kernel's soft graviton $\ell'$ (blue) crosses the cut, and in the 2PR term (trajectory, $\otimes$) only the
two bodies do. The observed graviton $k$ (red) is in $\Mcal$.}
\label{fig:kmoc2}
\end{figure}
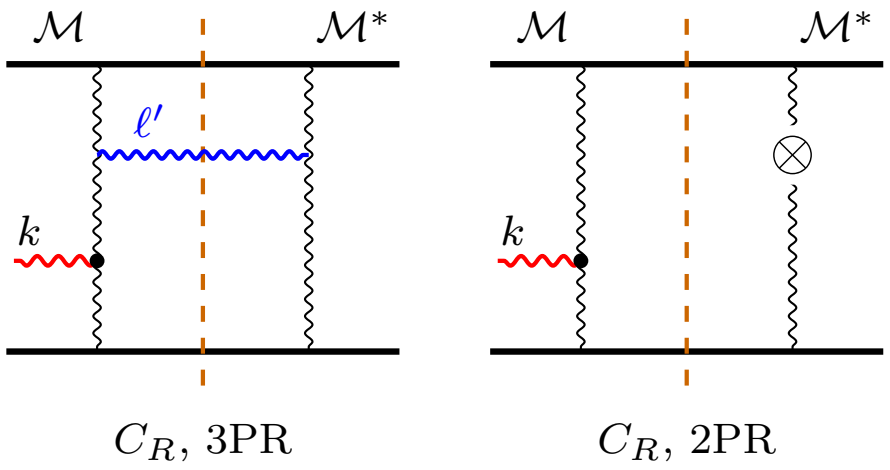

At two loops there are two Reggeons, and the emitter of $k$ is in $\Mcal$, so the only cut has $R$ the emitter and $L$
the other Reggeon (Fig.~\ref{fig:kmoc2}). Take the kernel on the Reggeons $(1,2)$, $k$ emitted by Reggeon~1 below it, the
$\Lone$ sector of eq.~\eqref{eq:twoloopsectors}, and $\chi=(a,\,q_1-a)$. The amplitude is, up to a real factor $\xi_2$,
common to it and its cut by eqs.~\eqref{eq:kernelfact} and \eqref{eq:cutnorm},
\begin{equation}\label{eq:kmoc2lM}
\Mcal\big|_{\Lone,1}=i\,\xi_2\int_{a,\ell}
\frac{\Kk\big(a;\ell;q_1\big)}{a^{2}\,(q_1-a)^{2}}\;
\frac{\Vem^{ij}(a+\ell,k)}{(a+\ell-k)^{2}\,(q_1-a-\ell)^{2}} .
\end{equation}
In the cut, $X=\{p_1'',p_2'',\ell'\}$ with $\ell'=-\ell$. Reggeon~1 emits $\ell'$ and then $k$, a tree amplitude
$\Mcal(p_1p_2\to p_1''p_2''\ell'k)$. Reggeon~2 emits $\ell'$, a tree amplitude $\Mcal(p_1'p_2'\to p_1''p_2''\ell')$. With $y_{\ell'}>y_k$,
\begin{equation}\label{eq:kmoc2lC}
C_R\big|_{\Lone,1}=\xi_2\int_{a,\ell}
\bigg[\frac{\Vem(a,-\ell)\;\Vem^{ij}(a+\ell,k)}{(a+\ell-k)^{2}}\bigg]\cdot4\,\Pi\cdot
\bigg[\frac{\Vem(q_1-a,\ell)}{(q_1-a-\ell)^{2}}\bigg],
\end{equation}
the two brackets being the two tree amplitudes. By eq.~\eqref{eq:kernelfact} the integrands of
eqs.~\eqref{eq:kmoc2lM} and \eqref{eq:kmoc2lC} are equal, so $C_R=-i\Mcal$, i.e. the weight $+1$ of Table~\ref{tab:kmocphase}. The cut with $y_{\ell'}<y_k$ gives the $\Ltwo$ sector in the same way, with the two emissions of
Reggeon~1 in the opposite order. The terms with $k$ emitted by Reggeon~2 follow by relabelling.
In the 2PR part $X$ contains only the
two bodies: one Reggeon carries the emission, and the trajectory, on either Reggeon, stays on the side of its Reggeon, and the phase count is that of the 3PR term. So
\begin{equation}\label{eq:kmoc2l}
C_R^{(2)\,\rm LL}=-i\,\Mcal^{(2)\,\rm LL}_{2\to3} \,,
\end{equation}
holds term by term.

\subsection{Four loops}
\label{sec:kmoc4l}

At four loops there are three Reggeons, and $L$ is any non-empty set of the two that do not emit $k$. Every diagram has
three cuts, listed in Table~\ref{tab:kmoc4l} for the topology $T_0$ of Fig.~\ref{fig:radH2}, the kernel $\ell_1$ on the
Reggeons $(1,2)$ and $\ell_2$ on $(2,3)$. The two factors range from tree amplitudes to two-loop ones, and $X$ contains
one or two soft gravitons. As an example take the segment r2-mid, eq.~\eqref{eq:r2-mid}: $k$ emitted by Reggeon~2
between the two kernels, and $L=\{1,3\}$. Both kernels are cut. Reggeon~2 alone emits $\ell_1'=\ell_1$, $k$ and
$\ell_2'=-\ell_2$ in this order, a tree amplitude $\Mcal(p_1p_2\to p_1''p_2''\ell_1'\ell_2'k)$. Reggeons~1 and~3 each emit one of the
two gravitons, a one-loop amplitude $\Mcal(p_1'p_2'\to p_1''p_2''\ell_1'\ell_2')$. The uncut segment is $\Mcal|_{\text{r2-mid}}=-\xi_4\,I_{\mathcal O_4}$,
eq.~\eqref{eq:r2-mid}, with $\xi_4$ real, and with the rapidities in the cell of r2-mid,
\begin{equation}\label{eq:kmoc4lC}
\begin{aligned}
\mathrm{cut}_{\{1,3\}}\big|_{\text{r2-mid}}=i\,\xi_4\int
&\bigg[\frac{\Vem(a_2,\ell_1)\;\Vem^{ij}(a_2-\ell_1,k)\;\Vem(a_2-\ell_1-k,-\ell_2)}{(a_2-\ell_1-k+\ell_2)^{2}}\bigg]\\
&\cdot\,16\,\Pi\,\Pi\cdot
\bigg[\frac{\Vem(a_1,-\ell_1)}{(a_1+\ell_1)^{2}}\;\frac{\Vem(a_3,\ell_2)}{(a_3-\ell_2)^{2}}\bigg],
\end{aligned}
\end{equation}
with the same $\xi_4$ by eq.~\eqref{eq:cutnorm}, applied to each cut graviton, the first $\Pi$ sewing the vertices of $\ell_1'$ and the second those of
$\ell_2'$. By eq.~\eqref{eq:kernelfact} applied to each kernel, the integrand is that of eq.~\eqref{eq:r2-mid}, so
$\mathrm{cut}_{\{1,3\}}|_{\text{r2-mid}}=i\,\Mcal|_{\text{r2-mid}}$, $-1$ times $-i\Mcal$. In the
cut $L=\{3\}$ the kernel $\ell_1$ is a loop of $\Mcal(p_1p_2\to p_1''p_2''\ell_2'k)$ on Reggeons~1 and~2, a two-loop amplitude, and
only $\ell_2$ is cut. The roles of the kernels are exchanged in $L=\{1\}$. In both, by the same identity, the integrand
is again that of eq.~\eqref{eq:r2-mid}. The same holds for every segment, for every cut and in every sector: a cut
differs from the uncut diagram only by its phase, Table~\ref{tab:kmocphase}. Relative to
$-i\Mcal$ the three cuts of each diagram therefore enter with $+1$, $+1$ and $-1$, the last column of
Table~\ref{tab:kmoc4l}, and
\begin{equation}\label{eq:kmoc4l}
C_R^{(4)\,\rm LL}=-i\,\Mcal^{(4)\,\rm LL}_{2\to3},
\end{equation}
diagram by diagram, in each of the three sectors and for the 3PR and the 2PR parts separately. In the 2PR part the
trajectory stays on the side of its Reggeon, and a kernel acting twice on one pair is either a loop of one side or cut
twice. Each cut is non-zero. Relative to the common integrand, $\Mcal$ carries $-i\cdot i^{3}=-1$ and its three cuts carry
$i^{2}(-i)=i$, $i^{2}(-i)=i$ and $i(-i)^{2}=-i$, so $C_R=(i+i-i)(-\Mcal)=-i\Mcal$.

We have computed every cut in this way, from its two amplitudes: at two loops and at four loops, for every
diagram of the 3PR and the 2PR parts, and compared it with the uncut diagram. This checks eq.~\eqref{eq:kernelfact}, the reversed momenta of the conjugate
side and the phases of Table~\ref{tab:kmocphase}. It is not a check of the amplitude.

\begin{table}[t]
\centering
\begin{tabular}{cccccc}
\hline
emitter & $L$ & cut & $\Mcal(p_1p_2\to Xk)$ & $\Mcal^*(p_1'p_2'\to X)$ & weight\\
\hline
1 & $\{2\}$   & $\ell_1,\ell_2$ & one loop  & tree      & $+1$\\
1 & $\{3\}$   & $\ell_2$        & two loops & tree      & $+1$\\
1 & $\{2,3\}$ & $\ell_1$        & tree      & two loops & $-1$\\
2 & $\{1\}$   & $\ell_1$        & two loops & tree      & $+1$\\
2 & $\{3\}$   & $\ell_2$        & two loops & tree      & $+1$\\
2 & $\{1,3\}$ & $\ell_1,\ell_2$ & tree      & one loop  & $-1$\\
3 & $\{1\}$   & $\ell_1$        & two loops & tree      & $+1$\\
3 & $\{2\}$   & $\ell_1,\ell_2$ & one loop  & tree      & $+1$\\
3 & $\{1,2\}$ & $\ell_2$        & tree      & two loops & $-1$\\
\hline
\end{tabular}
\caption{The cuts of $C_R$ for the topology $T_0$ ($\ell_1$ on the Reggeons $(1,2)$, $\ell_2$ on $(2,3)$), in every
rapidity sector. The cut kernels' gravitons and the two bodies form $X$. The weight is the cut relative to $-i$ times the
uncut diagram: the integrands agree, and Table~\ref{tab:kmocphase} gives $+1$ for $|L|=1$ and $-1$ for $|L|=2$.}
\label{tab:kmoc4l}
\end{table}

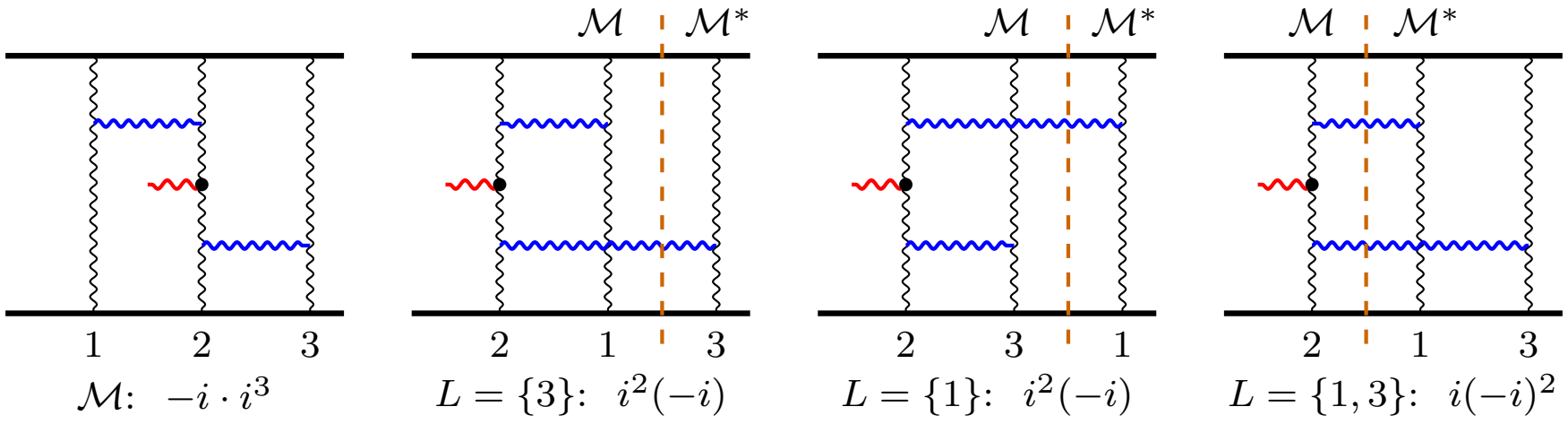
\begin{figure}[t]
\centering
\begin{tikzpicture}[x=1cm,y=1cm,
  matt/.style={very thick},
  rung/.style={decorate,decoration={snake,amplitude=0.7pt,segment length=3.2pt}},
  soft/.style={decorate,decoration={snake,amplitude=0.7pt,segment length=3.2pt},blue,thick},
  emit/.style={decorate,decoration={snake,amplitude=0.9pt,segment length=4pt},red,thick},
  cutl/.style={dashed,thick,orange!80!black}]
 \newcommand{\KThree}[6]{%
   \begin{scope}[shift={(#1,0)}]
     \draw[matt] (-0.65,0.95)--(1.85,0.95);
     \draw[matt] (-0.65,-0.95)--(1.85,-0.95);
     \foreach \x in {#2,#3,#4} {\draw[rung] (\x,0.95)--(\x,-0.95);}
     \node at (#2,-1.18) {\scriptsize 1}; \node at (#3,-1.18) {\scriptsize 2}; \node at (#4,-1.18) {\scriptsize 3};
     \draw[soft] (#2,0.45)--(#3,0.45);
     \draw[soft] (#3,-0.45)--(#4,-0.45);
     \draw[emit] (#3,0)--++(-0.4,0); \fill (#3,0) circle (1.4pt);
     #5
     \node at (0.6,-1.55) {\scriptsize #6};
   \end{scope}}
 \KThree{0}{0}{0.8}{1.6}{}{$\Mcal$: $\;-i\cdot i^{3}$}
 \KThree{3.0}{0.8}{0}{1.6}{\draw[cutl] (1.2,1.25)--(1.2,-1.25); \node at (0.75,1.2) {\scriptsize $\Mcal$}; \node at (1.62,1.2) {\scriptsize $\Mcal^*$};}{$L=\{3\}$: $\;i^{2}(-i)$}
 \KThree{6.0}{1.6}{0}{0.8}{\draw[cutl] (1.2,1.25)--(1.2,-1.25); \node at (0.75,1.2) {\scriptsize $\Mcal$}; \node at (1.62,1.2) {\scriptsize $\Mcal^*$};}{$L=\{1\}$: $\;i^{2}(-i)$}
 \KThree{9.0}{0.8}{0}{1.6}{\draw[cutl] (0.4,1.25)--(0.4,-1.25); \node at (0.0,1.2) {\scriptsize $\Mcal$}; \node at (0.85,1.2) {\scriptsize $\Mcal^*$};}{$L=\{1,3\}$: $\;i(-i)^{2}$}
\end{tikzpicture}
\caption{The segment r2-mid of $T_0$ ($\ell_1$ on the Reggeons $(1,2)$ above $k$, $\ell_2$ on $(2,3)$ below, $k$ on
Reggeon~2) and its three cuts in $C_R$, the columns reordered so that $R$ is on the left. A kernel across the cut is cut,
one within a side is a loop. Every cut has the integrand of the uncut diagram, and the three phases add up to $i$, the phase of $-i\Mcal$.}
\label{fig:kmocsplits}
\end{figure}

\section{Conclusions and outlook}
\label{sec:concl}

We have computed the classical leading-logarithmic five-point gravitational amplitude in multi-Regge kinematics at four
loops, $\mathcal O(G^{11/2})$. This is the first radiative order after the $H$ diagram: classical scaling forces $n=m+1$
Reggeons for $m$ steps of rapidity evolution, eq.~\eqref{eq:kappacount}, so classical leading logarithms exist at even
loop order only. The amplitude has two parts. The radiative double-$H$ is irreducible in impact-parameter space, and the
other part, built from the graviton Regge trajectory and from repeated exchanges, factorises there. Both reduce to the
same integrals, up to three sectors that occur only in the reducible part.

The $140$ master integrals satisfy a canonical system of differential equations on the alphabet \eqref{eq:alphabet}, and
single-valuedness and regularity in the transverse plane fix its boundary data up to the normalisation of a product of
bubbles. This mechanism does not depend on the loop order: transverse integrals are Euclidean, so we expect the simplest
sector to remain their only boundary input.

The result, eq.~\eqref{eq:final}, is a homogeneous quadratic polynomial in the two multi-Regge logarithms $\Lone,\Ltwo$
of eq.~\eqref{eq:L12}. Each of its three coefficients carries three tensor structures, nine form factors in all. We give
the amplitude through $\mathcal O(\eps^{0})$, in single-valued multiple polylogarithms of $z,\bar z$ through weight four.
The construction of Sec.~\ref{sec:integrand} is not specific to $m=2$ or $n_h=1$: the operator algebra, the
classicality conditions, the symmetry analysis and the tensor decomposition carry over unchanged, and the tensor basis
\eqref{eq:tensorbasis} is fixed by the external kinematics, so it does not grow with the loop order.

The leading logarithm does not
reach the waveform: the cut term cancels it in the waveform kernel at two and at four loops
(eq.~\eqref{eq:kmocnull}). The N$^{4}$LO waveform in the multi-Regge regime therefore starts one
logarithm down. At leading logarithmic accuracy the masses enter only through the impact factors at the ends of the
ladder, and the strong rapidity ordering suppresses their effect beyond leading power, so the amplitude applies
unchanged to massless or ultrarelativistic collisions, such as the collision of two shock waves whose gravitational
bremsstrahlung was obtained in Refs.~\cite{Gruzinov:2014moa,Ciafaloni:2015xsr}.

The next classical leading logarithm is the radiative $H^{3}$ at $\mathcal O(G^{15/2})$, cubic in
the logarithms, with $n=4$ Reggeons and $m=3$ steps of evolution. The enumeration grows, to $96$
ordered topologies of the irreducible part, the $C(6,3)=120$ of eq.~\eqref{eq:counting} less the $24$ in
which the three exchanges form a cycle. Those $24$ join the reducible part, whose terms factorise in
impact-parameter space. The symmetry group of Table~\ref{tab:symhier} grows as well. The integral families remain three-scale transverse integrals in
$d=2-2\eps$, and the limiting step is the six-loop reduction.

At a fixed order, the leading logarithm is followed by subleading ones. In the
classical sector they can only arise kinematically: the count $n=m+1$ and conditions \ref{it:C1}--\ref{it:C3} constrain
which Reggeons are connected, not their rapidities, so a contribution that loses a logarithm by
acquiring a loop becomes quantum and one that drops an exchange becomes superclassical. What
remains is two adjacent objects on the ladder at comparable rapidity, which turns
eq.~\eqref{eq:kappacount} into
\begin{equation}\label{eq:nmrkcount}
\ell=2m,
\qquad
\#\{\text{logarithms}\}=m-p=\frac{\ell}{2}-p,
\end{equation}
with $p$ the number of unordered adjacent pairs. The building blocks are the two-graviton
central-emission vertex \cite{Barcaro:2025ifi}, an impact factor with two emissions
\cite{Pietrini:2026mcg}, and the next-to-leading-order kernel. As in QCD, the integrated objects
then depend on the energy scale that separates leading from subleading logarithms, and only their
combination is physical \cite{Fadin:1998py,Ciafaloni:1998gs}.

\section*{Acknowledgments}
We thank Emanuele Rosi for useful discussions and comments on this manuscript.
This research was supported in part by the INFN research network grant {\it Amplitudes}.
We used Claude Code (Opus models, Anthropic), an AI coding agent, throughout this work.
We set the physics framework, the methods and the cross-checks.
Under our direction, the AI agent improved the workflow prototype provided by us by integrating the different phases into an automated pipeline. 
It optimised our scripts by adding various checks in the intermediate steps and embedding computational logs that can help monitor the progress and identify potential improvements on the efficiency.
We also used the agent to search the literature, draft part of this manuscript and draw figures.
The authors take full responsibility for the
validity of all the calculations in the paper.

\appendix

\section{The gravitational Lipatov kernel and Regge trajectory}
\label{app:kernel}

The tree-level emission of a graviton of momentum $k=q_1-q_2$ from the $t$-channel ladder is
governed by the central-emission vertex, or Lipatov current, which in arbitrary $D$ has the
double-copy form \cite{Lipatov:1982vv,Lipatov:1991nf}
\begin{equation}\label{eq:gravcurr}
J^{\mu\nu}(q_1,k,q_2)=\frac{1}{2}\,J^{\mu}J^{\nu}-\frac{1}{2}\,j^{\mu}j^{\nu},
\end{equation}
with the gauge-invariant currents ($J\!\cdot\!k=j\!\cdot\!k=0$)
\begin{align}
J^{\mu}(q_1,k,q_2)&=-\big(q_1^{\mu}+q_2^{\mu}\big)_\perp
+\Big(\frac{s_1}{s}+2\frac{t_2}{s_2}\Big)p_2^{\mu}
-\Big(\frac{s_2}{s}+2\frac{t_1}{s_1}\Big)p_1^{\mu},
\label{eq:CEVa}\\
j^{\mu}(q_1,k,q_2)&=2\big(q_{1\perp}^{2}q_{2\perp}^{2}\big)^{1/2}
\Big(\frac{p_1^{\mu}}{s_1}-\frac{p_2^{\mu}}{s_2}\Big).
\label{eq:CEVb}
\end{align}
Here $J^{\mu}$ is the gauge-theory Lipatov vertex and $j^{\mu}$ is an auxiliary current whose
subtraction removes the simultaneous $s_1$- and $s_2$-channel poles that the naive square
$\frac{1}{2}J^{\mu}J^{\nu}$ would possess, and which the Steinmann relations forbid \cite{Lipatov:1982it}. This subtraction
is the principal structural difference between the gauge-theory and gravitational multi-Regge
ladders, and it propagates into the gravitational kernel constructed below.

The kernel entering eq.~\eqref{eq:H22} is obtained, as in Ref.~\cite{Alessio:2026bdi}, by sewing two such currents with the de Donder-gauge
graviton propagator numerator $\mathcal P_{\mu\nu\rho\sigma}=\frac12(\eta_{\mu\rho}\eta_{\nu\sigma}+\eta_{\mu\sigma}\eta_{\nu\rho})-\frac{1}{D-2}\eta_{\mu\nu}\eta_{\rho\sigma}$,
\begin{equation}\label{eq:kerneldef}
\HGR(q_1,q_2;q_3,q_4)=
J^{\mu\nu}(q_1,k,q_2)\;\mathcal P_{\mu\nu\rho\sigma}\;J^{\rho\sigma}(q_3,-k,q_4),
\end{equation}
which is symmetric under $(q_1,q_2)\leftrightarrow(q_3,q_4)$ and separately under
$q_1\leftrightarrow q_2$ and $q_3\leftrightarrow q_4$. Imposing momentum conservation $q_3=q-q_1$,
$q_4=q-q_2$ and writing $\HGR(q_1,q_2;q)=\HGR(q_1,q_2;q-q_1,q-q_2)$ for the three-argument
form used in the text gives the Regge form of the kernel of Ref.~\cite{Lipatov:1982it}, as written in Refs.~\cite{Alessio:2025isu,Alessio:2026bdi},
\begin{equation}\label{eq:gravk}
\begin{aligned}
\HGR(q_1,q_2;q)&=\big[\HYM(q_1,q_2;q)\big]^{2}
+\frac{4}{(q_1-q_2)^{4}}\Big[\,
q_1^{2}q_2^{2}(q-q_1)^{2}(q-q_2)^{2}\\[2pt]
&\quad-(q-q_1)^{2}(q-q_2)^{2}\big(q_1\!\cdot\!q_2\big)^{2}
-q_1^{2}q_2^{2}
\big[(q-q_1)\!\cdot\!(q-q_2)\big]^{2}\Big],
\end{aligned}
\end{equation}
with the Yang--Mills (BFKL) kernel at $t\neq0$
\begin{equation}\label{eq:ymk}
\HYM(q_1,q_2;q)=-q^{2}
+\frac{q_2^{2}(q-q_1)^{2}+q_1^{2}(q-q_2)^{2}}
{(q_1-q_2)^{2}} .
\end{equation}

The operator $\Rone$ of eq.~\eqref{eq:R1} carries the one-loop graviton Regge trajectory
\cite{Lipatov:1982it}, a bubble of the form \eqref{eq:bubble},
\begin{equation}\label{eq:traj}
\alpha^{(1)}(q)=-\frac{\kappa^{2}}{4\pi\hbar}\,(d+1)\,\big(q^{2}\big)^{2}
\int_{p}\frac{1}{(-p^{2})\,\big(-(q-p)^{2}\big)} .
\end{equation}
It is $\mathcal O(\kappa^{2}/\hbar)$ with no power of $s$, and enters at leading logarithmic accuracy
only through the 2PR part.

\section{The remaining three integrands}
\label{app:integrands}

With the notation of eq.~\eqref{eq:K1def}, the three segments not listed in
Sec.~\ref{sec:sevenintegrands} are the $\mathbb Z_2$ images of
$\mathcal O_1,\mathcal O_2,\mathcal O_3$. Since that map is not an integrand identity
(Table~\ref{tab:symhier}), they are generated by the algorithm of Sec.~\ref{sec:expansion} rather
than by a change of variables:
\begin{align}
I_{\text{r3-low}}&=-\int
\frac{\Kk\big(a_1;\ell_1;a_1{+}a_2\big)\;
\Kk\big(a_2{-}\ell_1;\ell_2;a_2{-}\ell_1{+}a_3\big)\;
\Vem^{ij}(a_3{-}\ell_2,k)}
{a_1^{2}\,a_2^{2}\,(a_2{-}\ell_1)^{2}\,a_3^{2}\;
(a_1{+}\ell_1)^{2}(a_2{-}\ell_1{+}\ell_2)^{2}(a_3{-}\ell_2{-}k)^{2}},\\[4pt]
I_{\text{r3-up}}&=-\int
\frac{\Kk\big(a_1;\ell_1;a_1{+}a_2\big)\;\Vem^{ij}(a_3,k)\;
\Kk\big(a_2{-}\ell_1;\ell_2;a_2{-}\ell_1{+}a_3{-}k\big)}
{a_1^{2}\,a_2^{2}\,(a_2{-}\ell_1)^{2}(a_3{-}k)^{2}\;
(a_1{+}\ell_1)^{2}(a_2{-}\ell_1{+}\ell_2)^{2}(a_3{-}k{-}\ell_2)^{2}},\\[4pt]
I_{\text{r2-low}}&=-\int
\frac{\Kk\big(a_1;\ell_1;a_1{+}a_2\big)\;
\Kk\big(a_2{-}\ell_1;\ell_2;a_2{-}\ell_1{+}a_3\big)\;
\Vem^{ij}(a_2{-}\ell_1{+}\ell_2,k)}
{a_1^{2}\,a_2^{2}\,(a_2{-}\ell_1)^{2}\,a_3^{2}\;
(a_1{+}\ell_1)^{2}(a_2{-}\ell_1{+}\ell_2{-}k)^{2}(a_3{-}\ell_2)^{2}} .
\end{align}
The other five kernel topologies follow from the $S_3$ relabellings of Sec.~\ref{sec:sym}, which
are integrand identities provided the accompanying sign flips $\ell_i\to-\ell_i$ are
included.

\section{Master integrals}
\label{app:masters}

\begin{figure}[t]
\centering
\input{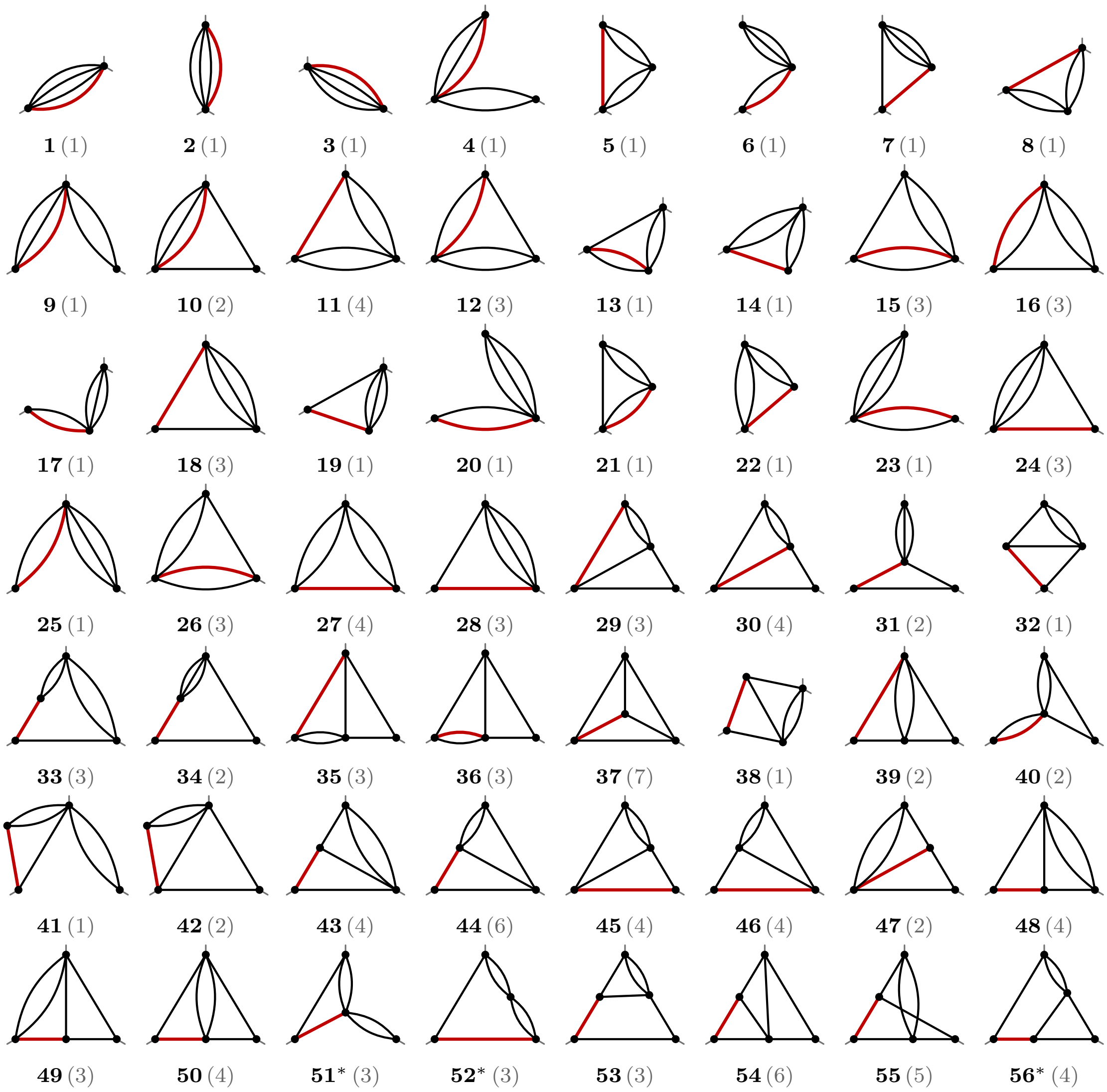}
\caption{The $56$ sectors of the master integrals, with the legs fixed, ordered by the number of lines, with the
number of masters in brackets, $140$ in all. The integrated line is red. $q_1$ enters at the top, $q_2$ leaves at the lower
left and $k$ at the lower right. Sectors $51$, $52$ and $56$ (asterisk) occur only in the 2PR part.}
\label{fig:masterclasses}
\end{figure}

The $140$ masters fall into the $56$ sectors of Sec.~\ref{sec:ibp}, drawn in Fig.~\ref{fig:masterclasses}.
Sectors $51$, $52$ and $56$ occur only in the 2PR part. Each canonical master is $\eps^{-3}$
times a series whose $\eps^{k}$ coefficient has weight $k$, with one factor $e^{\gamma_E\eps}$ per loop of the three-loop
families. The canonical masters, as combinations of integrals of the families, their differential equations and their solution
are given in the ancillary files, Appendix~\ref{app:anc}.

\section{Single-valued polylogarithms up to weight four}
\label{app:svmpl}

The transverse integrals of Sec.~\ref{sec:integrals} are three-point functions with
massless propagators. They depend on the external transverse momenta only through
the three invariants \eqref{eq:threescales}. For this class of integrals Ref.~\cite{Chavez:2012kn}
constructed, up to weight four, a basis of the single-valued functions of $z$ whose symbols have
letters drawn from $\{z,\bar z,1-z,1-\bar z,z-\bar z\}$, which is the alphabet \eqref{eq:alphabet},
and first entry $z\bar z$ or $(1-z)(1-\bar z)$. We list it in this appendix, in the notation
of Ref.~\cite{Chavez:2012kn} except that the multiple polylogarithms are written
$\mathcal G$ to avoid a clash with Newton's constant. The variables \eqref{eq:uv} and
\eqref{eq:zzbar} are those of Ref.~\cite{Chavez:2012kn} with its external momenta
$(p_1,p_2,p_3)$ identified with $(q_1,q_2,k)$, so that its overall scale $-p_3^2$ is our $-k^2$. Real transverse momenta give $\bar z=z^{*}$,
since $\lambda(1,u,v)<0$, eq.~\eqref{eq:kallen}, away from the collinear
configurations. This is the region in which these functions are single-valued.

\subsection{Multiple polylogarithms}

The multiple polylogarithms are the iterated integrals
\begin{equation}\label{eq:Gdef}
\mathcal G(a_1,\dots,a_n;x)=\int_0^x\frac{\mathrm dt}{t-a_1}\,\mathcal G(a_2,\dots,a_n;t),
\qquad \mathcal G(;x)=1,\qquad
\mathcal G(\vec 0_n;x)=\frac{1}{n!}\log^n x,
\end{equation}
of weight $n$, where $\vec 0_n$ denotes $n$ zeros. They obey the shuffle algebra and include the
classical polylogarithms, $\mathcal G(\vec 0_{n-1},a;x)=-\mathrm{Li}_n(x/a)$. In the formulas below
the logarithms of phases are defined as differences, $\log(z/\bar z)=\log z-\log\bar z$ and
$\log\frac{1-z}{1-\bar z}=\log(1-z)-\log(1-\bar z)$, with principal branches. The logarithm of
the ratio itself would jump on the lines $\mathrm{Re}\,z=0$ and $\mathrm{Re}\,z=1$.

\subsection{Single-valued classical polylogarithms}

The single-valued analogues of the classical polylogarithms are Zagier's functions
\begin{equation}\label{eq:Pzagier}
P_n(z)=\mathfrak R_n\bigg\{\sum_{k=0}^{n-1}\frac{2^kB_k}{k!}\,\log^k|z|\,\mathrm{Li}_{n-k}(z)\bigg\},
\qquad
\mathcal P_n(z)=\begin{cases}2P_n(z), & n\ \text{odd},\\ 2i\,P_n(z), & n\ \text{even},\end{cases}
\end{equation}
where $\mathfrak R_n$ is the real part for odd $n$ and the imaginary part for even $n$, and $B_k$
are the Bernoulli numbers, $B_1=-\frac{1}{2}$. $P_2$ is the Bloch--Wigner dilogarithm. They satisfy
\begin{equation}\label{eq:Pfe}
P_n(1/z)=(-1)^{n+1}P_n(z)\quad(n\ge2),\qquad P_2(1-z)=-P_2(z).
\end{equation}

\subsection{The basis}

The indecomposable elements, that is those not expressible as products of lower-weight ones, are
listed in Table~\ref{tab:svbasis}, separated by their parity under $z\leftrightarrow\bar z$. For
$\bar z=z^*$ the even functions are real and the odd ones imaginary. The full space at weight $w$ is
spanned by the products of the entries of the table of total weight $w$. Apart from
$\mathcal Q_3$ and $\mathcal Q_4^\pm$, every entry is a zeta value or a single-valued harmonic
polylogarithm \cite{Brown:2004ugm}. The letter $z-\bar z$ first enters at weight three, through
\begingroup\allowdisplaybreaks
\begin{align}
\mathcal Q_3(z)={}& \frac{1}{2} \left[\mathcal G\left(0,\frac{1}{\bar z},\frac{1}{z};1\right)-\mathcal G\left(0,\frac{1}{z},\frac{1}{\bar z};1\right)\right]\nonumber\\
&+\frac{1}{4} \log |z|^2 \left[\mathcal G\left(\frac{1}{z},\frac{1}{\bar z};1\right)-\mathcal G\left(\frac{1}{\bar z},\frac{1}{z};1\right)\right]\nonumber\\
&+\frac{1}{2} \Big[\mathrm{Li}_3(1-z)-\mathrm{Li}_3(1-\bar z)\Big]+\mathrm{Li}_3(z)-\mathrm{Li}_3(\bar z)\nonumber\\
&+\frac{1}{4} \Big[\mathrm{Li}_2(z)+\mathrm{Li}_2(\bar z)\Big] \log \frac{1-z}{1-\bar z}+\frac{1}{4} \Big[\mathrm{Li}_2(z)-\mathrm{Li}_2(\bar z)\Big] \log |1-z|^2\nonumber\\
&+\frac{1}{16} \log \frac{z}{\bar z} \log^2 \frac{1-z}{1-\bar z}+\frac{1}{8} \log^2 |z|^2 \log \frac{1-z}{1-\bar z}\nonumber\\
&+\frac{1}{4} \log|z|^2\,\log|1-z|^2\, \log \frac{1-z}{1-\bar z}\nonumber\\
&+\frac{1}{16} \log^2|1-z|^2\log\frac{z}{\bar z}-\frac{\pi ^2}{12}  \log \frac{1-z}{1-\bar z}\,.\label{eq:Q3}
\end{align}
\endgroup
At weight four it enters through two further functions and the image of the first under
$z\to1-z$,
\begingroup\allowdisplaybreaks
\begin{align}
\mathcal Q_4^+(z)={}&-4 \left[\mathcal G\left(0,\frac{1}{z},0,\frac{1}{\bar z};1\right)+\mathcal G\left(0,\frac{1}{\bar z},0,\frac{1}{z};1\right)\right]\nonumber\\
&-4 \left[\mathcal G\left(0,\frac{1}{z},0,\frac{1}{z};1\right)+\mathcal G\left(0,\frac{1}{\bar z},0,\frac{1}{\bar z};1\right)\right]\nonumber\\
&-4 \log|z|^2 \left[\mathcal G\left(0,\frac{1}{z},\frac{1}{\bar z};1\right)+\mathcal G\left(0,\frac{1}{\bar z},\frac{1}{z};1\right)\right]\nonumber\\
&+[\mathrm{Li}_2(z)-\mathrm{Li}_2(\bar z)]^2+2 [\mathrm{Li}_2(z)+\mathrm{Li}_2(\bar z)]^2\nonumber\\
&-16 [\mathrm{Li}_4(z)+\mathrm{Li}_4(\bar z)]-7 [\mathrm{Li}_2(z)+\mathrm{Li}_2(\bar z)]\, \log^2|z|^2\nonumber\\
&+3 [\mathrm{Li}_2(z)-\mathrm{Li}_2(\bar z)] \,\log\frac{1-z}{1-\bar z} \log|z|^2\nonumber\\
&+3 [\mathrm{Li}_2(z)+\mathrm{Li}_2(\bar z)]\,\log|1-z|^2\, \log|z|^2+6 [\mathrm{Li}_3(1-z)+\mathrm{Li}_3(1-\bar z)]\, \log|z|^2\nonumber\\
&+18 [\mathrm{Li}_3(z)+\mathrm{Li}_3(\bar z)]\, \log|z|^2-\frac{3}{4} \log^4|z|^2\nonumber\\
&+\frac{3}{4} \log^2 \frac{1-z}{1-\bar z} \log^2|z|^2+\frac{3}{4} \log^2|1-z|^2\, \log^2|z|^2\nonumber\\
&+\frac{3}{2} \log\frac{1-z}{1-\bar z} \,\log|1-z|^2\, \log \frac{z}{\bar z}\, \log|z|^2\,.\label{eq:Q4p}
\end{align}
\endgroup
\begingroup\allowdisplaybreaks
\begin{align}
\mathcal Q_4^-(z)={}&-\left[\mathcal G\left(0,0,\frac{1}{z},\frac{1}{\bar z};1\right)-\mathcal G\left(0,0,\frac{1}{\bar z},\frac{1}{z};1\right)\right]\nonumber\\
&+\frac{1}{2} \left[\mathcal G\left(0,\frac{1}{z},0,\frac{1}{z};1\right)-\mathcal G\left(0,\frac{1}{\bar z},0,\frac{1}{\bar z};1\right)\right]\nonumber\\
&+\frac{1}{2} \left[\mathcal G\left(0,\frac{1}{\bar z},\frac{1}{z},\frac{1}{z};1\right)-\mathcal G\left(0,\frac{1}{z},\frac{1}{\bar z},\frac{1}{\bar z};1\right)\right]\nonumber\\
&+\frac{1}{2} \left[\mathcal G\left(0,\frac{1}{\bar z},\frac{1}{z},\frac{1}{\bar z};1\right)-\mathcal G\left(0,\frac{1}{z},\frac{1}{\bar z},\frac{1}{z};1\right)\right]\nonumber\\
&+\frac{1}{2} \left[\mathcal G\left(0,\frac{1}{\bar z},\frac{1}{\bar z},\frac{1}{z};1\right)-\mathcal G\left(0,\frac{1}{z},\frac{1}{z},\frac{1}{\bar z};1\right)\right]\nonumber\\
&+\frac{1}{8} \log ^2|z|^2 \left[\mathcal G\left(\frac{1}{z},\frac{1}{\bar z};1\right)-\mathcal G\left(\frac{1}{\bar z},\frac{1}{z};1\right)\right]\nonumber\\
&+\frac{1}{4} \log|z|^2\,\log|1-z|^2\, \left[\mathcal G\left(\frac{1}{z},\frac{1}{\bar z};1\right)-\mathcal G\left(\frac{1}{\bar z},\frac{1}{z};1\right)\right]\nonumber\\
&-\frac{1}{4} [\mathrm{Li}_2(z)-\mathrm{Li}_2(\bar z)] [\mathrm{Li}_2(z)+\mathrm{Li}_2(\bar z)]+\frac{1}{2} [\mathrm{Li}_4(1-\bar z)-\mathrm{Li}_4(1-z)]\nonumber\\
&-\frac{1}{2} \log|z|^2 \left[\mathcal G\left(\frac{1}{z},\frac{1}{z},\frac{1}{\bar z};1\right)-\mathcal G\left(\frac{1}{\bar z},\frac{1}{\bar z},\frac{1}{z};1\right)\right]\nonumber\\
&+2 [\mathrm{Li}_4(z)-\mathrm{Li}_4(\bar z)]+\frac{1}{16} [\mathrm{Li}_2(z)-\mathrm{Li}_2(\bar z)]\,\log^2\frac{1-z}{1-\bar z}\nonumber\\
&+\frac{1}{48} \log\frac{z}{\bar z}\, \log^3|1-z|^2-\frac{1}{12} [\mathrm{Li}_2(z)-\mathrm{Li}_2(\bar z)]\, \log|z|^2\, \log|1-z|^2\nonumber\\
&+\frac{1}{8} [\mathrm{Li}_2(z)+\mathrm{Li}_2(\bar z)]\,\log\frac{1-z}{1-\bar z}\,\log|1-z|^2+\frac{1}{4} [\mathrm{Li}_3(1-z)+\mathrm{Li}_3(1-\bar z)] \,\log\frac{1-z}{1-\bar z}\nonumber\\
&+\frac{1}{4} [\mathrm{Li}_3(1-z)-\mathrm{Li}_3(1-\bar z)] \,\log|1-z|^2+\frac{1}{16} [\mathrm{Li}_2(z)-\mathrm{Li}_2(\bar z)]\, \log^2|1-z|^2\nonumber\\
&+\frac{1}{24}\log\frac{1-z}{1-\bar z} \,\log ^3|z|^2+\frac{1}{48} \log\frac{1-z}{1-\bar z}\, \log ^2|z|^2 \,\log|1-z|^2\nonumber\\
&+\frac{1}{8}\log\frac{1-z}{1-\bar z}\, \log|z|^2\, \log^2|1-z|^2+\frac{1}{16} \log^2\frac{1-z}{1-\bar z}\,  \log\frac{z}{\bar z}\, \log|1-z|^2\nonumber\\
&-\frac{1}{4} \zeta_2\, \log\frac{1-z}{1-\bar z}\, \log |1-z|^2\,.\label{eq:Q4m}
\end{align}
\endgroup
Of these, $\mathcal Q_4^-$ can be written through classical polylogarithms alone, whereas
$\mathcal Q_4^+$ cannot \cite{Chavez:2012kn}.

\begin{table}[h]
\centering
\begin{tabular}{lll}
\hline
weight & even & odd\\
\hline
$1$ & $\log|z|^2,\ \log|1-z|^2$ & ---\\
$2$ & $\zeta_2$ & $\mathcal P_2(z)$\\
$3$ & $\zeta_3,\ \mathcal P_3(z),\ \mathcal P_3(1-z)$ & $\mathcal Q_3(z)$\\
$4$ & $\mathcal Q_4^+(z),\ \mathcal Q_4^+(1-z)$
    & $\mathcal P_4(z),\ \mathcal P_4(1-z),\ \mathcal P_4(1-1/z),\ \mathcal Q_4^-(z)$\\
\hline
\end{tabular}
\caption{Indecomposable single-valued functions up to weight four on the alphabet
$\{z,\bar z,1-z,1-\bar z,z-\bar z\}$, from Ref.~\cite{Chavez:2012kn}, by parity under
$z\leftrightarrow\bar z$.}
\label{tab:svbasis}
\end{table}

\subsection{Functional equations}

Permutations of the three external momenta leave the set of letters and the first-entry condition
invariant and act on $z$ as the group $S_3$,
\begin{equation}\label{eq:S3}
z\to z,\quad 1-\bar z,\quad 1-1/z,\quad 1/\bar z,\quad 1/(1-z),\quad \bar z/(\bar z-1).
\end{equation}
The generator $z\to1-\bar z$ exchanges $q_1^{2}\leftrightarrow q_2^{2}$ at fixed $k^{2}$, which is the
projectile--target exchange of the form factors, $z\to1/\bar z$ exchanges $k^{2}\leftrightarrow q_1^{2}$, and the
third transposition, $z\to\bar z/(\bar z-1)$, exchanges $k^{2}\leftrightarrow q_2^{2}$. Each of these maps can be composed with $z\leftrightarrow\bar z$,
which leaves $u,v$ fixed and reverses the sign of the odd functions. Since the scalar integrals
depend on $z$ only through $u,v$, an odd function appears in them multiplied by an odd algebraic
factor such as $1/(z-\bar z)$, and either realisation can be used. Besides eq.~\eqref{eq:Pfe}, the basis
functions satisfy \cite{Chavez:2012kn}
\begin{equation}\label{eq:Q3fe}
\begin{split}
\mathcal Q_3(1-\bar z) ={}& \mathcal Q_3(z)\,,\\
\mathcal Q_3(1/\bar z) ={}& \mathcal Q_3(z)-\log|z|^2\,\mathcal P_2(z)\,,
\end{split}
\end{equation}
\begingroup\allowdisplaybreaks
\begin{align}
\mathcal Q_4^+(1/\bar z) ={}& \mathcal Q_4^+(z)-\frac{3}{2} \log|1-z|^2\, \log ^3|z|^2-12\, \zeta_2\, \log|1-z|^2\, \log |z|^2\nonumber\\
&-18 \, \log |z|^2\,\mathcal P_3(z)- 20\, \zeta_3\, \log|z|^2 + \frac{3}{4}\, \log ^4|z|^2+6\,\zeta_2\, \log ^2|z|^2\,,\nonumber\\
\mathcal Q_4^-(1-\bar z) ={}& \mathcal Q_4^-(z)\,,\nonumber\\
\mathcal Q_4^-(1/\bar z) ={}& \mathcal Q_4^-(z)-2 \log|z|^2\, \mathcal Q_3(z)+\frac{11}{12}\,\log ^2|z|^2\, \mathcal P_2(z)\nonumber\\
&+\frac{1}{6} \,\log|z|^2\,\log|1-z|^2\, \mathcal P_2(z)\,.\label{eq:Q4fe}
\end{align}
\endgroup
We have verified eqs.~\eqref{eq:Pfe}, \eqref{eq:Q3fe} and \eqref{eq:Q4fe}, and the parities of
Table~\ref{tab:svbasis}, numerically at random points of the upper half plane with GiNaC \cite{Vollinga:2004sn}.

\section{The two-loop amplitude as a check}
\label{app:twoloop}

At $m=1$ eq.~\eqref{eq:5ptSW} has $n=2$ Reggeons, $\ell=2$ loops and one logarithm,
\begin{equation}\label{eq:twoloopsectors}
\frac{i}{2s}\Mcal^{(2)}_{2\to3}\Big|_{\rm 3PR}
=-\Lone\big\langle\psi_{j,2}\big|\hat a\,\Rtwo\big|\psi_{i,2}\big\rangle
-\Ltwo\big\langle\psi_{j,2}\big|\Rtwo\,\hat a\big|\psi_{i,2}\big\rangle
=-\frac{\kappa^{7}s^{2}}{16\pi\hbar^{7/2}}
\Big[\Lone\,\mathcal A^{(\lambda)}_{(2)}+\Ltwo\,\mathcal B^{(\lambda)}_{(2)}\Big],
\end{equation}
whence eq.~\eqref{eq:radHfinal} after multiplying by $2s/i$. Without the emission it gives the non-radiative $H$ diagram,
\begin{equation}\label{eq:elastic2loop}
\Mcal^{(2)}_{2\to2}
=i\Lregge\,\frac{\kappa^{6}s^{3}}{16\pi\hbar^{3}}\,H^{1}(q^{2}),
\end{equation}
with
\begin{equation}\label{eq:H1def}
H^{1}(q^{2})
=\frac{1}{(4\pi)^{2}}\Big(\frac{4\pi\mu^{2}e^{\gamma_E}}{-q^{2}}\Big)^{2\eps}
\left(\frac{\Gamma(-\eps)^{4}\Gamma(1+\eps)^{2}}{\Gamma(-2\eps)^{2}}
+\frac{2(2\eps-3)\,\Gamma(-\eps)^{3}\Gamma(1+2\eps)}{3\,\Gamma(-3\eps)}\right),
\end{equation}
the result of Refs.~\cite{Amati:1990xe,DiVecchia:2020ymx,Alessio:2025isu}.

Both parts of the two-loop five-point amplitude, the 3PR term and the 2PR term with a trajectory on either Reggeon, are
known in closed form in Ref.~\cite{Buccioni:2026eno}, in the same framework and normalisation of $\kappa$, and serve as a
check of our implementation. The integrands coincide, signs included. Reducing our form factors with
\texttt{LiteRed} \cite{Lee:2012cn} gives the eleven master integrals of that reference, whose expressions we confirmed by
auxiliary-mass flow \cite{Liu:2022chg}. Inserting them reproduces its closed form through $\mathcal O(\eps^0)$, its
positive helicity being our $\lambda=+$. The map \eqref{eq:Z2ff} takes its $\Ltwo$ sector to our independently reduced $\Lone$
sector. The integrated 2PR expressions printed there, at five and at four points, carry the opposite overall sign
relative to its 3PR term.

\section{The four-point two-particle-reducible amplitude at four loops}
\label{app:4pt2pr}

Removing the emission from the 2PR terms of Table~\ref{tab:2PR} leaves the five elastic terms of its
last column. They are the reference for the soft limit of the 2PR part (check~\ref{chk:weinberg} of
Sec.~\ref{sec:checks}). Every block depends on a single transverse momentum, so it is a power of it.
A block on $s$ Reggeons with $i$ trajectory insertions and $j$ exchanges is an $n$-loop integral,
$n=s-1+i+j$, and we write
\begin{equation}\label{eq:blocknorm}
S_s^{(i,j)}(q)=\rho^{s}\Big(-\frac{\kappa^{2}\Lregge}{8\pi\hbar}\Big)^{i+j}
\bigg(\frac{(\mu^{2}e^{\gamma_E})^{\eps}}{(4\pi)^{d/2}}\bigg)^{\!n}\,\sigma_s^{(i,j)}\,\big(-q^{2}\big)^{nd/2-s},
\qquad
\rho=g^{2}(-i\hbar),
\end{equation}
with $g$ of eq.~\eqref{eq:gdef}, so that $S_1^{(0,0)}=\rho/(-q^{2})$ is an untouched Reggeon. With the trajectory \eqref{eq:traj}, evaluated by eq.~\eqref{eq:bubble}, evolution multiplies a single Reggeon by $e^{\alpha^{(1)}\Lregge}$, so
\begin{equation}\label{eq:sigma1}
\sigma_1^{(i,0)}=\frac{1}{i!}\big[2(d+1)B_{1,1}\big]^{i}.
\end{equation}
The two-Reggeon blocks follow from the operator rules. $S_2^{(0,1)}$ is the elastic $H$ diagram, $S_2^{(1,1)}$ reduces to
generalised bubbles, since every kernel loop has two propagators, and $S_2^{(0,2)}$ is a two-loop kite with
non-integer indices whose masters are nested generalised bubbles after a change of loop momenta. In terms of
\begin{equation}\label{eq:TKdef}
\begin{gathered}
T=\frac{\Gamma(3-d)\,\Gamma(\frac{d}{2}-1)^{3}}{\Gamma(\frac{3d}{2}-3)},
\qquad
K_2=\frac{\Gamma(4-\frac{3d}{2})\,\Gamma(\frac{d}{2}-1)^{4}}{\Gamma(2d-4)},
\\
K_1=\frac{\Gamma(5-\frac{3d}{2})\,\Gamma(\frac{3d}{2}-4)\,\Gamma(2-\frac{d}{2})^{2}\,\Gamma(\frac{d}{2}-1)^{5}}
{\Gamma(4-d)\,\Gamma(d-2)^{2}\,\Gamma(2d-5)},
\end{gathered}
\end{equation}
they are
\begin{equation}\label{eq:sigma2}
\begin{aligned}
\sigma_2^{(0,1)}&=-2B_{1,1}^{2}+\frac{4}{3}(d+1)\,T,\\
\sigma_2^{(1,1)}&=-\frac{8}{3}(d+1)\,B_{1,1}T+\frac{2(d^{4}-2d^{3}-5d^{2}+4d+6)}{(2d-5)(2d-3)}\,K_1\\
&\quad+\frac{4(2d^{4}-3d^{3}-5d^{2}+4d+4)}{3(2d-3)(3d-4)}\,K_2,\\
\sigma_2^{(0,2)}&=2B_{1,1}^{3}-\frac{8}{3}(d+1)\,B_{1,1}T+\frac{d^{4}-13d^{2}+8d+12}{2(2d-5)(2d-3)}\,K_1\\
&\quad+\frac{2(4d^{4}-7d^{3}-3d^{2}+4d+4)}{3(2d-3)(3d-4)}\,K_2 .
\end{aligned}
\end{equation}
$\sigma_2^{(0,1)}$ is $-2$ times the bracket of eq.~\eqref{eq:H1def}, and $S_2^{(1,1)}$ includes the insertion on either
Reggeon of the pair, before or after the exchange. Every integral of $S_2^{(1,1)}$ and $S_2^{(0,2)}$ was also
evaluated by auxiliary-mass flow \cite{Liu:2022chg}, which reproduces both blocks at every order from
$\eps^{-3}$ to $\eps^{1}$ to about $38$ digits.

Each of the five products in the last column of Table~\ref{tab:2PR} enters with $3/3!=\frac12$ and is the convolution
of its blocks over transverse momenta that add up to $q$. Since every block is a power, the convolutions are generalised
bubbles, eq.~\eqref{eq:bubble}, and each product is a ratio of $\Gamma$-functions of $d$. In the normalisation of
eq.~\eqref{eq:H2res} their contributions to the bracket are
\begin{equation}\label{eq:4pt2prterms}
\begin{aligned}
\frac{1}{2}S_1^{(0,0)}S_1^{(0,0)}S_1^{(2,0)}:\quad &
\frac{9}{2\eps^{4}}+\frac{12}{\eps^{3}}+\frac{77-9\zeta_2}{\eps^{2}}+\frac{407-24\zeta_2-249\zeta_3}{\eps}\\
&+2135-154\zeta_2-664\zeta_3-\frac{693}{2}\zeta_4,\\
\frac{1}{2}S_1^{(0,0)}S_1^{(1,0)}S_1^{(1,0)}:\quad &
\frac{9}{2\eps^{2}}+\frac{69}{2\eps}+\frac{445}{2}-9\zeta_2,\\
\frac{1}{2}S_1^{(1,0)}S_2^{(0,1)}:\quad &
\frac{3}{\eps^{2}}+\frac{19}{\eps}+115-6\zeta_2,\\
\frac{1}{2}S_1^{(0,0)}S_2^{(1,1)}:\quad &
\frac{3}{2\eps^{4}}-\frac{4}{\eps^{3}}-\frac{4+3\zeta_2}{\eps^{2}}-\frac{38-8\zeta_2+128\zeta_3}{\eps}\\
&-230+8\zeta_2+\frac{592}{3}\zeta_3-183\zeta_4,\\
\frac{1}{2}S_1^{(0,0)}S_2^{(0,2)}:\quad &
-\frac{1}{\eps^{3}}-\frac{3}{2\eps^{2}}-\frac{23-4\zeta_2+54\zeta_3}{2\eps}
-\frac{119}{2}+3\zeta_2+\frac{130}{3}\zeta_3-\frac{81}{2}\zeta_4,
\end{aligned}
\end{equation}
and their sum is
\begin{equation}\label{eq:H2res2PR}
\begin{split}
\Mcal^{(4)}_{2\to2}\Big|_{\rm 2PR}\simeq{}&
-2G^{5}s^{4}\log^{2}\!\Big(\frac{s}{|t|}\Big)\frac{-q^{2}}{\pi}
\Big(\frac{4\pi\mu^{2}}{-q^{2}}\Big)^{4\eps}
\bigg[\frac{6}{\eps^{4}}+\frac{7}{\eps^{3}}+\frac{79-12\zeta_2}{\eps^{2}}+\frac{411-14\zeta_2-404\zeta_3}{\eps}\\
&+2183-158\zeta_2-\frac{1270}{3}\zeta_3-570\zeta_4+\mathcal O(\eps)\bigg].
\end{split}
\end{equation}
The trajectory terms give the $6/\eps^{4}$. The repeated exchange $S_2^{(0,2)}$ starts at $1/\eps^{3}$, as the 3PR
part does. At two loops the same rules give the elastic 2PR term $S_1^{(0,0)}S_1^{(1,0)}$, whose ratio to the $H$
diagram is $3+4\eps+8\eps^{2}+\dots$. The corresponding four-point term printed in Ref.~\cite{Buccioni:2026eno} has the
opposite sign (Appendix~\ref{app:twoloop}).

\section{Ancillary files}
\label{app:anc}

The results are given in the ancillary files of this paper, in \texttt{Mathematica} syntax. Each file is a
single association, with a header stating its content and conventions. Throughout, $z=q_{1\rm T}/k_{\rm T}$, units
$-k^{2}=1$, $d=2-2\eps$, and \texttt{zb} stands for $\bar z$. The $140$ masters are given as the two canonical systems of
Sec.~\ref{sec:boundary}: the $130$ masters of the 3PR part, and the $16$ of the subsystem of sector $56$, six of which are among
the $130$. The two are not merged into one system. Two of the shared masters are products of bubbles that equal the master of
sector $3$ up to different ratios of $\Gamma$-functions.
\begin{itemize}[leftmargin=1.5em,itemsep=2pt]
\item \texttt{masters.m}: the propagators of the families, and the canonical masters $\vec J$ of both systems. Each is given
with its sector in Fig.~\ref{fig:masterclasses}, as a combination of integrals of the families with coefficients rational in
$z$, $\bar z$ and $\eps$. It also gives the six shared masters of the subsystem as combinations of masters of the $130$, with coefficients that
are ratios of $\Gamma$-functions, exact in $\eps$.
\item \texttt{de.m}: the constant matrices $A_\alpha$ of eq.~\eqref{eq:canonical} of both systems, one for each letter of
eq.~\eqref{eq:alphabet}.
\item \texttt{solution.m}: the canonical masters of both systems through weight four, in the single-valued basis of
Table~\ref{tab:svbasis}, with the definitions of the basis functions in classical and multiple polylogarithms.
Their regularised values at the origin are the boundary values $\vec c$ of Sec.~\ref{sec:boundary}.
\item \texttt{amplitude.m}: the helicity components $\hat{\mathcal X}^{(\pm)}$ of eq.~\eqref{eq:Xnorm} of the
coefficients $\mathcal A$, $\mathcal B$, $\mathcal C$, for the 3PR and 2PR parts separately, from $\eps^{-3}$ through
$\eps^{1}$.
\end{itemize}


\bibliographystyle{JHEP}
\bibliography{mrk}

\end{document}